\documentclass[a4paper,12pt]{article}
\usepackage{iftex}
\ifPDFTeX\pdfoutput=1\fi
\ifXeTeX\PassOptionsToPackage{xetex}{hyperref}\fi
\PassOptionsToPackage{dvipsnames}{xcolor}
\usepackage{jheparxiv}

\usepackage[utf8]{inputenc}
\usepackage[T1]{fontenc}
\usepackage{graphicx}
\usepackage{longtable}
\usepackage{wrapfig}
\usepackage{rotating}
\usepackage[normalem]{ulem}
\usepackage{amsmath}
\usepackage{amssymb}
\usepackage{amsthm}
\usepackage{tensor}
\usepackage{capt-of}
\usepackage{hyperref}
\usepackage{tikz}
\usepackage{tikz-cd}
\usepackage{mathrsfs}
\usepackage{mdframed}
\usepackage[nameinlink]{cleveref}
\usepackage{textcomp}
\usepackage{cancel}
\usepackage{float}

\newcommand{\tf}{\mathrm{tf}}
\newcommand{\Kin}{\mathrm{Kin}}
\newcommand{\CP}{\mathbb{CP}}
\newcommand{\cone}{\kappa}
\newcommand{\p}{\partial}

\definecolor{cutF}{RGB}{205,30,55}
\definecolor{cutG}{RGB}{40,85,200}

\newtheorem{thm}{Theorem}
\newtheorem{lemma}{Lemma}
\newtheorem{prop}{Proposition}
\newtheorem{cor}{Corollary}

\newcommand{\thorn}{\text{\normalfont\th}}

\title{Minitwistors, black holes \& perturbations}

\author{A.~Goodenbour}
\author{and L.~J.~Mason}
\affiliation{Mathematical Institute, University of Oxford,\\Andrew Wiles Building, Radcliffe Observatory Quarter,\\Woodstock Road, Oxford, OX2 6GG, UK}

\emailAdd{goodenbour@maths.ox.ac.uk}
\emailAdd{lionel.mason@maths.ox.ac.uk}

\abstract{
We develop the  minitwistor theory of complex Ricci-flat space-times, one of whose Weyl spinors is type D. In Lorentz signature this includes the familiar Kerr-NUT and the Ricci-flat  Plebanski-Demianski black hole space-times and in Euclidean signature the Hermitian gravitational instantons. We give a compact re-derivation of Przanowski's reduction of these equations to the  $SU(\infty)$-Toda equation by use of a complex Ehlers transformation  of the original space-time to a self-dual vacuum metric.  The  minitwistor space is the reduction of its twistor space to a complex 2-manifold that encodes the space-time and stationary fields thereon in its complex structure, and we show how it arises from a rank-three Lax system. 

For the Kerr-NUT metric the minitwistor space is simply a symmetry reduction of the twistor space of \textit{flat} spacetime by a boost plus rotation. We show how this gives every stationary solution of the spin-$s$ Teukolsky equations on Kerr as invariant massless fields on Minkowski space. The Penrose transform provides a contour integral formula for these in terms of  free holomorphic data on the minitwistor space giving many simple examples. The  symmetries of stationary Kerr perturbations arise by reduction of the flat space conformal symmetries and certain higher valence twistor operators. These include the near-zone symmetries and the spin-raising, spin-lowering and ladder operators. 

A second commuting Killing vector gives a further quotient to a one-complex-dimensional, non-Hausdorff \textit{microtwistor} space. Its data is a single real function identified with the piecewise-linear function of the Biquard-Gauduchon classification for Hermitian gravitational instantons.
}

\begin{document} 
\maketitle

\flushbottom

\section{Introduction}
Penrose's \textit{nonlinear graviton construction}  \cite{Penrose:1976js} encodes self-dual vacuum metrics  into the deformations of complex structures of its twistor space, an auxiliary complex 3-manifold. In Euclidean or split signature, not only does this give explicit constructions of self-dual vacuum solutions, it also provides  integral formulae for the massless spin-$s$ equations on such backgrounds via the Penrose transform. However, in Lorentzian signature the only self-dual vacuum metric is flat spacetime. Encoding general  solutions in terms of holomorphic data on a twistor space is  Penrose's  \textit{googly} problem \cite{Penrose:2015lla}.

There has  been much work to apply twistor methods to black holes. Some of it is in Euclidean and split signature, where black holes have self-dual analogues such as self-dual Taub-NUT and so twistor methods apply directly \cite{Crawley:2021auj,Crawley:2023brz,Adamo:2023fbj,Guevara:2023wlr,Araneda:2024cqu,Kim:2024dxo,Adamo:2025fqt,Bogna:2024gnt,Adamo:2026obu, Kim:2026opo,Kim:2026yqo,Kim:2026ugw,Kim:2026fds} while some goes beyond the self-dual sector via perturbations or using more exotic methods such as deformations of quadrics in flat twistor space \cite{Araneda:2022xii}, holomorphic data on the twistor space of self-dual Taub-NUT \cite{Adamo:2026tnp}, and a twistor interpretation of the Teukolsky operators of type-D spacetimes \cite{Araneda:2018ezs,Araneda:2019uwy}. However, such methods have yet to lead to a Penrose transform for massless fields on such backgrounds and this should be thought of as an integral part of a full twistor theory.

In this paper we develop the minitwistor theory of \textit{one-sided type-D} (OSTD) vacuum metrics: Ricci-flat metrics with one Weyl spinor of algebraic type D. In Lorentzian signature these are necessarily  the fully type-D vacuum metrics, but these do include familiar black hole space-times such as the Kerr-NUT solution and the Ricci-flat Plebanski-Demianski solutions. In Riemannian signature the other Weyl spinor is arbitrary, and the class includes the Chen--Teo instantons but locally includes functional degrees of freedom in its solutions. 

Our work is based on the fact that in the fully nonlinear curved regime
 this class is controlled by a solution to the \(SU(\infty)\)-Toda equation   
\cite{PrzanowskiBaka:1984,
Przanowski:1987ge} 
\begin{equation}
u_{XX} + u_{YY} + (e^u)_{ZZ} = 0.
\end{equation}
This equation was also earlier found to govern hyperkähler metrics with a non-triholomorphic Killing vector  \cite{Boyer:1982mm} so that twistor integrability techniques can be brought to bear.  In particular, it admits a minitwistor  correspondence \cite{Jones:1985pla}.
In linear theory the self-dual and anti-self-dual Weyl spinor fields are independent so that OSTD solutions allow a self-dual part depending on initial/boundary data depending on three variables.  However, this expectation does not survive to curved space because a single type-D Weyl spinor implies the existence of a Killing spinor $\phi^{\alpha\beta}$ \cite{Walker:1970un}, and this in turn implies a Killing vector $K$  \cite{Hughston:1972qf,Penrose:1986ca}.  A one-sided type-D metric therefore always has a symmetry and our considerations will necessarily operate within the context of stationarity. 
Tod \cite{Tod:2020ual} rederived this reduction with the emphasis on the Killing spinor, and treated also the case of a second commuting Killing vector, for which the Toda equation can be linearised as a type-D analogue of Ward's map for hyperkähler metrics as described in detail in \S\ref{sec:warddict}.\footnote{More recently Araneda \cite{Araneda:2021wcd,Araneda:2023xnv} placed this class within the broader conformally Kähler family controlled by \(SU(\infty)\)-Toda with a source term.}

 In \S\ref{sec:ostd} we rederive the $SU(\infty)$-Toda reduction by first showing that every OSTD metric is a (generally complex) Ehlers transform of a Ricci-flat metric with self-dual Weyl curvature.  We show that for Kerr-NUT this yields the two-centre Gibbons-Hawking metric and for Plebanski-Demianski and Chen-Teo, the three-centre one, in agreement with the multi-centre description of these metrics in \cite{Chen:2026wqp}. 
We further show that stationary massless fields including perturbations are carried over by this Ehlers transform. For Kerr-NUT surprisingly the description can be simplified further.  In \S\ref{sec:kerrtoda} we show that the Kerr-NUT $SU(\infty)$-Toda Einstein-Weyl structure can be expressed as a symmetry reduction of flat space-time by a Killing vector \(K_M\); a boost combined with a rotation in its orthogonal plane.

We see in \S\ref{sec:kerrminitwistor} 
that for Kerr the minitwistor space can therefore be expressed as a symmetry reduction \(\mathbb{PT}/\tilde{K}_M\) of the twistor space of flat spacetime by the isometry.   For Schwarzschild, only the boost remains, and the minitwistor space is specifically that of hyperbolic 3-space.

The Penrose transform \cite{Penrose:1969ae,Eastwood:1981jy} solves massless field equations in terms of free functions  (or more precisely certain cohomology classes) on twistor space.  The minitwistor space is a quotient by the Killing vector \(K\), which for Kerr is its timelike Killing vector, so the Penrose transform allows us to solve the \textit{stationary} massless field equations explicitly. For Kerr these  are usually expressed in terms of the stationary spin-\(s\) Teukolsky equations \cite{Teukolsky:1973ha}. We thus relate stationary solutions to the Teukolsky equation \(\psi^{\Kin}_s\) to \(K_M\)-invariant solutions of the spin-$|s|$ zero-rest-mass equations on Minkowski space. For a field of spin-$|s|$ the Teukolsky components have spin weight $\pm|s|$, and in the Kinnersley tetrad they are
\begin{equation}
\psi^{\Kin}_{\pm|s|}=\frac{1}{d_-}\Big(\frac{b\rho}{d_-^2}\Big)^{|s|}\Big(\frac{\tan(\theta/2)}{x+b}\Big)^{\pm|s|}\,\Phi^M(\pi_\mp,\dots,\pi_\mp),
\end{equation}
where \(\Phi^M\) is a $K_M$-invariant  flat-space field, \(\pi_\pm\) are the principal spinors of Kerr, \(b=\sqrt{m^2-a^2}\), and \(x=r-m\), \(\Delta=x^2-b^2\), \(\rho=\sqrt\Delta\sin\theta\), \(d_-=x+b\cos\theta\)
are functions of the Boyer--Lindquist \(r,\theta\) coordinates, and \(\psi^{\Kin}_{-|s|}\) is normalised as in \S\ref{sec:kerrperts}. Combined with the Penrose transform, this gives every stationary Teukolsky scalar as a contour integral of an arbitrary function \(\mathcal G\) on \(\mathbb{PT}/\tilde{K}_M\):
\begin{equation}
\psi^{\Kin}_s=
\frac{1}{2\pi i\,\Delta^{s/2}}
\oint\mathcal G(\gamma,\eta)
                  \frac{d\zeta}{\zeta^{s+1}},
\end{equation}
where $(\gamma,\eta)$ are expressed in terms of the Riemann-sphere coordinates $\zeta$ and the coordinates $(r,\theta,\varphi)$ via the minitwistor incidence relations
\eqref{eq:projected-incidence-EW}, with $\gamma=z+\tfrac12\rho(\zeta-\zeta^{-1})$ in the Weyl--Papapetrou coordinates $(\rho,z)$.
See \eqref{eq:main} for more details. Many simple examples can be computed directly such as point sources and their multipoles.

Symmetries of zero-rest-mass fields on flat spacetime that commute with \(K_M\) therefore act on stationary perturbations of Kerr, and in \S\ref{sec:symmetries} we consider those that act directly on the Teukolsky components above, and show that they account for the static symmetries of the perturbation theory of Kerr found in the literature. The conformal symmetries of Minkowski space that commute with \(K_M\) give the static near-zone symmetries of \cite{Hui:2022vbh}. Simple second-order twistor operators give the angular Teukolsky operator and the static spin-raising, spin-lowering and ladder operators of \cite{Hui:2021vcv,Hui:2022vbh,Berens:2025okm}. We use this to identify the separable solutions, which are not elementary in our framework.

In \S\ref{sec:ostdtwistors} we turn to the more general twistor theory of the OSTD class. The usual twistor Lax pair \(\lambda^{\alpha}\nabla_{\alpha\dot{\alpha}}\) on the projectivised spin bundle is obstructed by the non-zero type-D Weyl spinor, and there is no 3-dimensional twistor space. We show how the Ehlers transformation transforms  the Lax pair to provide a rank-three Lax distribution on the spin bundle that includes the lift of the Killing vector. Write \(\phi^{\alpha\beta}\) for the Killing spinor and set \(\phi(\lambda)
= \phi^{\alpha\beta}\lambda_{\alpha}\lambda_{\beta}/(2\phi_{\gamma\delta}\phi^{\gamma\delta})\). Then the vector fields
\begin{equation}
v_{\dot{\alpha}} = \lambda^{\alpha} \tilde{\nabla}_{\alpha\dot{\alpha}} + 2 \phi(\lambda) K_{\beta\dot{\alpha}} \frac{\partial }{\partial \lambda_{\beta}} \qquad \text{satisfy} \qquad [v_{\dot{\alpha}}, v_{\dot{\beta}}] = -2 \phi(\lambda)\, \epsilon_{\dot{\alpha}\dot{\beta}}\, \tilde{K},
\end{equation}
and together with the lift \(\tilde{K}\) of \(K\) to the spin bundle, they span an involutive distribution. The quotient of the projective spin bundle by this distribution is the minitwistor space. Since the \(v_{\dot{\alpha}}\) do not close amongst themselves, there is no full twistor space. The minitwistor space is a complex surface whose rational curves with normal bundle $\mathcal{O}(2)$ correspond to the points of the three-dimensional space of orbits of \(K\). The function \(\phi(\lambda)\) descends to it as a Toda section and such minitwistor spaces are governed by a solution to the \(SU(\infty)\)-Toda equation \cite{LeBrun:1991,Calderbank:2000Toda}.

Kerr and the other toric instantons in Euclidean signature have a second commuting Killing vector. With a second Killing vector the minitwistor space has a further quotient to a one-complex-dimensional microtwistor space, which is non-Hausdorff as in the stationary axisymmetric problem \cite{WoodhouseMason:1988}. The minitwistor space is then determined by cohomological data on the microtwistor space, which amounts to a single real function \(\mu\). For the toric Hermitian ALF instantons, \(\mu\) is the piecewise-linear function of the Biquard-Gauduchon classification \cite{Biquard:2021gwj}.
\Cref{sec:warddict} derives the Ward transform from Darboux coordinates on the minitwistor space. \Cref{sec:microtwistorgeometry} describes the microtwistor space and applies it to the Biquard-Gauduchon instantons. \Cref{sec:twistors-symmetries} reviews the twistor theory of self-dual spacetimes and its symmetry reductions. \Cref{sec:einsteinweyl,sec:suinftyminitwistor} treat Einstein-Weyl spaces and Toda minitwistor spaces, \Cref{sec:ktn} shows that the NUT parameter is a shift of the Toda coordinate, and \Cref{app:microtwistorcoord} constructs the microtwistor coordinate.

Finally in \Cref{sec:discussion} we provide some discussion of open problems. In particular, the stationary sector governs the static tidal response of black holes and the vanishing of the conservative static Love numbers of Kerr \cite{LeTiec:2020spy,Chia:2020yla,Charalambous:2021mea,Rodriguez:2026iot} has been linked to these hidden symmetries of the static perturbation equations \cite{Charalambous:2021kcz,Hui:2021vcv,Hui:2022vbh,Charalambous:2022rre,Combaluzier-Szteinsznaider:2024sgb,Berens:2025okm}. In a companion letter \cite{Goodenbour:2026} we use the flat space characterisation to give a mechanism for this vanishing.

\section{One-sided type-D Space-times}
\label{sec:ostd} 

A one-sided type-D (OSTD) metric is a Ricci-flat four-metric for which one Weyl spinor is type-D while the other is unconstrained. If we take the undotted (anti-self-dual) Weyl spinor to be type-D then the OSTD condition is,
\begin{equation}
\label{eq:ostdcondition}
R_{ab} = 0, \qquad \Psi_{\alpha\beta\gamma\delta} = 6\Psi_2\, o_{(\alpha} o_{\beta} \iota_{\gamma} \iota_{\delta)},
\end{equation}
with the dotted Weyl spinor general and we have normalized  \(o_{\alpha}\iota^{\alpha} = 1\).\footnote{Throughout we use the spinor and curvature conventions of Penrose and Rindler \cite{Penrose:1985bww}.
}
In Lorentz signature, the dotted and undotted Weyl spinors are complex conjugates of each other, so both are of type-D.
We will however work in greater generality, either in the complex, or in Euclidean signature where the two Weyl spinors are independent.
 We first review the Killing spinor and associated Killing vector.

By a theorem of Walker-Penrose \cite{Walker:1970un}, the algebraically special Weyl spinor \eqref{eq:ostdcondition} gives rise to the Killing spinor
\begin{equation}
\label{eq:killingspinor7}
\phi^{\alpha\beta} = - i 
Z o^{(\alpha} \iota^{\beta)}, \qquad Z^3:= -\frac{\cone }{\Psi_2}
\end{equation}
where \(\cone \) is a constant that encodes a scale. The normalisation is chosen so that \(K = \partial_t\) in \eqref{eq:htdlineelement2} below. Here the Killing spinor equation is
\begin{equation}
\label{eq:killingspinoragain}
\nabla_{\dot{\alpha}}^{(\alpha} \phi^{\beta\gamma)} = 0, \qquad \Leftrightarrow \qquad \exists K_{\alpha\dot{\alpha}} \quad \mbox{so that }\quad \nabla^\alpha_{\dot{\alpha}}\phi^{\beta\gamma} = \epsilon^{\alpha(\beta} K^{\gamma)}_{\dot{\alpha}}\, .
\end{equation}
The Ricci identities show that  \(K^a\) is a Killing vector \cite{Tod:2020ual,Hughston:1972qf}, with derivative
\begin{equation}
\label{eq:killingcurl5}
\nabla_{\alpha\dot{\alpha}} K_{\beta\dot{\beta}} = \chi_{\alpha\beta} \epsilon_{\dot{\alpha}\dot{\beta}} + \tilde{\chi}_{\dot{\alpha}\dot{\beta}} \epsilon_{\alpha\beta}, \qquad \chi_{\alpha\beta} = -\Psi_2 \phi_{\alpha\beta},
\end{equation}
for some symmetric \(\tilde{\chi}_{\dot{\alpha}\dot{\beta}}\).
So an OSTD metric always has a symmetry. The function \(Z\) is preserved by \(K\) and so descends to the space of orbits.

\subsection{The Ehlers transformation to hyperk\"ahler}
\label{sec:ehlers}
In this subsection  we give the relationship directly between one-sided type-D metrics and hyperk\"ahler metrics with a non-triholomorphic Killing vector via an Ehlers transform.
We first review the Ernst potential formulation of the stationary Einstein equations. Any Ricci-flat metric with a non-null Killing vector \(\partial_t\) can be written as
\begin{equation}\label{eq:stationaryform}
g=f\,(dt+\alpha)^2-f^{-1}h,\qquad d\chi=f^2{*_h}d\alpha,
\end{equation}
where \(f=g(\partial_t,\partial_t)\), the 1-form \(\alpha\) and the metric \(h\) live on the space \(B\) of orbits of \(\partial_t\), and the twist potential \(\chi\) exists because \(f^2{*_h}d\alpha\) is closed. The two Ernst potentials \cite{Ernst:1967wx} (as we are working in the complex) are
\begin{equation}\label{eq:ernstnu}
E=f+i\chi,\qquad \tilde E=f-i\chi\,. 
\end{equation}
 Starting with a Riemannian metric, \(E\) and \(\tilde E\) are real and independent, whereas in the Lorentzian case they are complex conjugate.

The structure induced on the orbit space can be encoded in a torsion-free \textit{Weyl connection} $D_i$ (distinct from the Levi-Civita connection $\nabla_i$ of $h$) that satisfies  $$D_ih_{jk}=2\nu_ih_{jk},$$ see  \Cref{sec:einsteinweyl}. Under conformal transformations of \eqref{eq:stationaryform} rescaling $g$ by a $t$-independent conformal factor, $g\mapsto\Omega^2g$, leads to $$(h,\nu)\mapsto(\Omega^4h,\nu+d\log\Omega^2),
$$ 
so the conformal equivalence class of  $(h,\nu)$ defines  a Weyl structure on $B$, with Weyl connection $D_i$. The specific conformal representative \eqref{eq:stationaryform} determines the pair \((h,\nu)\) with $\nu$ given by
\begin{equation}
 \nu:=d\log f+if\,{*_h}d\alpha=f^{-1}dE \, .
\end{equation}

In terms of these quantities, the vacuum equations become \cite{Ernst:1967wx,Geroch:1970nt}
\begin{equation}\label{eq:ernstvacuum}
f\,\Delta_hE=h^{ij}\partial_iE\,\partial_jE,\qquad R_{ij}=\frac{\partial_iE\,\partial_j\tilde E+\partial_i\tilde E\,\partial_jE}{4f^2},
\end{equation}
where \(R_{ij}\) is the Ricci tensor of \(h\), together with the conjugate equation for \(\tilde E\). 

The vacuum equations are invariant under the Ehlers transformation \cite{Ehlers:1957Thesis,Geroch:1970nt}
\begin{equation}\label{eq:ehlers}
(h,E,\tilde E)\longmapsto\Big(h, \, E':= \frac{\mathsf aE+\mathsf b}{\mathsf cE+\mathsf d},\, \tilde E':= \frac{\mathsf a\tilde E-\mathsf b}{\mathsf d-\mathsf c\tilde E}\Big),\qquad \mathsf a\mathsf d-\mathsf b\mathsf c=1,
\end{equation}
which holds \(h\) fixed and moves \(\nu\) by a gradient with:
\begin{equation}\label{eq:ehlersshift}
 \nu'=\nu-2\,d\log y,\qquad f'=\frac{f}{y\tilde y},\qquad dE'=\frac{dE}{y^2}\, , 
\end{equation}
where
\begin{equation} \label{eq:y-def}
    y:=\mathsf cE+\mathsf d\,,\quad \tilde y:=\mathsf d-\mathsf c\tilde E.
\end{equation}
Real parameters preserve Euclidean  reality conditions, but $\mathsf a,\mathsf d$ real and $\mathsf b,\mathsf c$ imaginary preserves Lorentzian reality. Complex parameters will lead to a generically complex 4-metric. The quantities $y$ and $\tilde y$ will play a role in Ehlers transformation laws below.

Introduce the frame \(e^0=\sqrt f\,(dt+\alpha)\), \(e^i=f^{-1/2}\hat e^{\,i}\), where \(\hat e^{\,i}\) is an orthonormal coframe for \(h\). Then the undotted (ASD) Weyl spinor \(\Psi_{\alpha\beta\gamma\delta}\) can be written as a  3-tensor \(Q_{ij}=C_{0i0j}-\tfrac i2\,\epsilon_j{}^{kl}C_{0ikl}\)  on \(B\)  which is symmetric and trace-free. For a stationary vacuum metric, it can be expressed as,
\begin{align}
Q_{ij}&=-\tfrac12\,f\big[R_{ij}+\nabla_{(i}\nu_{j)}+\nu_i\nu_j\big]_{\tf}=-\tfrac12\Big[\nabla_i\partial_jE+\frac1{2f}\,\partial_iE\,\partial_jE\Big]_{\tf}\, ,\nonumber\\
&= -\tfrac12\,f\big[\mathcal{R}_{(ij)}\big]_{\tf}
\label{eq:QEW}
\end{align}
where \(\nabla\) is the Levi-Civita connection of \(h\) with Ricci curvature $R_{ij}$, $\mathcal{R}_{ij}$ is the  Ricci curvature of the Weyl connection $D_i$, and \([\;]_{\tf}\) denotes the trace-free part. The Einstein-Weyl equation \eqref{eq:ewnu} is the vanishing of the trace-free symmetric part of $\mathcal{R}_{ij}$, so \eqref{eq:QEW} demonstrates the Jones-Tod theorem \cite{Jones:1985pla}: the spacetime is self-dual, i.e.\ \(Q_{ij}=0\), exactly when \((h,\nu)\) is Einstein-Weyl. 

Since \(\partial_iE=f\nu_i\), the second equation of \eqref{eq:QEW} gives  that \(Q_{ij}\) is the spin raised version of the Ernst 1-form; i.e. $Q=-\tfrac12\,\mathcal D(dE)$, where the spin raising operator $\mathcal{D}$ is defined by
\begin{equation}\label{eq:raise}
\qquad (\mathcal DG)_{ij}=\big[\nabla_{(i}G_{j)}+\tfrac12\,\nu_{(i}G_{j)}\big]_{\tf}.
\end{equation}
Under Ehlers transformation, one finds that \(Q_{ij}\) transforms as,
\begin{equation}\label{eq:Qlaw}
Q'_{ij}=\frac1{y^2}\Big[Q_{ij}+\frac{3\mathsf c}{2y}\big(\partial_iE\,\partial_jE\big)_{\tf}\Big].
\end{equation}
This is the form on the space of orbits of Mars' transformation law for the undotted Weyl spinor under the Ehlers group \cite{Mars:2001gd}.

\paragraph{Removing the undotted Weyl spinor for OSTD.}  We start by assembling some formulae.
\begin{lemma}
Let $g$ be OSTD and take \(\partial_t=iK\).  We have that
\begin{equation}
 dE = 2\cone  \frac{dZ}{Z^2}\, ,\qquad
Q_{ij} = \frac{3\cone }{Z^3} \left( \partial_i Z\ \partial_j Z \right)_{\tf}\, .
  \end{equation}

\end{lemma}

\noindent
{\bf Proof:} 
First by definition we have  $Z^2=2\phi_{\alpha\beta}\phi^{\alpha\beta}$ and taking its derivative using \eqref{eq:killingspinor7} gives $ZdZ=2K\lrcorner\phi$.  Then the definition of the Ernst potential gives its derivative as $dE=2 K\lrcorner (d K^\flat)^-$ where $K^\flat=g(K,\cdot)$ and the superscript ${}^-$ denotes the ASD (undotted) part.  With this,  \(dE = -4\Psi_2 K \lrcorner \phi\)  follows from  \eqref{eq:killingcurl5} and together with \eqref{eq:killingspinor7} we have our first equality. 

For the second,  \(Q_{ij}\) is  the undotted Weyl spinor $\Psi_{\alpha\beta\gamma\delta}=-6\Psi_2 \phi_{(\alpha\beta}\phi_{\gamma\delta)}/Z^2$  from \eqref{eq:ostdcondition} in a spatial basis but then $ZdZ=2K\lrcorner\phi$ gives the result. $\Box$ 

Thus for OSTD we have
\begin{equation}\label{eq:Qhtd}
E=E_0-\frac{2\cone }{Z},\qquad Q_{ij}=\frac32\,\frac{\big(\partial_iE\,\partial_jE\big)_{\tf}}{E_0-E},
\end{equation}
for some constant \(E_0\). 

This is exactly the form of an inhomogeneous term in \eqref{eq:Qlaw}, and it is the form which Mars used to characterise the Kerr-NUT family \cite{Mars:2001gd}. For the Ehlers transformation with $ (\mathsf a,\mathsf b,\mathsf c,\mathsf d)
 =\left(0,2\sqrt{\cone },-\frac1{2\sqrt{\cone }},
                       \frac{E_0}{2\sqrt{\cone }}\right)
$ we obtain
\begin{equation}\label{eq:ehlershk}
E\longmapsto E_{\mathrm{HK}}=\frac{4\cone }{E_0-E}=2Z,\qquad y=\frac{\sqrt{\cone }}{Z},
\end{equation}
the two terms cancel and \(Q_{\mathrm{HK}}=0\). 

Thus the image \(g_{\mathrm{HK}}\) is Ricci-flat with vanishing undotted Weyl spinor, i.e.\ half-flat; on a Riemannian section it is hyperk\"ahler. Its Killing vector is not triholomorphic, since the undotted part of its derivative, contracted with \(K\), is \(dE_{\mathrm{HK}}=2\,dZ\neq0\). At the level of the Weyl structure, \eqref{eq:ehlershk} holds \(h\) fixed and shifts,
\begin{equation}\label{eq:nuprime}
\nu_{\mathrm{HK}}=\nu+2\,d\log Z.
\end{equation}
Then the pair \((h,\nu_{\mathrm{HK}})\) is Einstein--Weyl.

\paragraph{The Toda line element.} Hyperk\"ahler metrics with a non-triholomorphic Killing vector are controlled by the \(SU(\infty)\)-Toda equation \cite{Boyer:1982mm}. There are coordinates \((X,Y)\) completing \(Z\) in which
\begin{equation}\label{eq:toda3}
h=e^u\left(dX^2+dY^2\right)+dZ^2,\qquad u_{XX}+u_{YY}+(e^u)_{ZZ}=0,
\end{equation}
and \(f_{\mathrm{HK}}=2/u_Z\), \(\nu_{\mathrm{HK}}=u_Z\,dZ\). 

The Ehlers transformation does not change \(h\), so \(g\) has the same Toda solution \(u\). Inverting \eqref{eq:ehlershk} with \eqref{eq:ehlersshift} gives
\begin{equation}\label{eq:Wtoda}
W := -f^{-1}=\frac{Z}{2\cone }\Big(2-Zu_Z\Big),\qquad \nu=u_Z\,dZ-2\,d\log Z=2\cone Wd\frac{1}{Z},
\end{equation}
and the twist potential \(\chi=-i(E-f)\) fixes \(\alpha\) through \(d\chi=f^2{*_h}d\alpha\). After the Wick rotation \(t\mapsto-it\), for which \(K=\partial_t\) and \(g(K,K)=W^{-1}\), we recover the Euclidean OSTD line element of \cite{Przanowski:1987ge,Tod:2020ual},
\begin{equation}
\label{eq:htdlineelement2}
g = W \left( e^u(dX^2 + dY^2) + dZ^2 \right) + W^{-1} \left( dt + i\alpha \right)^2,
\end{equation}
where \(u\) solves the \(SU(\infty)\)-Toda equation \eqref{eq:toda3}, \(W\) is fixed algebraically by \(u\) through \eqref{eq:Wtoda},
and \(\alpha\) is determined, up to the gauge freedom \(i\alpha \to i\alpha + d\beta\), \(t \to t - \beta\), by \(i\,d\alpha={*_h}\big(2\cone W^2Z^{-2}dZ-dW\big)\), with \(h\) oriented by \(dX\wedge dY\wedge dZ\).
Here \(\cone \) is the constant introduced in \eqref{eq:killingspinor7} which controls the overall scale.

Thus every OSTD metric is the Ehlers transform of a hyperk\"ahler metric with a non-triholomorphic Killing vector, with the same orbit space and orbit metric. Conversely, the inverse transformation to \eqref{eq:ehlershk}, applied to such a hyperk\"ahler metric gives an OSTD metric for any nonzero \(\cone \) and any choice of origin of \(Z\), so that, as in \cite{Przanowski:1987ge,Tod:2020ual}, every solution of \eqref{eq:toda3} determines an OSTD metric through \eqref{eq:Wtoda}--\eqref{eq:htdlineelement2}.

\subsection{A second Killing vector}
All Lorentzian type-D Ricci flat metrics have a second commuting Killing vector. 
If we have a second commuting symmetry in addition to that  from the Killing spinor, it follows (see \Cref{sec:secondcommuting} or \cite{Tod:2020ual,Ward:1990qt}) that we can take the second Killing vector to be \(\partial_Y\) without loss of generality. Solutions are then controlled by the reduced Toda equation,
\begin{equation}\label{eq:red-toda0}
u_{XX} + \left( e^u \right)_{ZZ} = 0.
\end{equation}
The Ward map \cite{Ward:1990qt} (see the end of \Cref{sec:secondcommuting}) puts such solutions in correspondence with axisymmetric solutions \(V(\rho,z)\) of the Laplace equation on \(\mathbb{R}^3\),
\begin{equation}
V_{zz} + \rho^{-1} (\rho V_{\rho})_{\rho} = 0
\end{equation}
via the map,
\begin{equation}
X=V_z,\quad Z=\rho V_\rho,\quad e^u=\rho^2.
\end{equation}
Here and throughout, $(\rho,z)$ are canonical Weyl--Papapetrou
coordinates: $\rho^2$ is the absolute determinant of the metric on the
two Killing directions $(\partial_t,\partial_Y)$, and $z$ is its harmonic
conjugate, up to an additive constant and an orientation choice.
Relative to Tod's doubled coordinates $(R_T,z_T)$ and potential $V_T$,
our convention is $R_T=2\rho$, $z_T=2z$ and
$V(\rho,z)=\tfrac12 V_T(2\rho,2z)$; $(X,Y,Z)$ are unchanged.
This map has its origins (see \Cref{sec:secondcommuting}) in the fact that for self-dual spacetimes with two commuting Killing vectors you can always quotient by a triholomorphic Killing vector first and thus work on flat minitwistor space. However, we do not need any self-duality here.

Tod \cite{Tod:2020ual} shows that an OSTD metric with two commuting Killing vectors can be expressed in terms of \(\rho,z,V(\rho,z)\) in stationary axisymmetric form,
with $J=V_{\rho z}^2+V_{zz}^2$,
\begin{equation}\label{eq:toricweylform}
 g=W^{-1}(dt+F\,dY)^2+
       W\rho^2\left[J(d\rho^2+dz^2)+dY^2\right].
\end{equation}
This uses Ward's map to give
$e^u dX^2+dZ^2=\rho^2J(d\rho^2+dz^2)$,
where $J$ determines the
Jacobian via $\det\partial(X,Z)/\partial(\rho,z)=\rho J$,
and \(W\) and \(F\) are given explicitly by
\begin{equation}
\begin{split}
W &= \frac{V_\rho}{\cone J} ( \rho J+ V_{\rho} V_{zz})\, , \qquad   \\
F &= -\frac{1}{\cone J} \left( (2H - \rho^2 V_z  )J + \rho V_{\rho}^2 V_{\rho z} \right) 
\end{split}
\end{equation}
where \(H\) is the harmonic conjugate to \(V\), i.e.
\begin{equation}
H_{\rho} = \rho V_z, \quad H_z = -\rho V_{\rho}.
\end{equation}

This is the Weyl form \cite{Weyl:1917rtf,Emparan:2001wk} for a Ricci-flat metric with two commuting Killing vectors, with canonical Weyl--Papapetrou coordinates $(\rho,z)$ \cite{Papapetrou:1953}.

\subsubsection*{The corresponding half-flat metrics}
The origin of the Ward map in the half-flat case in \cite{Ward:1990qt} is that a linear combination of the two commuting Killing vectors must be tri-holomorphic so that the half-flat metric that is in the Ehlers image of our original metric is in the Gibbons-Hawking class \cite{Gibbons:1978tef}.  We now show that this can be  given in our notation as
\begin{equation}\label{hk:ward-gh}
    g_{\mathrm{HK}}=\mathcal V^{-1}(dY-\rho V_{z\rho}\,dt)^2
       +\mathcal V(dz^2+d\rho^2+\rho^2dt^2),\qquad \mathcal V=-V_{zz}.
\end{equation}
The sign of the potential $\mathcal V=-V_{zz}$ follows from $W_{\mathrm{HK}}=u_Z/2$ below; a positive-definite real lift requires $\mathcal V>0$.

This follows as the  hyperk\"ahler lift associated to the metric \eqref{eq:htdlineelement2} is in our conventions
\begin{equation}\label{hk:toda-lift}
 g_{\mathrm{HK}}=W_{\mathrm{HK}}\bigl[e^u(dX^2+dY^2)+dZ^2\bigr]
       +W_{\mathrm{HK}}^{-1}\left(dt-\tfrac12u_X\,dY\right)^2,
 \qquad W_{\mathrm{HK}}=\tfrac12u_Z.
\end{equation}
 Then Ward's map and the axisymmetric Laplace equation give
\begin{equation}\label{hk:ward-jacobian}
 dX=V_{\rho z}\,d\rho+V_{zz}\,dz,\qquad
 dZ=\rho(-V_{zz}\,d\rho+V_{\rho z}\,dz),
\end{equation}
allowing us to deduce, setting $J=V_{\rho z}^2+V_{zz}^2$ and working where
$\rho J V_{zz}\ne0$,
\begin{equation}
 u_Z=-\frac{2V_{zz}}{\rho^2J},\qquad
 u_X=\frac{2V_{\rho z}}{\rho J}.
\end{equation}
In particular, $h=\rho^2[J(d\rho^2+dz^2)+dY^2]$ and substituting in \eqref{hk:toda-lift} and completing the square yields \eqref{hk:ward-gh}. $\Box$

\smallskip

In this metric \eqref{hk:ward-gh}, the symmetry $\partial_Y$ is the triholomorphic symmetry whereas $\partial_t$ is the original symmetry $K$ arising from the Killing spinor.
Notice also that the shift
$V\mapsto V+s\log\rho$ leaves the metric unchanged.  

\paragraph{The corresponding  Einstein--Weyl spaces:}
These are the quotients by $\partial_t$.
In the Toda representative,
\[
 h=\rho^2\left[J(d\rho^2+dz^2)+dY^2\right],\qquad
 \nu_{\mathrm{HK}}=\frac{2V_{zz}}{\rho J}(V_{zz}\,d\rho-V_{\rho z}\,dz).
\]
Indeed $\nu_{\mathrm{HK}}=u_ZdZ$, and substitution of \eqref{hk:ward-jacobian}
and $u_Z=-2V_{zz}/(\rho^2J)$ gives the second formula.
Equivalently, in the representative $h/\rho^2=J(d\rho^2+dz^2)+dY^2$ the Weyl form is
\[
 \nu_{\mathrm{HK}}-d\log\rho=\frac{(V_{zz}^2-V_{z\rho}^2)d\rho-2V_{zz}V_{z\rho}\,dz}{\rho J}.
\]
These formulas hold where $\rho J\ne0$;
the hyperk\"ahler lift used to derive them also needs $V_{zz}\ne0$.

Since all Lorentzian type D metrics have two symmetries, this will be sufficient to characterize all these cases later, and up to analytic continuation this also includes the toric OSTD gravitational instantons. For these, the potentials $V$ were determined in \cite{Biquard:2021gwj}.  These were  determined in terms of the function
\begin{equation}
    \mu(z):=\lim_{\rho\to 0} \rho V_\rho\, ,
\end{equation}
which was  shown to be piecewise linear in $z$ with at most three discontinuities in its first derivative
\begin{equation}
\mu(z)=Z_0-\sum_j q_j|z-a_j|,     
\end{equation}
and its slope jumps
are $-2q_j$. We therefore see that the corresponding half-flat metrics in their Ehlers orbit must have Gibbons-Hawking potentials of the form
\begin{equation}\label{eq:grav-inst-pots}
    V_{zz}=\sum_{i=1}^3\frac{q_i}{d_i},\qquad d_i:=\sqrt{\rho^2+(z-a_i)^2},\qquad \mathcal V=-\sum_{i=1}^3\frac{q_i}{d_i}.
\end{equation}
for various values of $\{a_i,q_i\}$. Furthermore $Z_\rho=-\rho V_{zz}$ gives
\begin{equation}
    Z=Z_0-\sum_i q_id_i\, .
\end{equation}

    For Lorentzian Kerr-NUT we have $q_3=0$ so two centres without loss of generality at $z=\pm b$ and we find $b^2=m^2+n^2-a^2$ with $Z_0=m-in$ and  $q_\pm =-\tfrac12(1\pm ia/b)$.
Thus  $n$ enters only through $b$ and the constant in $Z_0$.\footnote{ For Euclidean signature 
parameters replace $ia$ by $a_E$ and use $b^2=m^2+a_E^2-n_E^2$.}

For Plebanski-Demianski and Chen-Teo all three $q_i$ will generically be nonzero. We can therefore completely characterize the corresponding Einstein-Weyl spaces as those arising from the $\partial_t$ symmetry reduction of the metrics \eqref{hk:ward-gh} with $V_{zz}$ given by \eqref{eq:grav-inst-pots}. This multi-centre form of the toric OSTD metrics, with two centres for Kerr-NUT and three for Chen-Teo and Plebanski-Demianski, was obtained in \cite{Chen:2026wqp}, where the multi-centre Gibbons-Hawking metrics appear as a limit in which the type-D Weyl spinor vanishes. 

\subsection{The Ehlers transform for stationary perturbations}
\label{sec:ehlersperts}

Our key application for the minitwistor space will be to  provide an integral formula for stationary  black-hole perturbations.  We will be restricted to stationary ones as we will already have quotiented by  the time-like Killing vector. The key result we will use is that  such  stationary perturbations transform simply under Ehlers transformations and so can be computed first on the hyperk\"ahler metric \(g_{\mathrm{HK}}\) of \S\ref{sec:ehlers}, and then Ehlers transformed back. For Kerr this will reduce them to invariant fields on Minkowski space. In this subsection we prove  this systematically for all stationary solutions to the Teukolsky equations for all spins. This will be used to obtain the minitwistor integral formula in the next section.

We use $s\in\{0,\pm1,\pm2\}$ for the signed Teukolsky spin weight, with  spin $|s|$ so that $|s|=0,1,2$ describes a massless
scalar, a test Maxwell field and linearised gravity i.e.\ the scalar \(\Phi\), \(\Phi_{\alpha\beta}\) or \(\delta\Psi_{\alpha\beta\gamma\delta}\) respectively.

 We work in a dyad fixed by \(h\) alone. Let \(\mathfrak m_\pm=e^{-u/2}(\p_X\pm i\p_Y)\) be \(h\)-null vectors tangent to the surfaces \(Z=\mathrm{const}\), with \(h(\mathfrak m_+,\mathfrak m_-)=2\),  see for example for  Kerr \eqref{eq:hdyad}.
The Killing vector \(K_{\alpha\dot\alpha}\) can be used to identify dotted with undotted spinors up to scale, and hence  null vectors on \(B\) with squares of undotted spinors, and we normalise the principal spinors by
\begin{equation}\label{eq:hdyadspinors}
o^\alpha o^\beta K_\beta{}^{\dot\alpha}\partial_{\alpha\dot\alpha}=\tfrac12f\,\mathfrak m_+,\qquad \iota^\alpha\iota^\beta K_\beta{}^{\dot\alpha}\partial_{\alpha\dot\alpha}=-\tfrac12f\,\mathfrak m_-\qquad(\mathrm{mod}\ \partial_t),
\end{equation}
so that \(o_\alpha\iota^\alpha=1\). For a spin-$|s|$ field  \(\Phi_{\alpha_1\cdots\alpha_{2|s|}}\) on $h$, the extremal components in this dyad are 
\[
\psi^h_{|s|}=\Phi_{\alpha_1\cdots\alpha_{2|s|}}o^{\alpha_1}\cdots o^{\alpha_{2|s|}}\, , \qquad \psi^h_{-|s|}=\Phi_{\alpha_1\cdots\alpha_{2|s|}}\iota^{\alpha_1}\cdots\iota^{\alpha_{2|s|}}\, .\] 
Since the dyad depends only on \(h\), the same dyad can be used on any metric with orbit metric \(h\).

The Ehlers transformation \eqref{eq:ehlers} acts on stationary perturbations through their potentials:
\begin{itemize}
\item[\(|s|=0\):] the field \(\Phi\) itself, unchanged.
\item[\(|s|=1\):] the  potential $U$, whose differential is the contraction of the undotted (ASD) Maxwell two-form with $\partial_t$; the field is its spin raising \(dU\). If \(U\) solves Maxwell's equations on \(g\),  with $y$ as in \eqref{eq:y-def}, \(U/y\) solves them on the Ehlers transform \(g'\). Thus \(U\mapsto U/y\); this is the action on test fields of Kinnersley's symmetry group of stationary Einstein-Maxwell theory \cite{Kinnersley:1977pg}.
\item[\(|s|=2\):] the Ernst potential, with \(dE\mapsto dE/y^2\). The field is then its spin raised version, the Weyl spinor, as given in \eqref{eq:raise}.
\end{itemize}
Thus the factor \(y^{-|s|}\) is needed to transform  the potential. The field itself need not transform homogeneously, since it picks up terms from the spin raising derivatives acting on \(y\). However, for the \textit{extremal} components these terms vanish. These components are those obtained by derivatives  along \(\mathfrak m_+\) (or \(\mathfrak m_-\) for spin weight $-|s|$), and by \eqref{eq:Qhtd} \(y\) is a function of \(Z\) alone, while \(\mathfrak m_+\) and \(\mathfrak m_-\) are tangent to \(Z=\mathrm{const}\), so \(\mathfrak m_+(y)=\mathfrak m_-(y)=0\).

For \(|s|=1\), \(\psi^h_1=\mathfrak m_+(U)\), and \(\mathfrak m_+(U/y)=\mathfrak m_+(U)/y\). For \(|s|=2\), \(\psi^h_2\propto Q(\mathfrak m_+,\mathfrak m_+)\), and contracting \eqref{eq:Qlaw} with \(\mathfrak m_+\) gives
\begin{equation}
Q'(\mathfrak m_+,\mathfrak m_+)=\frac{1}{y^2}\Big[Q(\mathfrak m_+,\mathfrak m_+)+\frac{3\mathsf c}{2y}\,\mathfrak m_+(E)^2\Big].
\end{equation}
By \eqref{eq:Qhtd}, \(Q(\mathfrak m_+,\mathfrak m_+)\) and \(\mathfrak m_+(E)\) both vanish on the background, so to first order \(\delta Q'(\mathfrak m_+,\mathfrak m_+)=y^{-2}\,\delta Q(\mathfrak m_+,\mathfrak m_+)\). This is gauge invariant because \(\Psi_0=\Psi_1=0\) on the background. Hence, for \(|s|=0,1,2\),
\begin{equation}\label{eq:prop}
\psi'^{\,h}_{\pm|s|}=y^{-|s|}\,\psi^h_{\pm|s|}.
\end{equation}

Now take the Ehlers transformation \eqref{eq:ehlershk} with \(y=\sqrt{\cone }/Z\). Its image \(g_{\mathrm{HK}}\) has vanishing undotted Weyl spinor, so the linearised Bianchi identity 
\[
\nabla^{\alpha\dot\alpha}\delta\Psi_{\alpha\beta\gamma\delta}=-(\delta\nabla^{\alpha\dot\alpha})\Psi_{\alpha\beta\gamma\delta}
\] 
has no source, and the image of a true perturbation is a \textit{zero-rest-mass field} on \(g_{\mathrm{HK}}\), as it is for \(|s|\le1\). By \eqref{eq:prop},
\begin{equation}\label{eq:propEW}
\psi^h_{\pm|s|}=\frac{{\cone }^{|s|/2}}{Z^{|s|}}\,\psi^{\mathrm{HK},h}_{\pm|s|}.
\end{equation}
Stationary zero-rest-mass fields on \(g_{\mathrm{HK}}\) are governed by equations on \(B\) involving only its Weyl structure \((h,\nu_{\mathrm{HK}})\), so they are the same, component by component in the dyad of \(h\), on any metric sharing this orbit data.

\subsection{The Kerr-NUT Einstein-Weyl space}
\label{sec:kerrtoda}
Although the associated Gibbons-Hawking hyperk\"ahler metric arising from the Ehlers transform as obtained above is unique, given an Einstein-Weyl space there are many lifts to a conformally self-dual metric in four dimensions \cite{Jones:1985pla}, one for each solution to the \emph{monopole equation} \eqref{eq:monopole}. 
It will emerge that for Kerr we can do much better than the symmetry reduction above, and we do so in such a way that transformations can be traced back to standard coordinates.  Everything below extends simply to Kerr-NUT but we set $n=0$ for simplicity.

In Lorentzian signature with convention \((+,-,-,-)\), the Kerr metric \cite{Kerr:1963ud} in Boyer-Lindquist coordinates \cite{Boyer:1966qh} is
\begin{equation}
\label{eq:riemkerr}
g = \frac{\Delta}{\Sigma} \left( dt - a \sin^2\theta\, d\varphi \right)^2 - \frac{\Sigma}{\Delta}\, dr^2 - \Sigma\, d\theta^2 - \frac{\sin^2\theta}{\Sigma} \left( (r^2 + a^2)\, d\varphi - a\, dt \right)^2,
\end{equation}
with
\begin{equation}
\Sigma = r^2 + a^2 \cos^2\theta, \quad \Delta = r^2 - 2mr + a^2\, .
\end{equation}

Both the self-dual and anti-self-dual Weyl spinors are type-D and in the adapted spinor-dyad
\begin{equation}
\Psi_2 = -\frac{m}{Z^3}, \qquad Z := r - ia\cos\theta,
\end{equation}
is the only non-vanishing component of the Weyl curvature so that \eqref{eq:killingspinor7} holds with \(\cone  = m\). The dotted Weyl spinor is its complex conjugate. The Killing vector corresponding to the Killing spinor \eqref{eq:killingspinor7} is then \(K = -i\partial_t\). In terms of \(Z\) and \(\Sigma : = Z \bar{Z}\), we have
\begin{align}
f &:= g(\partial_t, \partial_t) = \frac{P}{\Sigma} = 1 - \frac{m}{Z} - \frac{m}{\bar{Z}}, \nonumber \\
P &:= \Delta - a^2 \sin^2\theta = (Z - m)(\bar{Z} - m) - m^2.
\end{align}

\paragraph{Weyl connection on the orbit space.}
Writing \eqref{eq:riemkerr} in the form \eqref{eq:stationaryform}, the orbit data \eqref{eq:ernstnu} of Kerr is
\begin{equation}
\label{eq:kerrh}
(h,\nu_0) = \left(P \left( \frac{dr^2}{\Delta} + d\theta^2 \right) + \Delta \sin^2\theta\, d\varphi^2, \, \frac{2m\bar{Z}}{ZP} dZ 
\right),
\end{equation}
with \(h\) oriented by \(dr \wedge d\theta \wedge d\varphi\). The Ernst potential is \(E = 1 - 2m/Z\), i.e.\ \eqref{eq:Qhtd} with \(\cone  = m\) and \(E_0 = 1\), and the Ehlers transform \eqref{eq:ehlershk} which annihilates the undotted Weyl spinor has \(E_{\mathrm{HK}} = 2Z\) and 
$$
\nu_{\mathrm{HK}} = \nu_0 + 2\, d\log Z = 2(\bar{Z} - m)\, dZ/P\,.
$$

\paragraph{Toda coordinates.}
Here we follow Tod \cite{Tod:2020ual} but adapted to Lorentzian signature. Setting $b := \sqrt{m^2 - a^2}$, the Toda coordinates are
\begin{equation}
\label{eq:kerrtodacoords}
X = \log \tan\frac{\theta}{2} - \frac{ia}{2b} \log \frac{r - m - b}{r - m + b}, \quad Y = \varphi, \quad Z = r - ia\cos\theta\,.
\end{equation}
In these coordinates  \(h\) is in Toda form,
\begin{equation}
\label{eq:kerrtodaform}
h = e^u \left( dX^2 + dY^2 \right) + dZ^2, \qquad e^u = \Delta \sin^2\theta,
\end{equation}
and \(u\) solves the reduced Toda equation \eqref{eq:red-toda0}, with second Killing vector \(\partial_Y = \partial_{\varphi}\).

As consistency checks, note that at fixed \(X\),
\begin{equation}
u_Z = \frac{2 (\bar{Z} - m)}{P},
\end{equation}
so that \(g(K,K)^{-1} = -\Sigma/P\) agrees with \eqref{eq:Wtoda} for \(\cone  = m\). Then since \(Z(\bar{Z} - m) - P = m\bar{Z}\), the Weyl 1-form in \eqref{eq:kerrh} is
\begin{equation}
\nu_0 = u_Z\, dZ - 2\, d\log Z,
\end{equation}
confirming \eqref{eq:nuprime}. 

Transforming to the Einstein-Weyl space \((h,\nu)\) corresponding to the minitwistor space has
\begin{equation}
\label{eq:kerrphinu}
\nu = u_Z\, dZ = \frac{2(\bar{Z} - m)}{P} \left( dr + ia\sin\theta\, d\theta \right).
\end{equation}
In a standard normalisation, the Weyl--Papapetrou coordinates are
\begin{equation}
\label{eq:kerrweylpapapetrou}
(\rho,z)=\left(\sqrt\Delta\sin\theta,\,(r-m)\cos\theta\right)\, .
\end{equation}

\paragraph{A reduction from flat space-time.}
The existence of this Einstein-Weyl space demonstrates that Kerr admits a minitwistor space,  but its characterization as a reduction of a two centre Gibbons-Hawking metric turns out to be more complicated than necessary.  Although symmetry reduction gives a unique Einstein-Weyl quotient, there are many conformally self-dual spaces arising from a given Einstein-Weyl space if we relax the Ricci-flat condition. The result of Jones-Tod \cite{Jones:1985pla} as described in \S\ref{sec:SD-sym-EW} shows that a given Einstein-Weyl space arises as a symmetry reduction of many conformally-self-dual space-times parametrized by a choice of \emph{monopole} $(W,\alpha)$ on the Einstein-Weyl space satisfying \eqref{eq:monopole}. We now show that, remarkably, such a monopole  \eqref{eq:flat-monopole} can be found so that the four-dimensional space is conformally flat space-time. 

To see this,
introduce $\ell:=a/b$ and the flat quotient coordinates
$(\sigma_1,\sigma_2)$, with complex combination
\begin{equation}\label{eq:complex-sigma}
 \sigma:=\sigma_1+i\sigma_2 .
\end{equation}
On the real patch $\bar\sigma=\sigma_1-i\sigma_2$ and
$|\sigma|^2=\sigma_1^2+\sigma_2^2$; under complexification
$\sigma$ and $\bar\sigma$ are independent coordinates.
They are related to the canonical Weyl--Papapetrou
coordinates $(\rho,z)$ by the conformal mapping
\begin{equation}
 \sigma^2=\frac{z+i\rho-b}{z+i\rho+b},\qquad
 z+i\rho=b\,\frac{1+\sigma^2}{1-\sigma^2}.
\end{equation}
Thus the rod endpoints $z=\pm b$,  the two
Gibbons--Hawking centres which from \eqref{eq:kerrweylpapapetrou} correspond to the intersection points between the axis and the horizon,  are the branch
points of the square root. On the exterior real patch we have
\[
 \begin{gathered}
 d_\pm=\sqrt{\rho^2+(z\mp b)^2}=r-m\mp b\cos\theta,\\
 \sigma_1^2=\frac{(d_++d_-)^2-4b^2}{4d_-^2},\qquad
 \sigma_2^2=\frac{4b^2-(d_--d_+)^2}{4d_-^2}.
 \end{gathered}
\]
The exterior axis is mapped to $\sigma_2=0$ with $\sigma_1^2=1$ being the point at infinity and the horizon to $\sigma_1=0$.

In terms of Boyer-Lindquist these coordinates become
\begin{equation}
\label{eq:kerrflatmap}
\sigma=\frac{\sqrt\Delta+i\,b\sin\theta}{d_-},
 \qquad d_-:=r-m+b\cos\theta 
\end{equation}
with inverse
\begin{equation}
r-m=\frac{b(1+|\sigma|^2)}{|1-\sigma^2|},
 \qquad \cos\theta=\frac{1-|\sigma|^2}{|1-\sigma^2|},
\end{equation}
After a conformal rescaling, the Einstein-Weyl pair \eqref{eq:kerrtodaform}, \eqref{eq:kerrphinu} becomes
\begin{equation}
\label{eq:kerrconformal}
h = \Omega_\flat^2 h_{\ell}, \qquad \nu = \nu_{\ell} + d\log \Omega_\flat, \qquad \Omega_\flat=\frac{d_-^2}{b}=\frac{4b}{|1-\sigma^2|^2},
\end{equation}
In the new coordinates the Einstein-Weyl structure is represented by
\begin{equation}
\label{eq:hell}
  \boxed{\;h_{\ell} = \left( \sigma_1^2 - \ell^2 \sigma_2^2 \right) \left( d\sigma_1^2 + d\sigma_2^2 \right) + \sigma_1^2 \sigma_2^2\, d\varphi^2, \qquad \nu_{\ell} = \frac{2(1 + i\ell) \left( \sigma_1\, d\sigma_1 + i\ell \sigma_2\, d\sigma_2 \right)}{\sigma_1^2 - \ell^2 \sigma_2^2}\, .}
\end{equation}
i.e. \((h_\ell, \nu_\ell)\) is a different conformal representative of the same Einstein-Weyl space.

We now show that \eqref{eq:hell} is a symmetry reduction of Minkowski space. In the Rindler wedge \(x^1 > |x^0|\), take Rindler coordinates in the \((x^0,x^1)\)-plane and polar coordinates in the \((x^2,x^3)\)-plane,
\begin{equation}
x^1 \pm x^0 = \sigma_1 e^{\pm\tau}, \qquad x^2 + ix^3 = \sigma_2 e^{i\chi}
\end{equation}
then
\begin{align}
 g_M &= (dx^0)^2 - (dx^1)^2 - (dx^2)^2 - (dx^3)^2 \nonumber\\
 &= \sigma_1^2 d\tau^2 - d\sigma_1^2 - d\sigma_2^2 - \sigma_2^2 d\chi^2.
\end{align}
Next, take the boost plus rotation
\begin{equation}
\label{eq:kerrrot}
K_M = \partial_{\tau} + \ell\, \partial_{\chi}.
\end{equation}
It has invariant coordinates, \((\sigma_1, \sigma_2, \varphi)\), $\varphi:=\ell\tau-\chi$. We carry out the same procedure of putting the metric in the canonical form adapted to the Killing vector \(K_M\),
\begin{equation}\label{eq:flat-monopole}
\begin{split}
g_M &= |K_M|^2 \left( d\tau + \alpha \right)^2 - |K_M|^{-2} h_{\ell}, \qquad |K_M|^2 = \sigma_1^2 - \ell^2 \sigma_2^2, \\
  \alpha &= \frac{\ell \sigma_2^2}{\sigma_1^2 - \ell^2 \sigma_2^2}\, d\varphi, \qquad h_{\ell} = \left( \sigma_1^2 - \ell^2 \sigma_2^2 \right) \left( d\sigma_1^2 + d\sigma_2^2 \right) + \sigma_1^2 \sigma_2^2\, d\varphi^2 ,
\end{split}
\end{equation}
which is \eqref{eq:hell}. Since flat space is self-dual, this is a Jones-Tod reduction and \(|K_M|^{-2}\) must satisfy the monopole equation \(*_{h_{\ell}}(d|K_M|^{-2} + |K_M|^{-2}\nu) = i\, d\alpha\), with \(h_\ell\) oriented by \(d\sigma_1 \wedge d\sigma_2 \wedge d\varphi\). Solving for \(\nu\) gives,
\begin{equation}
\label{eq:nuellpm}
\nu = \frac{2(1 + i\ell) \left( \sigma_1\, d\sigma_1 + i\ell \sigma_2\, d\sigma_2 \right)}{\sigma_1^2 - \ell^2 \sigma_2^2} = \nu_{\ell}.
\end{equation}
So the Einstein-Weyl space \((h_{\ell}, \nu_{\ell})\) which arises from the OSTD structure of Kerr also arises as a reduction of Minkowski space by a boost plus rotation. As we will follow up in the next section, this means that its minitwistor space is a simple symmetry reduction of the twistor space of Minkowski space.

To match the four-dimensional conformal representative as well, identify \(\tau = bt\) and \(\chi = at - \varphi\), so that
Kerr's \(\partial_t = b\, K_M\), and set
\begin{equation}
\label{eq:gflat}
\begin{gathered}
g_{\mathrm{NH}}=\Omega_{\mathrm{NH}}^2 g_M,\qquad
\Omega_{\mathrm{NH}}=\frac{d_-}{b},\qquad
\Omega_\flat=b\,\Omega_{\mathrm{NH}}^2,\\
g_{\mathrm{NH}}=\Delta\,dt^2-\frac{dr^2}{\Delta}-d\theta^2
 -\sin^2\theta\,(d\varphi-a\,dt)^2.
\end{gathered}
\end{equation}
This is \(\mathrm{AdS}_2 \times S^2\) with equal radii. Its orbit data are exactly \((h,\nu)\) of \eqref{eq:kerrphinu}. It is the near-zone metric of \cite{Hui:2022vbh}, up to a constant factor and a rescaling of \(t\). 

\paragraph{Schwarzschild.} The Einstein-Weyl space depends on \((m,a)\) only through \(\ell\). At \(\ell = 0\) (Schwarzschild), \(K_M = \partial_{\tau}\) is a boost and \(\nu_{\ell} = 2\, d\log\sigma_1\) is exact. In the representative \(\sigma_1^{-4} h_{\ell}\), in which the Weyl 1-form vanishes, the metric is
\begin{equation}
\frac{d\sigma_1^2 + d\sigma_2^2 + \sigma_2^2\, d\varphi^2}{\sigma_1^2},
\end{equation}
which is hyperbolic 3-space in the Poincar\'e half-space model, with \((\sigma_2, \varphi)\) polar coordinates on the boundary plane \(\sigma_1 = 0\) (the horizon rod). That the reduction of Schwarzschild by its timelike Killing vector is hyperbolic space has been observed before \cite{Combaluzier-Szteinsznaider:2024sgb,Berens:2025okm,Rodriguez:2026iot,Hui:2022vbh}.
At \(\ell = -i\) (\(m = 0\), for which \(b = ia\)), \(\nu_\ell=2\,d\log(\sigma_1^2+\sigma_2^2)\) is again exact, and in the representative \((\sigma_1^2+\sigma_2^2)^{-4}h_\ell\), the Weyl 1-form vanishes and the metric is
\begin{equation}
\frac14 \left( dR^2 + R^2 \left( d\Theta^2 + \sin^2\Theta\, d\varphi^2 \right) \right), \qquad R=\frac{1}{(\sigma_1^2+\sigma_2^2)}, \qquad \tan\frac{\Theta}{2} = \frac{\sigma_2}{\sigma_1},
\end{equation}
which is flat \(\mathbb{R}^3\).

\paragraph{Reconstruction.}
For Schwarzschild the mass does not enter the Einstein-Weyl geometry and in general the Kerr Einstein-Weyl space encodes \((m,a)\) only through \(\ell = a/b\). The extra parameters are encoded in the monopole \eqref{eq:Wtoda} needed to determine the OSTD metric \eqref{eq:htdlineelement2} from its Einstein-Weyl space. This encodes:
\begin{itemize}
  \item \textbf{The constant \(\cone \).} Changing \(\cone \) with the Toda data held fixed rescales \(W\) and \(d\alpha\) together, and hence rescales the 4-metric and as seen above encodes the mass parameter.
  \item \textbf{The NUT parameter $n$ is the constant in the Toda $Z$-coordinate.} The Einstein-Weyl space and the Toda section \(\phi\) fix \(dZ\) but not \(Z\), whereas \(W\) contains \(Z\) undifferentiated. So shifting a \(Z\) by a constant  changes the 4-metric by changing the NUT parameter, but not the Einstein-Weyl space.
\end{itemize}
These are parameters of the Ehlers transformation \eqref{eq:ehlershk} from the hyperk\"ahler partner: \(\cone \), and the origin \(z_0\) of the Toda coordinate through \(E = E_0 - 2\cone /(Z - z_0)\); 
 the Kerr-Taub-NUT metric
 has the same Einstein-Weyl space as Kerr, with \(\ell = a/b\) and \(b^2 = m^2 - a^2 + n^2\), and Toda coordinate \(Z = x - ia\cos\theta +\cone=r-ia\cos\theta -in\) with \(x=r-m\), so that both constants are \(\cone\), see Appendix \ref{sec:ktn} for details. Thus, the Einstein-Weyl space sees just the one combination, \(\ell = a/b\) of the three parameters $(m,a,n)$ with the other two, the scale and the NUT parameter, entering only through the monopole.

\paragraph{Coordinate dictionary.}
Table~\ref{tab:kerr-coordinate-dictionary} collects the changes
between Boyer--Lindquist (BL), canonical Weyl--Papapetrou (WP)
and flat quotient coordinates. On the exterior real patch with $ b=\sqrt{m^2-a^2}>0$ take
\[
 x=r-m>b,\quad
 \Delta=x^2-b^2,\quad
 \sigma=\sigma_1+i\sigma_2,\quad
 p=\tan(\theta/2),\quad q=\sqrt{\frac{x-b}{x+b}}.
\]
All square roots are positive, $0<\theta<\pi$, and $\varphi$
is the common orbit azimuth. In the inverse BL rows, $r=m+x$.

\begingroup
\small
\setlength{\tabcolsep}{4pt}
\renewcommand{\arraystretch}{1.8}
\begin{longtable}{@{}p{.19\linewidth}p{0.77\linewidth}@{}}
\caption{Coordinate conversions etc.\ for Kerr.}
\label{tab:kerr-coordinate-dictionary}\\
\hline
Map or scalar & Formula\\
\hline
\endfirsthead
\multicolumn{2}{l}{\small Table~\thetable\ (continued)}\\
\hline
Map or scalar & Formula\\
\hline
\endhead
\hline
\endfoot
BL $\leftrightarrow$ WP &
$\displaystyle(\rho,z)=(\sqrt\Delta\sin\theta,\ x\cos\theta)\, , \qquad \displaystyle(x,\cos\theta)=
 \left(\frac{d_++d_-}{2},\frac{d_--d_+}{2b}\right)$
\\[3pt]
BL $\leftrightarrow$ flat &
$\displaystyle(\sigma_1,\sigma_2)
       =\frac1{d_-}(\sqrt\Delta,\ b\sin\theta)\, , \qquad
\displaystyle(x,\cos\theta)=
 \frac{(b(1+|\sigma|^2),\ 1-|\sigma|^2)}{|1-\sigma^2|}$\\[3pt]
WP $\to$ flat &
$\displaystyle(\sigma_1,\sigma_2)=\frac1{2d_-}
 \left(\sqrt{(d_++d_-)^2-4b^2},\
       \sqrt{4b^2-(d_--d_+)^2}\right)$\\[3pt]
Flat $\to$ WP &
$\displaystyle(\rho,z)=
 \frac{b}{|1-\sigma^2|^2}
       (4\sigma_1\sigma_2,\ 1-|\sigma|^4)$\\[3pt]
Time, azimuth &
$\displaystyle(\tau,\chi)=(bt,\ at-\varphi),\quad
 (t,\varphi)=(\tau/b,\ \ell\tau-\chi),\quad\ell=a/b$\\[3pt]
$d_\pm$  &
$\displaystyle d_\pm= \sqrt{\rho^2+(z\mp b)^2}=x\mp b\cos\theta\,, \qquad (d_+,d_-)      =\frac{2b}{|1-\sigma^2|}(|\sigma|^2,1)$\\[3pt]
BL scalars&  $p=\tan(\theta/2), \qquad q=\sqrt{(x-b)/(x+b)}\, , \qquad x=r-m$.\\[3pt]
Principal null directions &
$ \displaystyle\zeta_{\flat,+}=-\frac1{\zeta_{\flat,-}}=-\tan\frac\theta2\sqrt{\frac{r-m-b}{r-m+b}}
   =\frac{1-\sigma_1^2+\sigma_2^2-|1-\sigma^2|}
          {2\sigma_1\sigma_2},$\\[3pt]
Toda &
$\displaystyle(X,Y,Z)=
 \left(\log p-i\ell\log q,\ \varphi,\ m+x-ia\cos\theta\right) , \, e^u=\Delta\sin^2\theta=\rho^2$\\
 Conf.\ factors & $\Omega_\flat=d_-^2/b, \qquad \Omega_{\mathrm{NH}}=d_-/b\, $.
\end{longtable}
\endgroup

The Toda coordinates are generally complex on the Lorentzian
slice and require a nonzero coordinate Jacobian.
 The $\zeta_{\flat,\pm}$ are the principal null directions of the Weyl curvature in terms  of the flat
affine coordinate $\zeta_\flat=e^{i\varphi}\lambda_1/\lambda_0$
used in \S\ref{sec:kerrminitwistor}; the M\"obius map below sends them to
$\zeta=0,\infty$.

\section{Kerr minitwistor theory}
\label{sec:kerrminitwistor}

In general, the simplest examples of Toda minitwistor spaces  are those that arise as symmetry reductions of flat spacetime \cite{Calderbank:2000Toda,Araneda:2023qio} and we have seen that Kerr is in this class:
\begin{equation}
\mathcal{PT}_2 = \mathbb{PT} / \tilde{K}_M.
\end{equation}
Because of the importance of Kerr and the relative simplicity of this construction, we postpone discussion of the more general cases to \S\ref{sec:ostdtwistors}.  In this section we first use this direct construction of the reduced minitwistor space and its correspondence.  We go on to describe the Penrose transform to express  stationary perturbations of Kerr via a simple contour integral formulae from minitwistor space.  This makes much of the structure of the symmetries of such solutions transparent.

\subsection{The geometry of the Kerr minitwistor space}
We relate our coordinates   $\sigma_1,\sigma_2,\tau,\chi$ to standard null coordinates so that 
\begin{equation}
 x^{\alpha\dot\alpha}=
 \begin{pmatrix}
  \sigma_1e^\tau&\sigma_2e^{i\chi}\\
  \sigma_2e^{-i\chi}&-\sigma_1e^{-\tau}
 \end{pmatrix},
\end{equation}
thereby fixing a spin frame too. With this we have flat Lorentzian metric
\[
g_M=\det(dx)=\sigma_1^2d\tau^2-d\sigma_1^2-d\sigma_2^2-\sigma_2^2d\chi^2,
\]
adopting  the $(+,-,-,-)$ convention, taking
\(\epsilon^M_{01}=1\).  The homogeneous variables
$\lambda_\alpha,\mu^{\dot\alpha}$ are still written in the
fixed flat spin frame; only the affine parameter includes
the azimuthal phase.

The twistor space for $g_M$ is $\CP^3 - \CP^1$  with homogeneous coordinates $(\lambda_\alpha, \mu^{\dot\alpha})$ with $\lambda_\alpha\neq0$ with  incidence relations
\begin{equation}
 \begin{gathered}
 \mu^{\dot\alpha}=x^{\alpha\dot\alpha}\lambda_\alpha,\\
 \begin{pmatrix}
      \mu^{\dot0} ,&
      \mu^{\dot1}
      \end{pmatrix}=
\begin{pmatrix}
    \sigma_1e^\tau\lambda_0+\sigma_2e^{-i\chi}\lambda_1 ,&
  \sigma_2e^{i\chi}\lambda_0-\sigma_1e^{-\tau}\lambda_1
 \end{pmatrix}.
 \end{gathered}
\end{equation}
 Here the boost plus rotation \eqref{eq:kerrrot}  \(K_M=\partial_{\tau}+\ell\partial_{\chi}\) lifts to \(\mathbb{PT}\) via the incidence relations to become  
\begin{equation}
\label{eq:kerrlift}
\tilde{K}_M =  \frac{1}{2}(1 - i\ell) \left( \mu^{\dot{0}} \frac{\partial }{\partial \mu^{\dot{0}}} - \mu^{\dot{1}} \frac{\partial }{\partial \mu^{\dot{1}}} \right) + \frac{1}{2}(1 + i\ell) \left( \lambda_1 \frac{\partial }{\partial \lambda_1} - \lambda_0 \frac{\partial }{\partial \lambda_0} \right).
\end{equation}

\paragraph{Invariant coordinates.}
The projectively invariant coordinates on the Kerr minitwistor
space may be chosen as
\begin{equation}\label{eq:kerrgamma}
 \gamma=b\,\frac{\lambda_0\lambda_1-\mu^{\dot0}\mu^{\dot1}}
                    {\lambda_0\lambda_1+\mu^{\dot0}\mu^{\dot1}},
\end{equation}
and
\begin{equation}\label{eq:kerr-eta}
 \eta=-\frac{\lambda_0}{\lambda_1}
              \left(\frac{\mu^{\dot0}}{\lambda_0}\right)^{1+i\ell}\, ,
\end{equation}
chosen so that $\tilde K_M\eta=\tilde K_M\gamma=0$ and have projective weight zero.   The level sets of $\gamma$ are a pencil
of invariant quadrics \cite{WoodhouseMason:1988,Araneda:2022xii}; we will see later that
the Kerr Toda divisor is at $\gamma=\infty$.
For real $\ell\ne0$ the rational invariant functions are generated
by $\gamma$ alone, so a second independent coordinate necessarily
has nonrational dependence on the flat homogeneous coordinates.
The branch in \eqref{eq:kerr-eta}, defined on a local logarithmic chart
where $\lambda_0\lambda_1\mu^{\dot0}\ne0$ gives that non-rational dependence.
However, for $\ell=0$, $\eta=-\mu^{\dot0}/\lambda_1$ is rational.

The residual rotation $\partial_\varphi=-\partial_\chi$ at fixed
$\tau$ has
\[
 \tilde K_\varphi\gamma=0,\qquad
 \tilde K_\varphi\eta=i\eta.
\]
Thus  a function of
weight $ik$ under $\tilde K_\varphi$ is
\[
 \mathcal G(\gamma,\eta)=\eta^k g(\gamma).
\]
Single-valued angular modes have integer $k$; the remaining
monodromy of the datum is specified on the chosen twistor charts.

\paragraph{Toda section and symplectic form.}
This minitwistor space can be characterised as corresponding to a solution to the SU$(\infty)$-Toda equation when there exists a \textit{Toda section} $\phi$, a global section of 
\(\mathcal{O}(2)\), which defines also a holomorphic symplectic structure with double poles (see \Cref{sec:suinftyminitwistor}).  This line bundle can be defined in general as the square root of the anti-canonical bundle, but here it is simply the bundle of functions of homogeneity degree 2.  In general the section is  obtained  as $\phi=\phi^{\alpha\beta}\lambda_\alpha\lambda_\beta$ where  $\phi^{\alpha\beta}$ is the 3d reduction of the Killing spinor contracted into the spinor coordinates $\lambda^\alpha$ on the spin bundle.  Such sections correspond to homogeneity degree two functions on twistor space, and to descend to $\mathcal{PT}_2$ it must be    
invariant under \(\tilde{K}_M\).  This invariance condition gives a one-parameter family of Toda sections up to scale on the Kerr minitwistor space $\mathcal{PT}_2$ 
given by 
$$
\phi\propto c\lambda_0\lambda_1+\mu^{\dot0}\mu^{\dot1}=\frac{(c-1)\gamma+(c+1)b}{\gamma+b}\lambda_0\lambda_1.
$$ 
Letting  \(c \to \infty\)  gives the Toda section \(\lambda_0 \lambda_1\)  corresponding to the flat metric upstairs but we wish to find that corresponding to Kerr.

To identify the value of \(c\) that gives Kerr's Toda section, recall that the Toda conformal representative is the one in which \(\phi_{\alpha\beta} \phi^{\alpha\beta}\) is constant in the Toda conformal scale (Appendix \ref{sec:suinftyminitwistor}) where \(\phi_{\alpha\beta} \lambda^{\alpha} \lambda^{\beta}\) is the Toda section restricted to a twistor line. Using the incidence relations, we can write the section as 
\[
\phi_{\alpha\beta}(\sigma_1,\sigma_2) \lambda^{\alpha} \lambda^{\beta}  = \frac{i}{\sqrt{2b}}\lambda_0\lambda_1\frac{(c-1)\gamma+(c+1)b}{\gamma+b}\, .
\]
The incidence relations above give 
\begin{equation}
\left.\phi_{\alpha\beta}\phi^{\alpha\beta}\right|_{h_\ell}=\frac{(c-\sigma^2)(c-\bar\sigma^2)}{4b}.
\end{equation}
This is computed in the flat conformal scale  \(h_\ell\)  since the \(\lambda_\alpha\) are spinors of flat space, and not in Kerr's Toda scale. Since \(\phi_{\alpha\beta}\) has conformal weight \(\frac32\) and \(\epsilon_{\alpha\beta}\) weight \(1\), \(\phi_{\alpha\beta} \phi^{\alpha\beta}\) has weight \(1\), in Kerr's Toda conformal scale \(h = \Omega_\flat^2 h_\ell\) it becomes
\begin{equation}
 \begin{aligned}
 \phi_{\alpha\beta}\phi^{\alpha\beta}
 &=\frac{\Omega_\flat}{4b}(c-\sigma^2)(c-\bar\sigma^2)\\
 &=\frac{[(c-1)z+(c+1)b]^2+(c-1)^2\rho^2}{4b^2}\, .
 \end{aligned}
\end{equation}
This is constant only for \(c = 1\), where it equals \(1\), and so Kerr's Toda section is
\begin{equation}
\label{eq:kerrtodasection}
 \frac{i}{\sqrt{2b}} \phi \, , \qquad \phi= \lambda_0 \lambda_1 + \mu^{\dot{0}} \mu^{\dot{1}} =  \frac{2b}{\gamma+b}\lambda_0\lambda_1 \,.
\end{equation}
For simplicity we remove the constant and use  $\phi$ as the Kerr Toda section  from hereon.

This minitwistor space is thus equipped with a meromorphic 2-form, holomorphic and symplectic away from the Toda divisor, by cancelling the projective weight of the remnant of the flat twistor space volume form with the Kerr Toda section,
\begin{equation}
\label{eq:kerrsymp}
\omega := -\frac{2b\,\tilde{K}_M\lrcorner D^3Z}{\phi^2}
             =\frac{d\eta}{\eta}\wedge d\gamma,
\end{equation}
where \(D^3Z = \frac{1}{3!} \epsilon_{ABCD} Z^A dZ^B \wedge dZ^C \wedge dZ^D\), with \(Z^A = (\lambda_\alpha, \mu^{\dot{\alpha}})\), is the \(\mathcal{O}(4)\)-valued volume form on \(\mathbb{PT}\).
The overall constant in \eqref{eq:kerrsymp} is that of the normalised Toda section \eqref{eq:kerrtodasection}, \((i/\sqrt{2b})^{-2}=-2b\). With it the coordinate
\eqref{eq:kerrgamma} is the Hamiltonian of the physical $\partial_\varphi$-symmetry:
\begin{equation}
 \tilde K_\varphi\lrcorner\omega
 =\frac{\tilde K_\varphi\eta}{\eta}\,d\gamma=i\,d\gamma.
\end{equation}
Thus $\gamma$ descends to the one-dimensional \textit{microtwistor} space defined to be the further reduction $\mathcal{PT}_2/\tilde K_\varphi$.
The  twistor lines provide a branched (double) cover of the $\gamma$ Riemann sphere branching at  $z\pm i\rho$.  The  rod endpoints correspond to
$\gamma=\pm b$ and  $\gamma=\infty$ is the Kerr Toda divisor where the symplectic form \eqref{eq:kerrsymp} has a double pole. Its residue there, at \(\zeta=0\) in the coordinate of \eqref{eq:projected-incidence-EW}, is \(dZ\) with \(Z=r-ia\cos\theta\), as in \eqref{eq:todaresidue}. We will return to this geometry in \Cref{sec:microtwistorgeometry}.

\paragraph{Schwarzschild.} At \(\ell = 0\) the weights pair up, and \(\mu^{\dot{0}}/\lambda_1\) and \(\mu^{\dot{1}}/\lambda_0\) are single-valued invariants with product $(b-\gamma)/(\gamma+b)$. The quotient has natural compactification \(\mathbb{CP}^1\times\mathbb{CP}^1\), and the minitwistor space of hyperbolic 3-space is \(\mathbb{CP}^1\times\mathbb{CP}^1\) minus the anti-diagonal \cite{Hitchin:1982vry,Atiyah:1984fe}, see  \cite{Bu:2023cef} for a review.

\subsection{An integral formula for stationary fields on Kerr}
\label{sec:kerrperts}

A  powerful consequence of having a twistor space is that one can explicitly solve linearised field equations via the Penrose transform. Ordinarily, the Penrose transform represents zero-rest-mass fields by cohomology classes of free holomorphic data on twistor space \cite{Penrose:1969ae,Eastwood:1981jy}, and deformations of the twistor space represent perturbations of the geometry itself \cite{Penrose:1976js}. An OSTD metric has only a minitwistor space, but this is enough for the perturbations invariant under its Killing vector \eqref{eq:killingspinor7}, i.e.\ the stationary perturbations. 

For Kerr, \(g_{\mathrm{HK}}\) has the same orbit data \((h,\nu_{\mathrm{HK}})\) as \(g_{\mathrm{NH}}=\mathrm{AdS}_2\times S^2\) \eqref{eq:gflat}. So \eqref{eq:propEW} gives the extremal components of a field on Kerr in terms of stationary zero-rest-mass fields on \(g_{\mathrm{NH}}\), and since \(g_{\mathrm{NH}}=\Omega_{\mathrm{NH}}^2g_M\) and the zero rest mass equations are conformally invariant, these are conformal rescalings of fields on Minkowski space:
\begin{equation}
\Phi^{\mathrm{NH}}_{\alpha_1\cdots\alpha_{2|s|}}
=\Omega_{\mathrm{NH}}^{-1}\Phi^M_{\alpha_1\cdots\alpha_{2|s|}},\qquad
\epsilon^{\mathrm{NH}}_{\alpha\beta}
=\Omega_{\mathrm{NH}}\epsilon^M_{\alpha\beta},
\end{equation}
with \(\Phi^M\) a zero-rest-mass field on Minkowski space invariant under \(K_M\).

The Teukolsky equation is written in the Kinnersley dyad. This is a rescaling of the dyad of \(h\) we introduced above in \S\ref{sec:ehlersperts} equation \eqref{eq:hdyadspinors} which here for Kerr corresponds to the triad with complex null vectors
\begin{equation}\label{eq:hdyad}
\mathfrak m_\pm=\frac{1}{\sqrt\Delta\sin\theta}\Big[\frac{\Delta\sin\theta}{P}\big(\partial_\theta-ia\sin\theta\,\partial_r\big)\pm i\partial_\varphi\Big].
\end{equation}
These relate to the Kinnersley tetrad  \cite{Kinnersley:1969zza}
\begin{gather}
l:=\Big(\frac{r^2+a^2}{\Delta},1,0,\frac a\Delta\Big),\qquad n:=\frac{1}{2\Sigma}\big(r^2+a^2,-\Delta,0,a\big),\qquad \nonumber\\
m_{\Kin}:=\frac{1}{\sqrt2\,\bar Z}\Big(ia\sin\theta,0,1,\frac{i}{\sin\theta}\Big),
\end{gather}
by the rescaling
\[
o_{\Kin}^\alpha=\varsigma\, o^\alpha\, , \qquad
\varsigma^2=\sqrt2Z/\sqrt\Delta\, .
\]
Teukolsky \cite{Teukolsky:1973ha} showed that the extremal components of the massless field equations decouple  in the Kinnersley tetrad. For a stationary field of spin weight \(s\) the equation is \(\mathcal T_s\psi^{\Kin}_s=0\) with
\begin{equation}\label{eq:teuk}
\begin{split}
\mathcal T_s:={}&\Delta^{-s}\partial_r\big(\Delta^{s+1}\partial_r\big)+\frac{1}{\sin\theta}\partial_\theta\big(\sin\theta\,\partial_\theta\big)+\Big(\frac{1}{\sin^2\theta}-\frac{a^2}{\Delta}\Big)\partial_\varphi^2\\
&+2s\Big(\frac{a}{\Delta}(r-m)+\frac{i\cos\theta}{\sin^2\theta}\Big)\partial_\varphi-s^2\cot^2\theta+s
\, .
\end{split}
\end{equation}
Teukolsky's scalars are \(\Phi\), \(\Phi^{\Kin}_0\), \(Z^2\Phi^{\Kin}_2\), \(\delta\Psi^{\Kin}_0\) and \(Z^4\delta\Psi^{\Kin}_4\), the superscript denoting components in the Kinnersley tetrad. We take
\[
\psi^{\Kin}_0=\Phi, \quad \psi^{\Kin}_{1}=\Phi^{\Kin}_0, \quad \psi^{\Kin}_{-1}=2Z^2\Phi^{\Kin}_2, \quad \psi^{\Kin}_{2}=\delta\Psi^{\Kin}_0, \quad \psi^{\Kin}_{-2}=4Z^4\delta\Psi^{\Kin}_4\, ,
\]
i.e.\ Teukolsky's scalars for \(s\geq0\) and \(2^{|s|}\) times them for \(s<0\). Since \eqref{eq:teuk} is linear these satisfy the same equations. The factor \(2^{|s|}\) compensates the \(\tfrac12\) in \(n\), so that the two extremal components are related symmetrically to the components in the \(h\) dyad:
\[
\psi^{\Kin}_{\pm|s|}=\big(\sqrt2\,Z\big)^{|s|}\,\Delta^{\mp|s|/2}\,\psi^h_{\pm|s|}.
\]
Finally, we express $o^\alpha, \iota^\alpha$ in the constant spin frame of
Minkowski space, where the flat space fields $\Phi^M$ live. By stationarity it
suffices to work on $\tau=0$. Holding $\zeta_\flat$ fixed using 
\eqref{eq:kerr-affine-zeta}, the Lie transported principal spinors are
\begin{equation}
\pi_\mp^\alpha=(-e^{-i\varphi/2}\zeta_{\flat,\mp},e^{i\varphi/2})\, , \qquad 
\zeta_{\flat,+}=-\frac1{\zeta_{\flat,-}}=-\tan\frac\theta2\sqrt{\frac{r-m-b}{r-m+b}},
\end{equation}
and to normalize so that \(o_\alpha\iota^\alpha=1\), we write 
\[o^\alpha=\varkappa\,\pi_-^\alpha, \qquad  \iota^\alpha=-(\varkappa/\zeta_{\flat,+})\,\pi_+^\alpha, \qquad \varkappa^2=\frac{b(x-b)(1-\cos\theta)}{2d_-^2}\, .\] 
Combining the three steps (Kinnersley tetrad, conformal
rescaling, and flat-space dyad), the factors of \(Z\) cancel.
In BL coordinates we obtain, up to a common constant for each
physical spin $|s|$,  

\begin{equation}\label{eq:chain}
\psi^{\Kin}_{\pm|s|}=\frac{1}{d_-}\Big(\frac{b\rho}{d_-^2}\Big)^{|s|}\Big(\frac{\tan(\theta/2)}{x+b}\Big)^{\pm|s|}\Phi^M(\pi_\mp,\dots,\pi_\mp),
\end{equation}
with \(\rho=\sqrt\Delta\sin\theta\). So every stationary solution of Teukolsky's equations comes from a zero-rest-mass field on Minkowski space which is invariant under \(K_M\).

The factors here are \(b\rho/d_-^2=\sigma_1\sigma_2\) and \(\tan(\theta/2)/(x+b)=-\zeta_{\flat,+}/\sqrt\Delta\).

\smallskip

\paragraph{The integral formula.}\label{sec:integralformula}
The standard negative helicity flat space massless field  Penrose transform formula is
\cite{Penrose:1969ae,Eastwood:1981jy,Penrose:1986ca},
\begin{equation}\label{eq:penrose}
 \Phi_{\alpha_1\cdots\alpha_{2|s|}}(x)
 =\frac{1}{2\pi i}\oint
 \lambda_{\alpha_1}\cdots\lambda_{\alpha_{2|s|}}\,
 f_{|s|}\big(x^{\alpha\dot\alpha}\lambda_\alpha,\lambda_\beta\big)
 \lambda_\gamma d\lambda^\gamma .
\end{equation}
In this $f_{|s|}$ is required to be of homogeneity degree $-2|s|-2$.  The Toda section is invariant of weight 2, and  so for $f$ to be $\tilde K_M$ invariant, we take it to be
\begin{equation}\label{eq:data}
 f_{|s|}=-\frac{2b\,\mathcal G(\gamma,\eta)}{\phi^{|s|+1}},
 \qquad
 \phi=\lambda_0\lambda_1+\mu^{\dot0}\mu^{\dot1}.
\end{equation}
 The arbitrary holomorphic
function $\mathcal G$ is defined on an appropriate overlap of charts associated to some open cover of
minitwistor space. We now reduce the formula to minitwistor space.  To do so, we need to project and adapt the incidence relations. 

\paragraph{Projected incidence relations.}
Points of space-time correspond to lines, i.e., Riemann spheres in twistor space and hence by projection  rational curves $\CP^1$s in minitwistor space. Starting from the flat space version, we can   parametrize the Riemann spheres with the $\tilde K_\varphi$-invariant
affine coordinate
\begin{equation}\label{eq:kerr-affine-zeta}
 \zeta_\flat=e^{i\varphi}\frac{\lambda_1}{\lambda_0},
 \qquad
 \lambda_\alpha d\lambda^\alpha=-e^{-i\varphi}d\zeta_\flat
 \quad(\lambda_0=1).
\end{equation}
Here $d$ is taken along the twistor line at fixed spacetime point.
In the chart $\lambda_0=1$, on $\tau=0$ and $\chi=-\varphi$, we have
\begin{equation}
\lambda_\alpha=(1,e^{-i\varphi}\zeta_\flat),\qquad  (\mu^{\dot0},\mu^{\dot1})
   =\big(\sigma_1+\sigma_2\zeta_\flat,\
                 e^{-i\varphi}(\sigma_2-\sigma_1\zeta_\flat)\big).
\end{equation}
The projected line is therefore
\begin{equation}\label{eq:projected-incidence-flat}
 \begin{aligned}
 \gamma(\zeta_\flat)&=
 b\,\frac{\zeta_\flat-(\sigma_1+\sigma_2\zeta_\flat)(\sigma_2-\sigma_1\zeta_\flat)}
           {\zeta_\flat+(\sigma_1+\sigma_2\zeta_\flat)(\sigma_2-\sigma_1\zeta_\flat)},\\
 \eta(\zeta_\flat)&=-e^{i\varphi}
                    \frac{(\sigma_1+\sigma_2\zeta_\flat)^{1+i\ell}}{\zeta_\flat}.
 \end{aligned}
\end{equation}
To adapt this to our geometry we perform a M\"obius transform to an affine coordinate  $\zeta$ whose $0,\infty$ give the zeroes of  the Toda section and principal null directions (or spinors) of the Killing spinor and Weyl curvature.  
On $\tau=0$, with $\lambda_0=1$, the Toda section and
principal-spinor factors are
\[
 \phi=-e^{-i\varphi}\sigma_1\sigma_2(\zeta_\flat-\zeta_{\flat,+})
                                  (\zeta_\flat-\zeta_{\flat,-}),\quad
 \lambda_\alpha\pi^\alpha_\mp
                  =e^{-i\varphi/2}(\zeta_\flat-\zeta_{\flat,\mp}), 
\]
where
$$
\zeta_{\flat,+}=-\frac1{\zeta_{\flat,-}}=-pq,
\qquad p=\tan \frac\theta2,\quad  q=\sqrt{\frac{x-b}{x+b}}, \quad x=r-m.
$$
This suggests  the M\"obius transformation
\begin{equation}\label{eq:EW-contour-change}
 \zeta=\frac{\zeta_\flat-\zeta_{\flat,+}}{1+\zeta_{\flat,+}\zeta_\flat},
 \qquad
 \zeta_\flat=\frac{\zeta+\zeta_{\flat,+}}
             {1-\zeta_{\flat,+}\zeta}.
 \end{equation}
With this, the incidence relations become
\begin{equation}\label{eq:projected-incidence-EW}
 \begin{aligned}
 \gamma(\zeta)
   &=z+\frac{\rho}{2}
        (\zeta-\zeta^{-1}),\\
 \eta(\zeta)
   &=e^{i\varphi}
      \frac{(q+p\zeta)^{1+i\ell}}
       {(pq-\zeta)
        (1+pq\,\zeta)^{i\ell}}
 \end{aligned}
\end{equation}
Here $(\rho,z)=(\sqrt\Delta\sin\theta,(r-m)\cos\theta)$ are the
Weyl--Papapetrou coordinates and, with
$d_\pm=\sqrt{\rho^2+(z\mp b)^2}$, the second expression can also be rewritten in these coordinates using
\[
 q^2=\frac{d_++z-b}{d_-+z+b},\qquad
 p^2=\frac{d_+-z+b}{d_-+z+b},\qquad
 pq=\frac{\rho}{d_-+z+b}.
\]
On the real exterior patch $\rho>0$ take $d_\pm,p,q$
positive; the complex powers use the same local logarithmic
branch as the first expression.

\smallskip

With this choice, the phases cancel between the $2|s|$ principal-spinor factors in the integral formula for the Teukolsky scalars,
the representative \eqref{eq:data}, and the measure in
\eqref{eq:kerr-affine-zeta}. Thus no additional spin-dependent
azimuthal factor appears in the reduced contour formula.
The M\"obius transformation \eqref{eq:EW-contour-change} gives
\begin{equation}\label{eq:EW-contour-jacobian}
 \frac{d\zeta_\flat}{\zeta_\flat}
       =\frac{d_-}{\gamma+b}
                     \frac{d\zeta}{\zeta}.
\end{equation}
Together with
$\gamma+b=2b\lambda_0\lambda_1/\phi$, these identities
cancel the factor $d_-^{-1}$ in \eqref{eq:chain}.
Contracting \eqref{eq:penrose} with the appropriate principal
spinors therefore yields the following.

\begin{prop}
In the local holomorphic setting, every stationary Teukolsky
scalar on Kerr has the representation
\begin{equation}\label{eq:main}
 \psi^{\Kin}_s(r,\theta,\varphi)=
 \frac{1}{2\pi i\,\Delta^{s/2}}
 \oint_{\Gamma}
       \mathcal G(\gamma,\eta)\,
          \frac{d\zeta}{\zeta^{s+1}}.
\end{equation}
Here $(\gamma,\eta)$ are expressed in terms of $\zeta$ and the space-time coordinates via the incidence relations
\eqref{eq:projected-incidence-EW}.  
\end{prop}

From here on we drop the superscript: \(\psi_s\) always denotes the Kinnersley scalar \(\psi^{\Kin}_s\).

Remarks:
\begin{itemize}
    \item The contour $\Gamma$ lies on the $\zeta$-sphere and depends on the
domain of $\mathcal G$ after substitution of the incidence relations. \item To separate $\varphi$-dependence   observe that $\mathcal G=\eta^k g(\gamma)$ picks out the azimuthal dependence $e^{ik\varphi}$ in which $k\in\mathbb Z$ for single valuedness on space-time.
\item 
When $\mathcal{G}=g(\gamma)$ the integral becomes one for the axisymmetric Laplacian in Weyl coordinates as for example discussed in \cite{WoodhouseMason:1988}. In this case  when the solution is to be regular on the axis $\rho=0$, a canonical $g(\gamma)$ can be found that can be obtained as the analytic continuation of the space-time solution restricted to the $z$-axis.
\item  For further separation, we need to identify the relevant symmetry operators on $g$ which we do in the next subsection.
\end{itemize}

The existence of this integral formula is the statement that the stationary Teukolsky equation on Kerr is completely integrable in the sense that it can be solved explicitly in terms of free data prescribed on this minitwistor space.

\subsubsection*{Elementary examples}

 \paragraph{Point sources.}  At $k=0$ and spin $|s|$ take $\mathcal G=(\gamma-c)^{-|s|-1}$. The incidence relations give
\begin{equation}
\gamma-c=\frac{\rho}{2\zeta}\,(\zeta-\zeta_c^+)(\zeta-\zeta_c^-)\, ,\qquad \zeta_c^\pm=\frac{c-z \pm d_c}{\rho}\, , \qquad d_c:=\sqrt{(z-c)^2 +\rho^2}\, .
\end{equation}
 The integrand of \eqref{eq:main} then has poles only at $\zeta_c^\pm$, and a small contour about either gives
\begin{equation}\label{eq:teukolsky-point-source}
\psi_{\pm|s|}=\frac{\Delta^{(|s|\mp|s|)/2}\,(\mp\sin\theta)^{|s|}}{d_c^{\,2|s|+1}}
\end{equation}
up to an overall constant depending on $|s|$. At $s=0$ this is $1/d_c$, the potential of a point source on the axis at $z=c$.  The cases where $k\neq 0$ can be found incorporating the appropriate contributions from the Taylor series of $\eta(\zeta)$ around $\zeta=\zeta_c^\pm$.

\paragraph{Monomial seeds.} For monomial data $\mathcal G=\eta^k\gamma^r$, with $k,r\in\mathbb Z$,
first take a positively oriented small contour $\Gamma_0$ about
$\zeta=0$. For $s=0,\ k=0$ we obtain the well-known axisymmetric solutions to the Laplacian in homogeneous polynomials in $(\rho,z)$, i.e., the Legendre polynomials with the integration performed by residues.
For $k\neq 0$
work on a patch with $\rho>0$ where $\eta$ is holomorphic
and nonzero near zero, and fix its logarithmic branch. Write
\[
 \eta(\zeta)^k=\eta(0)^k\sum_{n\ge0}C_n^{(k)}\zeta^n,
 \qquad C_n^{(k)}=0\quad(n<0),
\]
where $\eta(0)=e^{i\varphi}q^{i\ell}/p$ and $C_n^{(k)}$ is the coefficient of $\zeta^n$ in
\[
 (1+p\zeta/q)^{k(1+i\ell)}
 (1-\zeta/(pq))^{-k}
 (1+pq\,\zeta)^{-ik\ell}.
\]
These are straightforward to compute explicitly but we do not do so here.

Set $N=s+r$, with $r$ here denoting the integer exponent. Then
\begin{equation}\label{eq:monomial-principal-contour}
\begin{aligned}
 \mathcal M_{s,k}^{(r)}
 &:=\frac1{2\pi i}\oint_{\Gamma_0}
       \eta^k\gamma^r\frac{d\zeta}{\zeta^{s+1}}\\
 &=\eta(0)^k\left(-\frac\rho2\right)^r
   \sum_{\substack{j,m\ge0\\j+2m\le N}}
   \frac{(-r)_{j+m}}{j!\,m!}
   \left(\frac{2z}{\rho}\right)^j C_{N-j-2m}^{(k)}
       \qquad(N\ge0),
\end{aligned}
\end{equation}
and $\mathcal M_{s,k}^{(r)}=0$ if $N<0$. Here $(a)_n$ is the
rising factorial, with $(a)_0=1$. This is a finite sum for every
integer $r$; when $r\ge0$, terms with $j+m>r$ also vanish.
For example, suppressing the superscript $(k)$ on $C_n$,
\begin{equation}\label{eq:monomial-low-powers}
\begin{aligned}
 \mathcal M_{s,k}^{(0)}&=\eta(0)^k C_s,\\
 \mathcal M_{s,k}^{(1)}&=\eta(0)^k
   \left[zC_s+\frac\rho2(C_{s-1}-C_{s+1})\right],\\
 \mathcal M_{s,k}^{(2)}&=\eta(0)^k
   \left[\left(z^2-\frac{\rho^2}{2}\right)C_s
       +z\rho(C_{s-1}-C_{s+1})
       +\frac{\rho^2}{4}(C_{s-2}+C_{s+2})\right].
\end{aligned}
\end{equation}
The corresponding Kerr scalar is
$\psi_s[\eta^k\gamma^r]=\Delta^{-s/2}\mathcal M_{s,k}^{(r)}$
in the normalisation of \eqref{eq:main}. By linearity this also
evaluates every polynomial seed.

\paragraph{Exponential seeds.}
Let $s,k\in\mathbb Z$ and take a positively oriented small circle
$\Gamma_0$ about $\zeta=0$, inside a disc on which $\eta^k$
is holomorphic. For $c\rho\ne0$, the exponential gives an
essential singularity at zero but  the integral still extracts its
residue. This is easily seen via the Bessel generating function
\[
 e^{\frac12 t(\zeta-\zeta^{-1})}
   =\sum_{j\in\mathbb Z}J_j(t)\zeta^j
\]
which immediately gives
\begin{equation}\label{eq:weyl-bessel-axisymmetric}
 \frac1{2\pi i}\oint_{\Gamma_0}
       e^{ic\gamma}\frac{d\zeta}{\zeta^{s+1}}
 =e^{icz}J_s(ic\rho)=i^s e^{icz}I_s(c\rho).
\end{equation}
Here $I_s$ is the modified Bessel function of the first kind.
The imaginary argument follows from the minus sign in
$\gamma=z+\rho(\zeta-\zeta^{-1})/2$; the seed $e^{c\gamma}$
instead gives $e^{cz}J_s(c\rho)$.\footnote{See the
\href{https://dlmf.nist.gov/10.12.E1}{NIST DLMF, Eq.~10.12.1}
and \href{https://dlmf.nist.gov/10.27.E6}{Eq.~10.27.6}.}

For general $k$, as above we can expand
$\eta(\zeta)^k=\eta(0)^k\sum_{n\ge0}C_n^{(k)}\zeta^n$ in series about $\zeta=0$ to obtain formulae in terms of Bessel functions in series,  but we do not take these further here. 

\subsection{Symmetries}
\label{sec:symmetries}

The correspondence \eqref{eq:chain} allows one to act with symmetries of flat zero-rest-mass fields that commute with $K_M$ on stationary solutions of the Teukolsky equation on a Kerr background.
For example, a scalar wave symmetry $S$ means that
$\square_M S=S'\square_M$ for some differential operator $S'$ and
to preserve the stationary sector we also require $[K_M,S]=0$.
For a conformal Killing vector $V$ in four dimensions, the scalar operator is $S_V=V^a\partial_a+\tfrac14\partial_aV^a$
\cite[Theorems~1--3]{Eastwood:2002su}.
In particular the dilatation is
$D_\flat=x^a\partial_a=\sigma_1\partial_{\sigma_1}
+\sigma_2\partial_{\sigma_2}$, with scalar wave operator
$D_\flat+1$, with $[\square_M,D_\flat+1]=2\square_M$.

The structure of such flat-space symmetries interleaves nicely also with spin raising and lowering operators.  In four dimensions at least, the whole structure is represented on non-projective twistor space in terms of multiplication by polynomials in both the homogeneous coordinates $Z^A$ and   the derivative operators $\p_A=\p/\p Z^A$   \cite{Vasiliev:2001zy,Vasiliev:2004cm} acting directly on the twistor function $f_{|s|}$ of equation \eqref{eq:penrose}. The quadratic operators in \(Z^A\) and \(\partial_A\), irrespective of homogeneity,
\begin{equation}\label{eq:sp8}
Z^AZ^B\,,\qquad Z^A\p_B+\tfrac12\delta^A_B\,,\qquad \p_A\p_B\,,
\end{equation}
organise into \(\mathfrak{sp}(8,\mathbb C)\), which acts on massless fields of all spins at once \cite{Vasiliev:2001zy}: the \(Z^A\partial_B\) generate the conformal group, while quadrics such as \(Q_{AB}Z^AZ^B\) lower the spin by 1 and second-order operators $Q^{AB}\p_A\p_B$ raise it. 
The symmetries of the Laplacian therefore have a twistor characterisation as those polynomial differential operators in \(Z^A\) with zero projective weight.
 For example multiplying $f_{|s|}$ by homogeneous twistor functions of weight $w$ lowers spin in \eqref{eq:penrose} by spin $w/2$.  Similarly a $w$'th order differentiation with respect to the homogeneous coordinates increases spin by $w/2$.

Only the parts of this algebra that  commute with \(K_M\) act on the fields that give stationary perturbations of Kerr, and we will restrict attention further to the subset that acts locally on the Teukolsky scalars rather than the full massless field; we only wish to consider the extremal components of the spinor field in the aligned spin frame. Thus we will only consider those symmetries that can be expressed locally on these extremal components alone.  (Other valid  symmetries might be local on the set of components of the full field, but will mix in components related to the Teukolsky extremal components only by integrating the field equations.) 

To study the commutant of $\tilde K_M$ we use the form \eqref{eq:kerrlift} 
\begin{equation}
\label{eq:kerrlift1}
\tilde{K}_M =  \frac{1}{2}(1 - i\ell) \left( \mu^{\dot{0}} \frac{\partial }{\partial \mu^{\dot{0}}} - \mu^{\dot{1}} \frac{\partial }{\partial \mu^{\dot{1}}} \right) + \frac{1}{2}(1 + i\ell) \left( \lambda_1 \frac{\partial }{\partial \lambda_1} - \lambda_0 \frac{\partial }{\partial \lambda_0} \right).
\end{equation}
 The only commuting first-order conformal vector fields are the boost, rotation and dilatation,
\begin{equation}\label{eq:conf-comm}
 B=\partial_\tau,\qquad J_{23}=\partial_\chi,\qquad
 D_\flat=\sigma_1\partial_{\sigma_1}+\sigma_2\partial_{\sigma_2}.
\end{equation}
Their twistor lifts are determined by
\begin{align}
\tilde{K}_{\p_\tau+i\p_\chi} & = \mu^{\dot{0}} \frac{\partial }{\partial \mu^{\dot{0}}} - \mu^{\dot{1}} \frac{\partial }{\partial \mu^{\dot{1}}} \, ,  \quad
\tilde{K}_{\p_\tau-i\p_\chi}= \lambda_1 \frac{\partial }{\partial \lambda_1} - \lambda_0 \frac{\partial }{\partial \lambda_0} ,\nonumber \\ 
    \widetilde D_\flat&=\tfrac12\big(\mu^{\dot\alpha}\partial_{\mu^{\dot\alpha}}-\lambda_\alpha\partial_{\lambda_\alpha}\big).
\end{align}
The four distinct eigenvalues of $\tilde K_M$ tell us that, for $\ell\neq 0, \pm i$, there are no new conformal symmetries that commute beyond these, since they must correspond to elements of the Lie algebra of $sl_4$ that commute with the diagonal matrix with entries $\pm(1+i\ell), \pm (1-i\ell)$.\footnote{At \(a=0=\ell\) we see that the commutant becomes, modulo $\tilde K_M$ itself, $sl_2\times \overline{sl_2}=so(1,3)$. These are the isometries of \(H^3\), the hyperbolic space quotient of Minkowski space by a boost. These are the geometric symmetries of static Schwarzschild perturbations found in \cite{Hui:2021vcv} for spin zero and in \cite{Berens:2025okm} for spins one and two.
}

When it comes to second degree polynomials and second order operators, there are as discussed earlier two invariant polynomials in the twistor coordinates, $\lambda_0\lambda_1$ and $\mu^{\dot0}\mu^{\dot1}$ and their dual differential operators.\footnote{This is all there is because polynomial differential operators in \(Z^A\) with zero projective weight  that commute with \(K_M\)  for real \(\ell\neq0\) must  be balanced in \((\mu^{\dot0},\mu^{\dot1})\) and \((\lambda_0,\lambda_1)\) separately.
}  These all define spin lowering and raising  operators that are $\tilde K_M$ invariant but they do not all act locally on the Teukolsky components. Those that do are \(R\) and \(\phi R\phi\) below, built out of the Toda section \eqref{eq:kerrtodasection} and its inverse
\begin{align}
    \phi&=\lambda_0\lambda_1 +\mu^{\dot 0}\mu^{\dot 1}:=Q_{AB}Z^A Z^B\, , \qquad \nonumber \\ 
    R:&=-\tfrac14(Q^{-1})^{AB}\frac{\p^2}{\p Z^A\p Z^B}=-\p_{\lambda_0}\p_{\lambda_1}-\p_{\mu^{\dot 0}}\p_{\mu^{\dot 1}}\,.
\end{align}
where \(\phi\) alone does not act locally on Teukolsky components. Their commutator gives
\begin{equation}
[\phi,R]=H=\mu^{\dot\alpha}\partial_{\mu^{\dot\alpha}}+\lambda_\alpha\partial_{\lambda_\alpha}+2\, ,
\end{equation}
i.e.\ the Euler operator which gives  \(-2|s|\) acting on spin-\(|s|\) data.  Thus \(\{ \phi, R, H\}\) span an \(\mathfrak{sl}_2\) algebra. Half its Casimir is 
\[
J^2 = \phi R+\tfrac14H^2-\tfrac12H = \phi R+|s|(|s|+1)
\] 
where the second equality follows on spin \(|s|\) data via homogeneity. Here the quadric $Q_{AB}$ is the Kerr quadric defined by Penrose in \cite{Penrose:2009}.  As its notation is intended to suggest, $J^2$  defines the total angular  momentum operator of Kerr.  

\paragraph{Main claim:} These operators, together with the conformal symmetries \eqref{eq:conf-comm}, generate all the hidden local symmetries, including the spin raising and lowering operators and the ladders in \(L\) of the stationary Teukolsky equations as for example found in \cite{Hui:2021vcv,Hui:2022vbh,Berens:2025okm}. 

\medskip

To demonstrate this, we now consider the action of the above  operators and their combinations 
on both the reduced twistor coordinates and on Kerr space-time.
The authors of \cite{Hui:2021vcv} work with separated modes, so for comparison we start by separating out the dependence on $\varphi$ using  \(\mathcal G=\eta^kg(\gamma)\) in \eqref{eq:data} so  the twistor data is
\begin{equation}\label{eq:spinseeddata}
f_{|s|}[g]=-\frac{2b\eta^k }{\phi^{|s|+1}} g(\gamma) ,
\end{equation}
The spin therefore enters only through the power of \(\phi\). A single seed \(g(\gamma)\) gives a solution \(\psi_s[g]\) of the Teukolsky equation for all spins \(s\) and $\varphi$ weight $k$ via \eqref{eq:main}.

Teasing out the symmetries which act locally is done primarily to make contact with existing literature and should not obscure the simpler statement: by the integral formula \eqref{eq:main} the stationary Teukolsky equations are solved explicitly in terms of free data \(\mathcal G\), so every linear operation on \(\mathcal G\) is a symmetry, and the local symmetries below are those that happen to act as differential operators on a single Teukolsky scalar. The operators are collected in \Cref{tab:stationary-symmetries} at the end of this subsection.

\paragraph{Changing the spin at fixed seed.}
On space-time we use the operators
\begin{align}
\thorn&=\partial_r+\frac a\Delta\partial_\varphi\, , \qquad \qquad\qquad \thorn'_s=\Delta\partial_r-a\partial_\varphi+2sx\, ,\\
    \eth_s&=-\big(\partial_\theta+i\csc\theta\,\partial_\varphi-s\cot\theta\big),\quad \eth'_s=-\big(\partial_\theta-i\csc\theta\,\partial_\varphi+s\cot\theta\big).
\end{align}
For a fixed seed \(g\), the scalars of neighbouring spin are related for every integer \(s\) by
\begin{equation}\label{eq:firstorder}
\thorn\,\psi_s[g]=-\eth'_{s+1}\psi_{s+1}[g],\qquad \thorn'_s\,\psi_s[g]=\eth_{s-1}\psi_{s-1}[g].
\end{equation}
These are the massless field equations along \(\pi_\pm\) that follow from differentiating \eqref{eq:main} under the integral. Eliminating \(\psi_{s+1}[g]\) between them gives the Teukolsky operator \eqref{eq:teuk} in the factorised form
\begin{equation}\label{eq:teukfactor}
\mathcal T_s=\thorn'_{s+1}\thorn+\eth'_{s+1}\eth_s\, .
\end{equation}

On the twistor data, from \eqref{eq:spinseeddata}, multiplying by \(\phi\) lowers the spin at fixed seed, with \(\phi f_{|s|}[g]=f_{|s|-1}[g]\). This is not local on the Teukolsky scalars, since it contracts the field with \(\pi_+\) and \(\pi_-\) and so mixes in the non-extremal components.

\paragraph{Teukolsky--Starobinsky identities.} Since, for \(s\geq0\), \(\psi_s[g]\) and \(\psi_{-s}[g]\) are the two extremal components of the field with data \(f_s[g]\), they satisfy the static Teukolsky--Starobinsky identities \cite{Teukolsky:1974yv,Starobinskil:1974nkd}, which here follow by applying \eqref{eq:firstorder} \(2s\) times,
\begin{equation}\label{eq:TS}
\thorn^{2s}\,\psi_{-s}[g]=\eth'^{2s}\psi_s[g],\qquad \thorn'^{2s}\,\psi_s[g]=\eth^{2s}\psi_{-s}[g],
\end{equation}
where \(\eth^{2s}=\eth_{s-1}\cdots\eth_{-s}\), \(\eth'^{2s}=\eth'_{-s+1}\cdots\eth'_s\) and \(\thorn'^{2s}=\thorn'_{-s+1}\cdots\thorn'_s=\Delta^s\big(\partial_r-\frac a\Delta\partial_\varphi\big)^{2s}\Delta^s\), since \(\thorn'_s=\Delta^{1-s}\big(\partial_r-\frac a\Delta\partial_\varphi\big)\Delta^s\). The constants are \(1\) because of the normalisation of \(\psi_{-s}\); for Teukolsky's scalars \cite{Teukolsky:1974yv} they are \(2^{\mp s}\).

\paragraph{Symmetries at every spin.}
On Kerr the boost \(\partial_\tau\) and the rotation \(\partial_\chi\)  give \(\partial_t\) and \(\partial_\varphi\) directly and the reduction quotients by $\tau$ and hence $t$, whereas $\p_\varphi$ clearly becomes $i\eta\p_\eta$. The parameter $k$ is therefore  interchangeable with $\eta\p_\eta$. Both commute with \(\phi\) and \(R\).

As a Casimir, $J^2$ also commutes with $\phi$ and $R$, and at every spin it acts on the seed by
\begin{equation}\label{eq:seed}
J^2 f_{|s|}[g]= -\frac{2b\eta^k }{\phi^{|s|+1}} \left[\big((\gamma^2-b^2)g'\big)'+2bk(1+i\ell)\,g'-\frac{2iak^2}{\gamma+b}\,g\right].
\end{equation}
Since $J^2$ has the interpretation as the total spin/angular momentum of the field,  eigenstates of this operator correspond to the spin-weighted spherical harmonics. On space-time it acts at every spin weight as
\begin{equation}\label{eq:angular}
\big(s(s+1)-\mathcal A_s\big)\psi_s[g]=\psi_s[J^2g],
\end{equation}
where \(\mathcal A_s\) is the
angular operator part of the Teukolsky operator \eqref{eq:teuk} 
\begin{equation}\label{eq:teuk-ang}
\mathcal A_s:=\frac{1}{\sin\theta}\partial_\theta\big(\sin\theta\,\partial_\theta\big)+\frac{1}{\sin^2\theta}\,\partial_\varphi^2+\frac{2is\cos\theta}{\sin^2\theta}\,\partial_\varphi-s^2\cot^2\theta+s\, ,
\end{equation}
which follows from differentiating under the integral transform. This is a reflection of the separability
of the static Teukolsky equations with an angular eigenvalue \(L(L+1)\) independent of the spin weight.

\paragraph{Local spin raising and lowering.}
Composing \eqref{eq:firstorder} with \(J^2\) gives operators that raise and lower the spin locally. For the spacetime operators \(\mathcal{O}_s\) and \(\mathcal{O}'_{s}\) in Boyer-Lindquist coordinates,
\begin{equation}
\mathcal O_s=\thorn\,\eth_s,\qquad \mathcal O'_s=\thorn'_s\,\eth'_s,
\label{eq:spinraise}
\end{equation}
we have, for every integer \(s\),
\begin{equation}\label{eq:raiselower}
\mathcal O_s\,\psi_s[g]=\psi_{s+1}\big[(J^2-s(s+1))\,g\big],\qquad \mathcal O'_s\,\psi_s[g]=-\psi_{s-1}\big[(J^2-s(s-1))\,g\big].
\end{equation}
To see this, note that the radial and angular factors commute, so \(\mathcal O_s=\eth_s\thorn\) and \(\mathcal O'_s=\eth'_s\thorn'_s\). Then, with \eqref{eq:firstorder}, \(\eth_s\eth'_{s+1}=\mathcal A_{s+1}-2(s+1)\), \(\eth'_{s+1}\eth_s=\mathcal A_s\) and \eqref{eq:angular},
\begin{align*}
\mathcal O_s\psi_s[g]&=-\eth_s\eth'_{s+1}\psi_{s+1}[g]=\psi_{s+1}\big[(J^2-s(s+1))g\big],\\ \mathcal O'_s\psi_s[g]&=\eth'_s\eth_{s-1}\psi_{s-1}[g]=-\psi_{s-1}\big[(J^2-s(s-1))g\big].
\end{align*}
At every \(k\) and \(s\) these map solutions to solutions: \(\mathcal T_{s+1}\mathcal O_s=\mathcal O_s\mathcal T_s\) and \(\mathcal T_{s-1}\mathcal O'_s=\mathcal O'_s\mathcal T_s\).\footnote{On the Teukolsky scalars the lowering operators are the transposes of the raising ones with respect to \(\int\psi\chi\,dr\,d\cos\theta\,d\varphi\), for which \(\mathcal T_s^T=\mathcal T_{-s}\): \(\mathcal O_s^T=\mathcal O_{-s-1}\) and \(\mathcal O'^T_s=\mathcal O'_{1-s}\).}
These are the stationary spin raising and lowering operators of \cite{Hui:2021vcv,Hui:2022vbh,Berens:2025okm}.\footnote{The authors of \cite{Hui:2021vcv} work with separated modes, \(e^{ik\varphi}\,{}_sY_{Lk}(\theta)\) times a radial function. On the radial function their operators are \(\partial_r+iak/\Delta\) and \(\Delta\partial_r-iak+2sx\), the radial factors of \(\mathcal O_s\) and \(\mathcal O'_s\), up to a rescaling of the radial function, and their commutation relation for these operators is the radial form of \([\phi,R]=H\). The authors of \cite{Berens:2025okm} combine the \(a=0\) form of these operators with the angular operators \(\eth_s,\eth'_s\), which gives \(\mathcal O_s\) and \(\mathcal O'_s\) at \(a=0\).}

On the twistor data these are \(R\) and \(\phi R\phi\). Since on spin-\(|s|\) data \(\phi R=J^2-|s|(|s|+1)\) and \(\phi f_{|s|}[g]=f_{|s|-1}[g]\),
\begin{equation}
R\,f_{|s|}[g]=f_{|s|+1}\big[(J^2-|s|(|s|+1))\,g\big],\qquad \phi R\phi\,f_{|s|}[g]=f_{|s|-1}\big[(J^2-|s|(|s|-1))\,g\big],
\end{equation}
so \(\phi R\phi\) acts on the seed by the same factor in the opposite direction. It is the transpose of \(R\) with respect to the natural pairing of spin-\(|s|\) data,
\begin{equation}
B_{|s|}(F,G)=\int F\,G\,\phi^{2|s|+2}\,\omega,
\end{equation}
with \(\omega\) the symplectic form \eqref{eq:kerrsymp}, which on seeds of opposite \(k\) is \(\int g\,\tilde g\,d\gamma\) at every \(|s|\). That is, \(B_{|s|}(RF,G)=B_{|s|-1}(F,\phi R\phi\,G)\) for \(F\) of spin \(|s|-1\) and \(G\) of spin \(|s|\). Both \(R\) and \(\phi R\phi\) act locally on the Teukolsky scalars. Writing \(\psi_s[f]\) for the scalar that \eqref{eq:main} gives with data \(f\), so that \(\psi_s[g]=\psi_s[f_{|s|}[g]]\), \eqref{eq:raiselower} reads, for \(s\geq0\) in the first line and \(s\geq1\) in the second,
\begin{equation}\label{eq:dictionary}
\begin{aligned}
\mathcal O_s\,\psi_s[f]&=\psi_{s+1}[R\,f],&\qquad \mathcal O'_{-s}\,\psi_{-s}[f]&=-\psi_{-s-1}[R\,f],\\
\mathcal O'_s\,\psi_s[f]&=-\psi_{s-1}[\phi R\phi\,f],&\qquad \mathcal O_{-s}\,\psi_{-s}[f]&=\psi_{-s+1}[\phi R\phi\,f].
\end{aligned}
\end{equation}

Beginning with a stationary scalar field \(\psi_0[g_0]\), \(s\geq0\) raisings give \(\psi_s[P_s g_0]\), where \(P_s=\prod_{j=0}^{s-1}(J^2-j(j+1))\). This is an ordinary differential operator in \(\gamma\), so locally any seed can be written as \(g=P_s g_0\), and then
\begin{equation}\label{eq:potential}
\psi_s[g]=\mathcal O_{s-1}\cdots\mathcal O_0\,\psi_0[g_0].
\end{equation}
So the spin-\(s\) Teukolsky scalars are \(2s\) derivatives of a stationary scalar field \(\psi_0[g_0]\) on Kerr, which acts as a potential.

\paragraph{The dilatation at spin zero.}
 On  the minitwistor coordinates and Toda section the dilatation acts by 
\[
\widetilde D_\flat=\frac{\gamma^2-b^2}b\p_\gamma +(1+i\ell)\eta\p_\eta\, , \qquad \widetilde D_\flat \phi=\mu^{\dot0}\mu^{\dot1}-\lambda_0\lambda_1=- \frac{\gamma }b \phi . \] 
The right-hand side of the second equation does not vanish on the Toda divisor \(\phi=0\), where \(\gamma=\infty\), so $D_\flat$  does not preserve the principal spinors at $\zeta=0,\infty$ (in fact $2b\tilde D_\flat \zeta=\rho(1+\zeta^2)$). For spin $|s|\neq0$ it therefore does not act locally on the Teukolsky scalars, since it mixes the extremal components with the others. For spin $0$ it acts on the seed by
\begin{equation}
\widetilde D_\flat f_{0}= -\frac{2b\eta^k }{\phi^{1}} \left[ 
\frac{\gamma^2-b^2}{b}\partial_\gamma+\frac{\gamma}b+k(1+i\ell )\right]g(\gamma).
\label{eq:dil-seed}
\end{equation}
In Boyer-Lindquist coordinates the dilatation acts on spin $0$ as \(b^{-1}D^0_\flat\), where
\begin{align}
D^0_\flat&=\Delta\cos\theta\,\partial_r+x\sin\theta\,\partial_\theta+x\cos\theta,\nonumber\\
\mathcal T_0\, D_\flat^0&=\big(D_\flat^0+2x\cos\theta\big)\mathcal T_0 .\label{eq:ladder}
\end{align}
The stationary Kerr symmetries \(T\), \(J_{23}\) and \(J_{01}\) of  \cite{Hui:2022vbh}, which span \(\partial_t\), \(\partial_\varphi\) and \(D^0_\flat\), are exactly the (commuting) conformal symmetries of flat spacetime that commute with \(K_M\). 

The only other independent second-order operator is \([J^2,\widetilde D_\flat]\), to which we return in \eqref{eq:sigma}. At higher order every operator commuting with \(\tilde K_M\) acts on \(\psi_0\) as a polynomial in \(\partial_\varphi\), \(D_\flat^0\) and \(\mathcal A_0\).

\paragraph{Spin-\(s\) symmetries from spin zero.} Any local symmetry \(S\) at spin zero produces one at spin \(s\), \(\mathcal O_{s-1}\cdots\mathcal O_0\,S\,\mathcal O'_1\cdots\mathcal O'_s\), by lowering to spin zero, acting with \(S\) and raising again. When \(S\) commutes with \(\phi\) and \(R\) it acts on the seed directly at every spin, and needs no lowering or raising. This is the case for \(\partial_\chi\) and for \(J^2\), which at every spin weight is the angular operator \eqref{eq:angular}. \(\widetilde D_\flat\) does not commute with \(R\), and at \(s\neq0\) it does not act locally since it mixes in other components but by first lowering to spin zero, \(\mathcal O_{s-1}\cdots\mathcal O_0\,\allowbreak  D_\flat^0\,\allowbreak\mathcal O'_1\cdots\mathcal O'_s\), is a local spin-\(s\) symmetry with \(4s+1\) derivatives. For Schwarzschild it is the spin ladder symmetry of \cite[App.~F]{Berens:2025okm} for the dilatation. 

\paragraph{Ladders in \(L\) at every spin.} The remaining second-order operator \([J^2,\widetilde D_\flat]\) is, like \(\widetilde D_\flat\), not local on the Teukolsky scalars at \(s\neq0\). The combination that is local at every spin weight is the twistor operator
\begin{equation}\label{eq:sigma}
\Lambda=-4\,\mu^{\dot0}\mu^{\dot1}\partial_{\lambda_0}\partial_{\lambda_1}-E_\mu(E_\mu+2)-2J^2,\qquad E_\mu=\mu^{\dot\alpha}\partial_{\mu^{\dot\alpha}},
\end{equation}
which on spin-\(|s|\) data is \(-[J^2,\widetilde D_\flat]+2|s|\,\widetilde D_\flat\) up to a polynomial in \(\partial_\varphi\). It acts as \(b^{-1}S_s\), again up to a polynomial in \(\partial_\varphi\), where
\begin{equation}\label{eq:secondladder}
S_s=[\mathcal A_s,D^s_\flat]+2as\cos\theta\,\partial_\varphi,\qquad D^s_\flat:=D^0_\flat+s\,x\cos\theta,
\end{equation}
and \(\mathcal T_sS_s=\big(S_s-4x(\cos\theta+\sin\theta\,\partial_\theta)\big)\mathcal T_s\). Here \(D^s_\flat\) itself fails to be a symmetry at \(s\neq0\) only by
\begin{equation}\label{eq:dildefect}
\mathcal T_s\,D^s_\flat-\big(D^s_\flat+2x\cos\theta\big)\mathcal T_s=2is\,(x+ia\cos\theta)\,\partial_\varphi,
\end{equation}
which is \eqref{eq:ladder} at \(s=0\). The term in \(x\) commutes with \(\mathcal A_s\), and the term in \(\cos\theta\) is cancelled by the last term of \eqref{eq:secondladder}. On a mode \(\mathcal R(r)\,Y_L\), \(Y_L={}_sY_{Lk}e^{ik\varphi}\),
\begin{equation*}
S_s(\mathcal R\,Y_L)=\alpha_+\,(D^+_{Ls}\mathcal R)\,Y_{L+1}+\alpha_0\,\mathcal R\,Y_L+\alpha_-\,(D^-_{Ls}\mathcal R)\,Y_{L-1}
\end{equation*}
for constants \(\alpha_\pm,\alpha_0\), where \(D^\pm_{Ls}\) are the spin-\(s\) ladders of \cite[App.~D]{Hui:2021vcv}, first-order radial operators that raise and lower \(L\), with terms in \(1/(L+1)\) and \(1/L\) which they describe as `non-local looking'. These terms come from \(2as\cos\theta\,\partial_\varphi\).

\paragraph{Schwarzschild.} At \(a=0\) the weights of terms in \(\tilde K_M\) come in pairs, \(+\tfrac12\) on \(\mu^{\dot0},\lambda_1\) and \(-\tfrac12\) on \(\mu^{\dot1},\lambda_0\), and the commuting conformal symmetries enlarge to the isometries \(so(1,3)\) of \(H^3\). On twistor space, the rotations and boosts are
\begin{equation*}
\begin{aligned}
J_3&=\tfrac12(\mu^{\dot0}\p_{\mu^{\dot0}}-\mu^{\dot1}\p_{\mu^{\dot1}}+\lambda_0\p_{\lambda_0}-\lambda_1\p_{\lambda_1}),\ \ J_+=\mu^{\dot0}\p_{\lambda_1}-\lambda_0\p_{\mu^{\dot1}},\ \ J_-=\lambda_1\p_{\mu^{\dot0}}-\mu^{\dot1}\p_{\lambda_0},\\
B_3&=\widetilde D_\flat=\tfrac12(\mu^{\dot\alpha}\p_{\mu^{\dot\alpha}}-\lambda_\alpha\p_{\lambda_\alpha}),\ \ B_+=\mu^{\dot0}\p_{\lambda_1}+\lambda_0\p_{\mu^{\dot1}},\ \ B_-=\lambda_1\p_{\mu^{\dot0}}+\mu^{\dot1}\p_{\lambda_0}.
\end{aligned}
\end{equation*}
Only the rotations commute with \(\phi\) and \(R\). \(J^2\) is their Casimir,
\begin{equation}
J^2=J_3^2+\tfrac12\big(J_+J_-+J_-J_+\big),
\end{equation}
and \(\Lambda\) is also quadratic in the \(so(1,3)\) generators. In fact, on data of fixed spin, every spin-preserving operator commuting with \(\tilde K_M\) is a polynomial in the \(so(1,3)\) generators, whereas for \(a\neq0\) neither \(J^2\) nor \(\Lambda\) is a polynomial in the conformal symmetries \eqref{eq:conf-comm}. The commutators of the boosts with \(\phi\) are the quadrics \(\mu^{\dot0}\mu^{\dot1}-\lambda_0\lambda_1\), \(\mu^{\dot0}\lambda_0\) and \(\lambda_1\mu^{\dot1}\).

The boosts act locally on the Teukolsky scalars only at spin zero. For \(|s|=1,2\) they act locally instead on the potentials of \cite{Berens:2025okm}, which they obtain by reducing the action along \(\partial_t\) and dualising the vector part, giving the electric and magnetic potentials for \(|s|=1\), and the norm and twist potentials of \(\partial_t\) for \(|s|=2\). These are the real and imaginary parts of the potentials \(U\) and \(\delta E\) of \Cref{sec:ehlersperts}. Rescaled to \(v=r^{|s|}\Delta^{(1-|s|)/2}\times(\text{potential})\), where \(r^{|s|}\propto y^{-|s|}\) is the Ehlers factor of \eqref{eq:prop}, each satisfies
\begin{equation*}
\Delta_{H^3}v=(s^2-1)\,v,
\end{equation*}
for the unit hyperbolic metric \(m^2h/\Delta^2\) of \Cref{sec:kerrtoda}, so the isometries of \(H^3\) act on them directly.

\begin{table}[ht]
\centering
\small
\setlength{\tabcolsep}{4pt}
\renewcommand{\arraystretch}{1.3}
\begin{tabular}{llll}
\hline
Twistor operator & Action on \(f_{|s|}[g]\) & On Kerr & Acts on\\
\hline
\(\phi\) & \(|s|\to|s|-1\), \(g\) fixed & \eqref{eq:firstorder}, not local & changes spin\\
\(R,\ \phi R\phi\) & \(|s|\to|s|\pm1\), \(g\to(J^2-|s|(|s|\pm1))\,g\) & \(\mathcal O_s,\ \mathcal O'_s\) & changes spin\\
\(\eta\partial_\eta\) & \(g\to k\,g\) & \(-i\partial_\varphi\) & all \(s\)\\
\(J^2\) & \(g\to J^2g\), \eqref{eq:seed} & \(s(s+1)-\mathcal A_s\) & all \(s\)\\
\(\widetilde D_\flat\) & \eqref{eq:dil-seed} & \(b^{-1}D^0_\flat\) & \(s=0\)\\
\(\Lambda\) & \(-[J^2,\widetilde D_\flat]+2|s|\,\widetilde D_\flat\) & \(b^{-1}S_s\) & all \(s\)\\
\hline
\end{tabular}
\caption{The stationary symmetry operators: their action on the data \(f_{|s|}[g]\) of \eqref{eq:spinseeddata}, the corresponding operators on Kerr, and the spin weights at which they act locally on the Teukolsky scalars. For \(\Lambda\), defined in \eqref{eq:sigma}, both entries hold up to a polynomial in \(\partial_\varphi\).}
\label{tab:stationary-symmetries}
\end{table}

\subsection{Separated modes}
\label{sec:examples}

\paragraph{Polynomial seeds for separated modes.}  Separation of variables requires us to take an eigenfunction of $J^2$, $J^2f_{|s|}=L(L+1) f_{|s|}$. In terms of $g$ this requires the solution to the corresponding  hypergeometric equation obtained from \eqref{eq:seed}.  This has polynomial solutions in $\gamma$
for integers $L\ge k\ge0$; with $\mathcal G=\eta^k g_{Lk}(\gamma)$, we find
\begin{equation}\label{eq:eigenseed}
 \boxed{\displaystyle
 g_{Lk}(\gamma)=
 \left(\frac{\gamma+b}{2b}\right)^k
 \sum_{j=0}^{L-k}
   \binom{L+ik\ell}{L-k-j}\binom{L+k+j}{j}
                  \left(\frac{\gamma-b}{2b}\right)^j .}
\end{equation}
This has degree $L$, contains the factor $(\gamma+b)^k$,
and satisfies $J^2g_{Lk}=L(L+1)g_{Lk}$ for
\eqref{eq:seed}.\footnote{The equivalent Jacobi expression is
$g_{Lk}=((\gamma+b)/(2b))^L
P_{L-k}^{(k(1+i\ell),-2L-1)}((3b-\gamma)/(\gamma+b))$.
Expanding it by
\href{https://dlmf.nist.gov/18.5.E8}{DLMF 18.5.8}
gives \eqref{eq:eigenseed}.}
The first few such seeds are
\begin{equation}\label{eq:low-degree-seeds}
\begin{aligned}
 g_{00}&=1,&
 g_{10}&=\frac{\gamma}{b},&
 g_{11}&=\frac{\gamma+b}{2b},\\
 g_{20}&=\frac{3\gamma^2-b^2}{2b^2},&
 g_{21}&=\frac{(\gamma+b)(2\gamma+ia)}{2b^2},&
 g_{22}&=\frac{(\gamma+b)^2}{4b^2}.
\end{aligned}
\end{equation}
In particular $g_{L0}=P_L(\gamma/b)$, with $P_L(1)=1$,
and $g_{LL}=((\gamma+b)/(2b))^L$.

On the principal contour these seeds give separated fields,
regular on the rotation axis and, in a regular tetrad, on the
future horizon. At spin zero the axisymmetric example is exactly
\begin{equation}\label{eq:axisymmetric-polynomial-example}
 \psi_0[g_{L0}]=P_L(x/b)P_L(\cos\theta).
\end{equation}
Indeed, at the north axis $\gamma\to x$ uniformly on a fixed
small $\zeta$-circle, so the integral tends to
$g_{L0}(x)$; the angular eigenvalue fixes $P_L(\cos\theta)$.
A first non-axisymmetric example is
\begin{equation}\label{eq:dipole-polynomial-example}
 \psi_0[g_{11}]
 =-\tfrac12 e^{i\varphi}\sin\theta\,
            q^{i\ell}\left(\frac{x}{b}+i\ell\right).
\end{equation}

For every $|s|\le L$, the radial polynomial can also be written
without an implicit special function:
\begin{equation}\label{eq:separated-polynomial}
\begin{aligned}
 \psi_s[g_{Lk}]&\propto
 {}_sY_{Lk}(\theta,\varphi)\,q^{ik\ell}\Delta^{-s}\\
 &\quad{}\times
 \sum_{j=0}^{L+s}\binom{L+s}{j}
   \frac{(L-s+j)!}{L!(L-s)!}
   \left(\frac{x-b}{2b}\right)^j
   \prod_{\nu=j}^{L+s-1}(1-s+ik\ell+\nu).
\end{aligned}
\end{equation}
Here an empty product is $1$ and the proportionality constant depends
only on the mode normalisation. The finite sum is a terminating hypergeometric sum
\[
 \frac{\Gamma(L+1+ik\ell)}{L!}\,
 {}_2\mathbf F_1\left(-L-s,L-s+1;1-s+ik\ell;
                                      \frac{b-x}{2b}\right),
\]
where \({}_2\mathbf F_1(a,b;c;z)={}_2F_1(a,b;c;z)/\Gamma(c)\)
is the regularised Gauss function
(\href{https://dlmf.nist.gov/15.2.E2}{DLMF 15.2.2}).
The finite product formula remains valid at $k=0$ and $s>0$:
its first $s$ coefficients vanish, avoiding the undefined
ordinary Gauss series at $c=1-s$. For $k=s=0$ the sum is
simply the Legendre polynomial $P_L(x/b)$.

\section{Twistor theory of one-sided type-D}
\label{sec:ostdtwistors}
Now we turn to the twistor theory of the general OSTD class.
As reviewed in Appendix \ref{sec:SD-sym-EW} following \cite{Hitchin:1982vry,Jones:1985pla,Tod:1995vm}, it is well-known that 3d Einstein-Weyl spaces have a correspondence with a minitwistor space. This is a correspondence with an auxiliary two dimensional complex manifold  such that the Einstein-Weyl space arises as the moduli space of certain holomorphically embedded Riemann-Spheres.  Those  Einstein-Weyl spaces described by the $SU(\infty)$ Toda equations have minitwistor spaces that admit  a \emph{Toda section} see Appendix \ref{sec:suinftyminitwistor}, which determines  a Poisson structure or a meromorphic symplectic form with double poles. In \S\ref{sec:ostdtwistor} we give a top down definition via a Lax pair augmented by the lift of the symmetry to the spin bundle; this utilizes much of the background material spelt out in more detail in Appendices \ref{sec:twistors-symmetries} to \ref{sec:suinftyminitwistor}. In \S\ref{sec:todasymplectic} we describe the symplectic form determined by the Toda section, and in \S\ref{sec:warddict} the further reduction by a second Killing vector.

\subsection{Lax system}
\label{sec:ostdtwistor}

 We construct minitwistor spaces for OSTD spacetimes as quotients of their projectivised spin bundle by a rank 3 distribution.  We go on to show that the Killing spinor in four-dimensions reduces to give a Toda section so that it is the minitwistor space of an \(SU(\infty)\)-Toda Einstein-Weyl space.

On an OSTD metric \(g\), the ordinary Lax pair \(L_{\dot{\alpha}} = \lambda^{\alpha} \nabla_{\alpha\dot{\alpha}}\) is obstructed by Weyl curvature,
\begin{equation}
[\lambda^{\alpha} \tilde{\nabla}_{\alpha\dot{\alpha}}, \lambda^{\beta} \tilde{\nabla}_{\beta\dot{\beta}}] = -\epsilon_{\dot{\alpha}\dot{\beta}} \lambda^{\alpha} \lambda^{\beta} \Psi_{\alpha\beta\gamma\delta} \lambda^{\gamma} \frac{\partial }{\partial \lambda_{\delta}}
\end{equation}
where \(\tilde{\nabla}_{\alpha\dot{\alpha}}\) is the lift of \(\nabla_{\alpha\dot{\alpha}}\) to \(\mathbb{S}\) \eqref{eq:nablalift3}. Here and below the commutators are the covariant ones, in which \(\tilde{\nabla}\) also acts on the free dotted indices. Even modulo the lift of the Killing vector, the ordinary Lax pair is not involutive, because the Weyl structure \((h,\nu_0)\) that \(g\) induces on the space \(B\) of orbits of its Killing vector is not Einstein-Weyl (c.f.\ Jones-Tod \cite{Jones:1985pla} and \eqref{eq:QEW}).

Instead, let \(\phi^{\alpha\beta}\) be the Killing spinor \eqref{eq:killingspinor7} of \(g\), with Killing vector \(K\), and consider on its spin bundle the rank 3 system
\begin{equation}
\left\{\;v_{\dot{\alpha}} = \lambda^{\alpha} \tilde{\nabla}_{\alpha\dot{\alpha}} + 2 \phi(\lambda) K_{\beta\dot{\alpha}} \frac{\partial }{\partial \lambda_{\beta}}, \; \tilde{K}\;\right\}
\end{equation}
where \(\tilde{K}\) is the standard lift of the Killing vector \(K\) to the spin-bundle 
\begin{equation}
\label{eq:KVlift0}
\tilde{K} = K^{\alpha\dot{\alpha}} \tilde{\nabla}_{\alpha\dot{\alpha}} + \lambda^{\alpha} \chi_{\alpha\beta} \frac{\partial }{\partial \lambda_{\beta}},
\end{equation}
see also
\eqref{eq:KVlift}, with \(\chi_{\alpha\beta} = -\Psi_2 \phi_{\alpha\beta}\) and
\begin{equation}
\phi(\lambda) := \frac{\phi_{\alpha\beta} \lambda^{\alpha} \lambda^{\beta}}{Z^2}.
\end{equation}

\begin{prop}
\label{prop:laxtriple}
Let \(g\) be a one-sided type-D metric and \((h,\nu_0)\) the Weyl structure it induces on the space \(B\) of orbits of \(K\). Then on the projectivised spin bundle of \(g\):
\begin{enumerate}
\item the vector fields \(v_{\dot{\alpha}}\) and \(\tilde{K}\) satisfy
\begin{equation}
\label{eq:laxtripleclosure}
[v_{\dot{\alpha}}, v_{\dot{\beta}}] = -2 \phi(\lambda)\, \epsilon_{\dot{\alpha}\dot{\beta}}\, \tilde{K}, \qquad [\tilde{K}, v_{\dot{\alpha}}] = -{\tilde{\chi}_{\dot{\alpha}}}{}^{\dot{\beta}} v_{\dot{\beta}},
\end{equation}
so that the rank 3 distribution \(\left\{ v_{\dot{0}}, v_{\dot{1}}, \tilde{K} \right\}\) is involutive, while the Lax pair \(\left\{ v_{\dot{0}}, v_{\dot{1}} \right\}\) alone is not, and
\item its quotient \(\mathcal{PT}_2\) is the minitwistor space of the Weyl structure \((h,\nu_0+2\,d\log Z)\) on \(B\), which is therefore Einstein-Weyl.
\end{enumerate}
\end{prop}

\noindent{\bf Proof:} Under \(\nu \to \nu + \delta\nu\) at fixed \(h\), the minitwistor Lax pair changes by
\begin{equation}
\label{eq:ehlersshift5}
\lambda^{\alpha} D'_{\alpha\gamma} \to \lambda^{\alpha} D'_{\alpha\gamma} + \frac12\, \delta\nu_{\alpha\beta} \lambda^{\alpha} \lambda^{\beta} \frac{\partial }{\partial \lambda^{\gamma}},
\end{equation}
up to a multiple of the Euler vector field. The Ehlers transformation \eqref{eq:ehlershk} is the shift \(\delta\nu = \nu_{\mathrm{HK}} - \nu_0 = 2\, d\log Z\) of \eqref{eq:nuprime}. On the spin bundle of \(g\) it is built from the Killing spinor: with \(\phi_{ab} = \phi_{\alpha\beta} \epsilon_{\dot{\alpha}\dot{\beta}}\), \(Z^2 = 2\phi_{\alpha\beta} \phi^{\alpha\beta}\) and \(K \lrcorner \phi = \frac12 Z\, dZ\) from \eqref{eq:killingspinor7},
\begin{equation}
\label{eq:deltanu}
\delta\nu = \frac{4\, K \lrcorner \phi}{Z^2} = 2\, d\log Z.
\end{equation}
The rank 3 system is the lift of this shift to the spin bundle of \(g\). To see this, use \(K^{\alpha\dot\alpha}\)  with \(K_{\gamma\dot{\alpha}} K_{\beta}{}^{\dot{\alpha}} = \frac12 |K|^2 \epsilon_{\gamma\beta}\) to turn dotted indices into undotted ones
\begin{equation}
K_{\gamma}{}^{\dot{\alpha}} v_{\dot{\alpha}} = \lambda^{\alpha} K_{\gamma}{}^{\dot{\alpha}} \tilde{\nabla}_{\alpha\dot{\alpha}} - \phi(\lambda)\, |K|^2 \frac{\partial }{\partial \lambda^{\gamma}},
\end{equation}
then the first term descends to the minitwistor Lax pair of \((h, \nu_0)\) and the second to the shift \eqref{eq:deltanu}. So, modulo \(\tilde{K}\), the rank 3 system is the minitwistor Lax pair of \((h, \nu_0 + 2\, d\log Z) = (h,\nu_{\mathrm{HK}})\): the correction to the Lax pair is exactly the Ehlers transformation that removes the undotted Weyl spinor.

Using \eqref{eq:killingspinor7} and \eqref{eq:ostdcondition}, one can show that the curvature obstruction combines with other contributions to give the first of \eqref{eq:laxtripleclosure}, so that the Lax pair closes only up to \(\tilde{K}\). Direct calculation gives the second.

By \eqref{eq:laxtripleclosure} the rank 3 distribution is involutive and \(\tilde{K}\) preserves the span of the \(v_{\dot{\alpha}}\), so the \(v_{\dot{\alpha}}\) descend to an involutive rank 2 distribution on the projectivised spin bundle of \(B\). As shown above, this is the minitwistor Lax pair \eqref{eq:laxpair} of \((h,\nu_0+2\,d\log Z)\), whose integrability is the Einstein-Weyl equation (\Cref{sec:einsteinweyl}), and the quotient is the corresponding minitwistor space. $\Box$

Since the Lax pair is not involutive independently as a rank 2 distribution, there is no full twistor space.

\begin{cor}
\label{cor:todasection}
The function \(\phi(\lambda)\) descends to \(\mathcal{PT}_2\) as a non-degenerate global section of \(\mathcal{O}(2)\), a Toda section, so that \(\mathcal{PT}_2\) is the minitwistor space of an \(SU(\infty)\)-Toda Einstein-Weyl space,
\begin{equation}
h = e^u \left( dX^2 + dY^2 \right) + dZ^2, \qquad \nu_0 + 2\, d\log Z = u_Z\, dZ.
\end{equation}
\end{cor}

\noindent{\bf Proof:} The quantity \(\phi(\lambda)\) which appears in the modified Lax pair satisfies
\begin{equation}
\label{eq:phidescends}
\mathcal{L}_{\tilde{K}} \phi(\lambda) = \mathcal{L}_{v_{\dot{\alpha}}} \phi(\lambda) = 0
\end{equation}
so that it descends to the minitwistor space under the quotient. It vanishes at the two principal spinors of the Killing spinor, which are distinct, so it is non-degenerate, and the Toda form follows from Appendix \ref{sec:suinftyminitwistor}. $\Box$

Thus the Weyl structure on the orbit space is not Einstein-Weyl and must be, as in \eqref{eq:Wtoda},
\begin{equation}
\label{eq:nu0}
\nu_0 = u_Z\, dZ - 2\, d\log Z.
\end{equation}
Since the closure of the rank 3 system and \eqref{eq:phidescends} follow from the Killing spinor equation alone, this forms an independent proof on twistor space that OSTD metrics are controlled by solutions to the \(SU(\infty)\)-Toda equation.

\paragraph{Relation to the Ehlers transformation.}
As described in Appendix \ref{sec:twistors-symmetries}, for a \textit{self-dual} spacetime with symmetry, such as the hyperk\"ahler metric \(g_{\mathrm{HK}}\) in the Ehlers orbit of \(g\), the minitwistor space is the quotient of the projectivised spin bundle \(\mathbb{PS}_{\mathrm{HK}}\) by the involutive distribution
\begin{equation}
\label{eq:minitwistordistr1}
\left\{ \lambda^{\alpha} \tilde{\nabla}^{\mathrm{HK}}_{\alpha\dot{0}},  \lambda^{\alpha} \tilde{\nabla}^{\mathrm{HK}}_{\alpha\dot{1}}, \tilde{K}_{\mathrm{HK}} \right\}.
\end{equation}
The first two are the Lax pair whose quotient defines the twistor space. The third is the lift of the symmetry \(\tilde{K}_{\mathrm{HK}} \) to the spin bundle. The Ehlers transformation implements the shift \eqref{eq:ehlersshift5} from this Lax system to the OSTD Lax system. From \(g_{\mathrm{HK}}\), its Toda section is the covariantly constant undotted part of \(\nabla^{\mathrm{HK}}K_{\mathrm{HK}}\) (\Cref{sec:twistors-symmetries}), whose contraction with \(K\) is the Ernst 1-form \(dE_{\mathrm{HK}} = 2\, dZ\). It vanishes at the principal spinors, as does \(\phi(\lambda)\), so the two agree up to a constant. The residue \eqref{eq:todaresidue} of the symplectic form \eqref{eq:todasympl2} introduced below is then a constant multiple of \(dZ = \tfrac12 dE_{\mathrm{HK}}\).

\subsection{The symplectic form}
\label{sec:todasymplectic}

A Toda section determines a meromorphic symplectic form on the minitwistor space, with a double pole along its zero set, the Toda divisor. Such a minitwistor space can arise either from a hyperk\"ahler metric with a non-triholomorphic Killing vector or, via the rank 3 Lax system, from an OSTD metric. Therefore the results here apply to either.

We work on the unprimed projectivised spin bundle over the Toda Einstein-Weyl space
\begin{equation}
\label{eq:todaew7}
ds^2 = e^u(dX^2 + dY^2) + dZ^2, \quad \nu = u_Z dZ,
\end{equation}
of which \(\mathcal{PT}_2\) is the quotient by the minitwistor Lax pair. Its Toda section is \(\phi = \phi_{\alpha\beta} \lambda^{\alpha} \lambda^{\beta}\), with \(\phi_i = (dZ)_i\) in the Toda gauge of \Cref{sec:suinftyminitwistor}, so that
\begin{equation}
\label{eq:phisqidentity}
\phi_{\alpha\beta}\lambda^{\alpha}\lambda^{\beta} = i \sqrt{2} \lambda_0 \lambda_1.
\end{equation}
The Toda  section of \(\mathcal{O}(2)\) can be used to cancel the weight of the natural \(\mathcal{O}(4)\)-valued 2-form on the spin bundle,\footnote{When we refer to the bundle \(\mathcal{O}(4)\) over a curved (mini)twistor space we really mean the inverse of the canonical bundle \(K^{-1}\) which restricted to a twistor line is \(O(4) \to \mathbb{CP}^1\).} so we can form the weightless object
\begin{equation}
\label{eq:todasympl2}
\boxed{\;\omega = \frac{\sqrt{2}\, i\, \lambda^{\alpha} D\lambda_{\alpha} \wedge \lambda_{\beta} \lambda_{\gamma} e^{\beta\gamma}}{\phi^2}\;}.
\end{equation}
It can be shown to descend to \(\mathcal{PT}_2\) under the Lax pair, where it is a symplectic form, holomorphic away from the Toda divisor. On the spin bundle, in the frame \(e^1=e^{u/2}dX\), \(e^2=e^{u/2}dY\), \(e^3=dZ\) of \Cref{app:microtwistorcoord}, \(d\omega = \tfrac{i}{2}e^{-u} \left( u_{XX} + u_{YY} + (e^u)_{ZZ} \right) e^1 \wedge e^2 \wedge e^3\), so \(\omega\) is closed precisely when the Toda equation holds.

With fibre coordinate \(\zeta = \lambda_1/\lambda_0\), for which \(\phi\) vanishes at \(\zeta = 0, \infty\) by \eqref{eq:phisqidentity}, the \(d\zeta\)-component of \(\omega\) is
\begin{equation}
\label{eq:omegadzeta}
\omega=\tfrac12\Big[e^{u/2}(dX+i\,dY)+2\zeta^{-1}dZ+\zeta^{-2}e^{u/2}(-dX+i\,dY)\Big]\wedge d\zeta+\dots,
\end{equation}
so its residue along the Toda divisor is \(dZ\): for \(\Gamma_x\) a small loop about \(\zeta = 0\) on the twistor line of \(x\),
\begin{equation}
\label{eq:todaresidue}
\frac{1}{2\pi i} \oint_{\Gamma_x} \omega = dZ .
\end{equation}
The Toda section therefore determines \(dZ\) without a choice of conformal representative, and the Toda representative is the one in which \(dZ\) has unit length. Rescaling \(\phi \to c\,\phi\) rescales \(Z \to c^{-2} Z\).

\subsection{A second Killing vector and the Ward map}
\label{sec:warddict}

In this section we show that when a Toda minitwistor space \(\mathcal{PT}_2\) carries a second commuting symmetry there is a natural pair of Darboux coordinates \((\gamma,\xi)\) on it, and that expressing the rational curves of \(\mathcal{PT}_2\) in these coordinates leads directly to the Ward transform \eqref{eq:wardtransform7}. The symmetry leads to a description of \(\mathcal{PT}_2\) as a fibration over a microtwistor space, a non-Hausdorff one-complex-dimensional manifold (\S\ref{sec:microtwistorgeometry}). This is useful to describe the twistor theory of the general class of toric OSTD space-times including the Lorentzian black-hole space-times and  the Hermitian toric gravitational instantons as for example described by Biquard \& Gauduchon \cite{Biquard:2021gwj}.

\paragraph{Darboux coordinates.}
Now bring in the second Killing vector \(L\). It commutes with the one already quotiented out, so it descends to the Einstein-Weyl space and preserves the Toda section, hence \(Z\), and as in \Cref{sec:the-right-route} it can be taken to be \(L = \partial_Y\). Let \(\tilde{L}\) be its lift to the projectivised spin bundle, which in analogy with \eqref{eq:KVlift} is
\begin{equation}
\label{eq:ewklift}
\tilde{L} := L^i \tilde{D}_i + \lambda^{\alpha} \Phi_{\alpha\beta} \frac{\partial }{\partial \lambda_{\beta}},
\end{equation}
where \(\tilde{D}\) is the lift of the Weyl connection to the spin bundle and \(\Phi_{\alpha\beta}\) is the \(\mathfrak{so}(3)\) part of its spin connection along \(L\), in a frame adapted to \(L\). The two \(\lambda\)-terms cancel and \(\tilde{L} = \partial_Y\) in the coordinates \((X,Y,Z,\zeta)\). It preserves \(\phi\) and hence \(\omega\). Since \(\omega\) is closed,
\begin{equation}
0 = \mathcal{L}_{\tilde{L}} \omega = d(\tilde{L} \lrcorner \omega),
\end{equation}
so that locally there is a Hamiltonian $\gamma$, which we normalise by
\begin{equation}
\label{eq:interiorprod7}
\tilde{L} \lrcorner \omega = i\, d\gamma, \quad \exists \gamma,
\end{equation}
and gives a global meromorphic function on $\mathcal{PT}_2$.
It is constant along the orbits of \(\tilde{L}\),
\begin{equation}
{\tilde{L}} \gamma = \tilde{L} \lrcorner \tilde{L} \lrcorner \omega = 0,
\end{equation}
so that  \(\gamma\) descends to the quotient \(\mathcal{PT}_1=\mathcal{PT}_2/\tilde{L}\), the one-dimensional \textit{microtwistor} space of \Cref{sec:microtwistorgeometry}, where it is a natural local affine coordinate defining a holomorphic map $\gamma: \mathcal{PT}_1\to\CP^1$.  We see later that \(\mathcal{PT}_1\) is a non-Hausdorff Riemann surface covering the Riemann sphere, in such a way that it is $2:1$ over the real equator and otherwise $1:1$.

Any function \(\gamma\) with \(d\gamma \neq 0\) on a symplectic surface can be completed locally to a Darboux pair \((\gamma, \xi)\),
\begin{equation}
\label{eq:darbouxomega}
\omega = d\xi \wedge d\gamma.
\end{equation}
Contracting with \(\tilde{L}\) and comparing with \eqref{eq:interiorprod7} gives \(\tilde{L}(\xi) = i\) so that \(\xi\) is a coordinate along the orbits of \(\tilde{L}\), normalised by the symplectic form. For Kerr, comparing with \eqref{eq:kerrsymp}, \(\xi=\log\eta\). It is determined only up to the addition of a function of \(\gamma\), \(\xi \to \xi + H(\gamma)\), so on the overlaps of a cover $\{U_i\}$ of $\mathcal{PT}_1$ the fibre coordinates are related by
\begin{equation}
\label{eq:taupatching}
\xi_i - \xi_j = g'_{ij}(\gamma).
\end{equation}
In other words, \(\mathcal{PT}_2\) is an affine line bundle over \(\mathcal{PT}_1\)  whose fibres are the orbits of \(\tilde{L}\), and \(g'_{ij}\) are its transition functions. The transition functions define an element $[g'_{ij}]\in H^1(\mathcal{PT}_1,\mathcal{O})$, the free data for these solutions on \(\mathcal{PT}_1\).

For fixed \((X,Y,Z)\), \(\zeta \mapsto (\gamma(\zeta), \xi_i(\zeta))\) is the curve in \(\mathcal{PT}_2\) of that point, so the incidence relations follow by comparing \eqref{eq:todasympl2} and \eqref{eq:omegadzeta} with \eqref{eq:darbouxomega}.

\paragraph{The incidence relation for \(\gamma\).}
To carry this out for \(\gamma\) we evaluate \eqref{eq:interiorprod7} directly. In Appendix \ref{app:microtwistorcoord} we compute the interior product of \eqref{eq:ewklift} with \eqref{eq:todasympl2} and find
\begin{equation}
\tilde{L} \lrcorner \omega = \frac{i}{2}\left[ e^{u/2} \left( 1 + \zeta^{-2} \right) d\zeta - (e^u)_Z dX + u_X dZ + \frac12 \left( \zeta - \zeta^{-1} \right)e^{u/2} \left( u_X dX + u_Z dZ \right)  \right].
\end{equation}
The bracket is closed, and integrating gives
\begin{equation}
\label{eq:gammatoda}
\gamma = z + \tfrac12 e^{u/2}\left(\zeta-\zeta^{-1}\right),
\end{equation}
where \(z\) is the function on the \((X,Z)\)-plane defined by
\begin{equation}
\label{eq:closedformdefinesz}
dz:=\tfrac12\left(-(e^u)_Z\,dX+u_X\,dZ\right).
\end{equation}
This 1-form is closed, so that \(z\) exists, precisely because of the reduced Toda equation:
\begin{equation}
0=d^2z=\tfrac12\left(u_{XX}+(e^u)_{ZZ}\right)dX\wedge dZ.
\end{equation}

This expression suggests a natural set of spacetime coordinates. In place of \((X,Z)\) we could use \((\rho,z)\), with \(z\) as above and
\begin{equation}
\label{eq:rhodef}
\rho^2 = e^u,
\end{equation}
in which
\begin{equation}
\label{eq:gammarhoz}
\gamma = z + \frac{\rho}{2} \left( \zeta - \zeta^{-1} \right).
\end{equation}
We recognise the identification \eqref{eq:rhodef} as one of the three entries of Ward's map \eqref{eq:wardtransform7}.

In the hyperkähler case we can compare \eqref{eq:gammarhoz} with \eqref{eq:flatgamma7}, which was obtained by reducing flat minitwistor space by the rotation. The two agree, so \((\rho,z)\) are the flat cylindrical coordinates obtained by reducing first with the triholomorphic symmetry, and the \(\zeta\) introduced as a convenience in \eqref{eq:flatgamma7} turns out to be the spin bundle coordinate over the Toda Einstein-Weyl space. For an OSTD metric the comparison is with the hyperk\"ahler metric \eqref{hk:ward-gh} in its Ehlers orbit, for which \((\rho,z)\) are cylindrical coordinates on the flat Gibbons-Hawking base.

\paragraph{The incidence relation for \(\xi\).}
Given the map $\CP^1_\zeta\to \mathcal{PT}_1$ defined by \eqref{eq:gammarhoz}, we pull back the patching functions  $g'_{ij}(\gamma)$ of the affine line bundle $\mathcal{PT}_2\rightarrow\mathcal{PT}_1$ to $g'_{ij}(\gamma(z,\rho,\zeta))$. On each $\zeta$-Riemann sphere this defines a trivial cohomology class, so that we can find functions $\xi_i$, holomorphic in $\zeta$ on the pullback of each $U_i$ to the $\zeta$-sphere, with
\begin{equation}
     g'_{ij}(\gamma(z,\rho,\zeta)) =\xi_i-\xi_j\, .
\end{equation}
These provide the incidence relations.

In the simplest case there are just two sets. Let \(\xi_\infty\) be the coordinate on the patch containing the point \(\zeta=\infty\) of each curve, and \(\xi_0\) the coordinate on the patch containing \(\zeta=0\), so that \(\xi_\infty-\xi_0=g'(\gamma)\) on the overlap, which contains a contour separating \(\zeta=0\) from \(\zeta=\infty\) on each curve. Since \(\xi_\infty\) is holomorphic at \(\zeta=\infty\), on each curve we can expand
\begin{equation}
\label{eq:ximodes}
\xi_\infty(\zeta)=c+\sum_{n\ge1}\xi^{(n)}\zeta^{-n}\, ,\qquad \xi^{(n)}:=\frac{1}{2\pi i}\oint\frac{d\zeta}{\zeta}\,g'(\gamma)\,\zeta^n\, ,
\end{equation}
for some \(c\) independent of \(\zeta\), where the coefficients are given by the integral because, for \(n\ge1\), \(\zeta^{n-1}\xi_0\) is holomorphic inside the contour. Comparing the \(d\zeta\)-component \eqref{eq:omegadzeta} of \(\omega\) with \(d\xi\wedge d\gamma\) gives \(dc=dX+i\,dY\) and \(d(e^{u/2}\xi^{(1)})=2\,dZ\). Absorbing the constants of integration into the origins of \(X,Y,Z\),
\begin{equation}
\label{eq:taufull}
\xi_\infty(\zeta)=X+iY+\sum_{n\ge1}\xi^{(n)}\zeta^{-n}=X+iY+\frac{1}{2\pi i}\oint\frac{g'(\gamma(\zeta'))\,d\zeta'}{\zeta-\zeta'} ,
\end{equation}
for \(\zeta\) outside the contour. The involution \((\zeta,Y)\mapsto(-1/\zeta,-Y)\) fixes \(\gamma\) and reverses the sign of \(\omega\), so we can take \(\xi_0 = -\xi_\infty(-1/\zeta;X,-Y,Z)\) as the coordinate on the patch containing \(\zeta=0\); it is given by the same expression \eqref{eq:taufull} with \(\zeta\) inside the contour. With $e^{u/2}=\rho$, the leading terms are
\begin{equation}
\label{eq:Fexpansion}
\xi_\infty =X+iY+\frac{2Z}{\rho}\zeta^{-1}+O(\zeta^{-2}),\qquad \xi_0=-X+iY+\frac{2Z}{\rho}\zeta+O(\zeta^2).
\end{equation}

Since the incidence relation for \(\gamma\) is that for the flat axisymmetric case, the curvature of the Toda Einstein-Weyl space enters through \(\xi\).

\paragraph{The Ward dictionary.}
The Ward dictionary can be seen in the details of the Penrose transform of the transition function \(g'(\gamma)\). Let \(g\) be an antiderivative of \(g'\). Its Penrose transform
\begin{equation}
\label{eq:Vpenrose}
V(\rho,z) := \frac{1}{4\pi i} \oint \frac{d\zeta}{\zeta}\, g(\gamma)\big|_{\gamma = z + \frac{\rho}{2}(\zeta - \zeta^{-1})}
\end{equation}
is a contour integral of the form \eqref{eq:naivemicropenrose}, so \(V\) is an axisymmetric solution of the Laplace equation \eqref{eq:reducedlaplace}. Differentiating under the integral at fixed \(\zeta\), where \(d\gamma = dz + \frac12(\zeta - \zeta^{-1})\,d\rho\),
\begin{equation}
dV = \frac{1}{4\pi i} \oint \frac{d\zeta}{\zeta}\, (\xi_\infty - \xi_0) \left[ dz + \tfrac12 \left( \zeta - \zeta^{-1} \right) d\rho \right].
\end{equation}
The contour lies in the overlap of patches so only the terms of \(\xi_\infty\) and \(\xi_0\) displayed above contribute,
\begin{equation}
dV=X\,dz+\frac Z\rho\,d\rho.
\end{equation}
Together with \eqref{eq:rhodef}, this gives the Ward transform \eqref{eq:wardtransform7},
\begin{equation}
X=V_z,\qquad Z=\rho V_\rho,\qquad u=\log\rho^2.
\end{equation}

\paragraph{The full incidence relation.}
The Ward dictionary determines the constant term \(X=V_z\) and the first coefficient \(\xi^{(1)}=2V_\rho\) of \eqref{eq:taufull}, while the higher order \(\xi^{(n)}\) package the rest of the spacetime data contained in the twistor datum \(g'(\gamma)\). \(\xi^{(n)}\) is a Whittaker integral and \(\xi^{(n)} e^{in\phi}\) is a harmonic function on \(\mathbb{R}^3\). Differentiating under the integral and integrating by parts in \(\zeta\) gives the ladder
\begin{equation}
\label{eq:tauladder}
\partial_z\xi^{(n+1)}=\Big(\partial_\rho-\frac n\rho\Big)\xi^{(n)},\qquad \partial_z\xi^{(n-1)}=-\Big(\partial_\rho+\frac n\rho\Big)\xi^{(n)},
\end{equation}
for \(n\ge1\) and \(n\ge2\) respectively, so that \(\xi^{(n)}=2\rho^n(\rho^{-1}\partial_\rho)^n\,\partial_z^{1-n}V\), which is non-local in \(V\) for \(n\ge2\). The infinite tower of constraints on the rational curves of a curved minitwistor space \cite{Dunajski:2000iq,Kim:2026ugw} is therefore solved here by the Penrose transform.

\subsection{Microtwistor geometry}
\label{sec:microtwistorgeometry}

Suppose a Euclidean one-sided type-D metric has a second commuting Killing vector \(L\). Its lift \(\tilde{L}\) preserves the symplectic form \(\omega\) of the Toda minitwistor space \(\mathcal{PT}_2\), so its Hamiltonian \(\gamma\) of \eqref{eq:interiorprod7} descends to the quotient \(\mathcal{PT}_1 := \mathcal{PT}_2/\tilde{L}\), the \textit{microtwistor} space, and acts as a coordinate there. In the coordinates of \Cref{sec:warddict} the incidence relation is
\begin{equation}
\label{eq:microtwistorcoord3}
\gamma = z + \frac{\rho}{2} \left( \zeta - \zeta^{-1} \right).
\end{equation}
Therefore the minitwistor space \(\mathcal{PT}_2\) is an affine line bundle over \(\mathcal{PT}_1\) whose fibres are the orbits of \(\tilde{L}\) with fibre coordinate \(\xi\) normalised by \(\omega = d\xi \wedge d\gamma\) and transition functions \(\xi_a - \xi_b = g'_{ab}(\gamma)\) as in \eqref{eq:taupatching}. The free data in determining an OSTD space with second commuting Killing vector is therefore a cohomology class on \(\mathcal{PT}_1\) as well as some reconstruction data like a scale and origin for the Toda coordinate \(Z\).

\begin{figure}
\begin{tikzpicture}[scale=2,line cap=round,line join=round]

  \def\R{1.4}
  \def\by{0.27}
  \def\h{0.06}
  \def\kk{8}
  \pgfmathsetmacro{\ax}{sqrt(\R*\R-\h*\h)}

  \draw[thick] (0,0) circle (\R);

  \draw[red,thick,smooth,samples=600,domain=0:720,variable=\t]
    plot ({\ax*cos(\t)},
          {\by*sin(\t) + \h*sin((\t-90)/2)/sqrt(1/(\kk*\kk)+(sin((\t-90)/2))^2)});

\end{tikzpicture}
\centering
\caption{The non-Hausdorff microtwistor space \(\mathcal{PT}_1\) of \(\mathbb{E}^3 - \left\{ \rho = 0 \right\}\). The real axis of a \(\mathbb{CP}^1\) (a great circle) is  double covered by a connected circle. It is non-Hausdorff in the sense that open sets $U_1\ni p_1$, $U_2\ni p_2$ for two points $p_1\neq p_2$ over a  $\gamma \in \mathbb{RP}^1 \subset\CP^1$ cannot be separated, i.e., shrunk  so that $U_1\cap U_2$ is empty. The double cover of the real axis is connected as shown,  going around twice to come back to the same point.}
\label{fig:microtwistor2}
\end{figure}
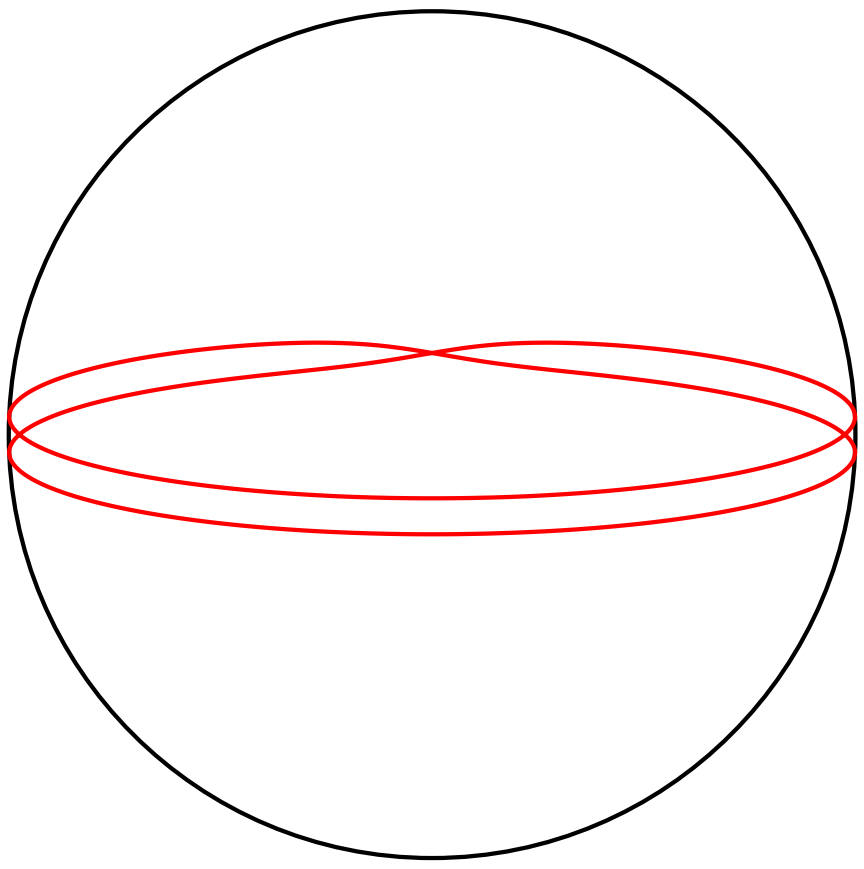

\paragraph{The non-Hausdorff structure.}
The question is on what space is \(\gamma\) a coordinate? Locally, it is a coordinate on a Riemann sphere and our contour integral \eqref{eq:naivemicropenrose} is the Penrose transform on that sphere, but this produces only solutions regular on the axis \(\rho = 0\) for $g$ holomorphic near the axis.  We will want to consider also solutions with logarithmic behaviour in $\rho$ as $\rho\to0$. Following \cite{WoodhouseMason:1988}, we excise the axis and take \(\mathcal{PT}_1\) to be the space of leaves of \(\gamma\) on \(\{(\rho,z,\zeta) : \rho > 0\}\). For fixed \((\rho,z)\), \eqref{eq:microtwistorcoord3} is the quadratic
\begin{equation}
\label{eq:microquadric}
\rho \zeta^2 - 2\left( \gamma - z \right)\zeta - \rho = 0, \qquad \zeta_\pm= \frac{\gamma-z\pm \sqrt{(z-\gamma)^2+\rho^2}}{\rho} , \quad\zeta_+ \zeta_- = -1,
\end{equation}
branching at \(\gamma = z \pm i\rho\). For non-real \(\gamma\) the branch point \((z,\rho) = (\operatorname{Re}\gamma, |\operatorname{Im}\gamma|)\) lies in the half-plane \(\rho > 0\), and  the two roots for $\zeta$ continue into each other as we perform a small circuit around this value of $(z,\rho)$, i.e., they lie on one leaf. For real \(\gamma\) we cannot do that if the axis $\rho=0$ is excised: as $\rho\rightarrow 0$ the roots $\zeta_\pm \to 0,\infty$, and lie on different leaves.  They interchange as one passes $\gamma=z$ so are joined if such a point is included in the domain.  If not, the map from the $\zeta$-Riemann sphere to the $\gamma$-sphere is a connected $2:1$ cover so the double cover of the real $\gamma$ axis is connected and \(\mathcal{PT}_1\) is the \(\gamma\)-sphere with its real circle doubled as depicted in figure \ref{fig:microtwistor2}, giving a \textit{non-Hausdorff} space.\footnote{In the work of \cite{Dunajski:2026tmc} one only needs to double up a finite number of points on the real axis.}
A sequence converging to a real \(\gamma\) has two limit points  that cannot be separated in their own disjoint open sets. Over finite real \(\gamma\) the two points are not only distinguished by size but also by the sign of \(\zeta\). Following the positive root through \(\gamma = \infty\),  one arrives on the negative root, so the doubled circle is the connected double cover of the circle (\Cref{fig:microtwistor2}).

\paragraph{Cohomology.}
\label{sec:microdata}
If we remove the two copies of $\gamma=\infty$, $\infty_\pm$ then we can cover $\mathcal{PT}_1-\{\infty_\pm\}$ by two copies  \(A_\pm\) of $\mathbb{C}\ni \gamma$, each containing disjoint copies of the finite real axis. Then we have
\begin{equation}
\label{eq:twoplanes}
A_+ \cup A_- = \mathcal{PT}_1 - \{ \text{the two points over } \gamma = \infty \}, \qquad A_+ \cap A_- = \mathbb{C} - \mathbb{R}.
\end{equation}
This patching does not cover \(\mathcal{PT}_1\), and the two points removed are covered by \(\zeta = 0\) and \(\zeta = \infty\) on every $\CP^1_\zeta$.
A proper description of cohomology on this space requires at least three patches, but we can understand the instantons of \Cref{sec:instantons}  using only the degrees of freedom implied on these two sets.

A class on \(A_+ \cup A_-\) is therefore a single transition function, holomorphic on \(A_+ \cap A_-\), that is on the upper and lower half-planes independently, modulo entire functions,
\begin{equation}
\label{eq:hyperfunctions}
H^1(A_+ \cup A_-, \mathcal{O}) = \mathcal{O}(\mathbb{C} - \mathbb{R}) / \mathcal{O}(\mathbb{C}).
\end{equation}
This is Sato's definition of the space of hyperfunctions on \(\mathbb{R}\) \cite{Sato:1959Hyperfunctions,Kaneko:1988Hyperfunctions}. For \(\mathcal{PT}_2\) this transition function is \(g'_{-+} = \xi_- - \xi_+\). Its Penrose transform gives only \(V_z = X\), and it does not see the origin of \(Z\). But the OSTD metric depends on this origin (\Cref{sec:kerrtoda}) so we can be clever and encode this on the microtwistor space by considering an antiderivative \(g(\gamma)\) of the data \(g'(\gamma)\). The data we need is therefore an antiderivative \(P := g_{-+}\) of \(g'_{-+}\). Concretely, the class is encoded in the jump
\begin{equation}
\label{eq:mudef}
\mu(t):=\frac{1}{2\pi i}\left[P(t+i0)-P(t-i0)\right],
\end{equation}
which can be a function, a distribution, or worse, and every hyperfunction on \(\mathbb{R}\) arises in this way. So the data on the finite part of the microtwistor space is exactly a hyperfunction on the axis.

A reality structure is induced by the antipodal map \(\zeta \to -1/\bar{\zeta}\) \cite{Atiyah:1978wi,Hitchin:1982gh}, which conjugates \(\gamma\) and exchanges the two roots over each real \(\gamma\), hence it exchanges \(A_+\) and \(A_-\). It acts on the fibre coordinate by \(\xi \to -\bar{\xi}\), since \(\tilde{L}\) is real and \(\tilde{L}(\xi) = i\). Exchanging \(A_\pm\) also reverses the sign of \(P\), so the two signs cancel and the reality condition is \(P(\bar{\gamma}) = \overline{P(\gamma)}\). Hence \(\mu\) is real.

The antiderivative \(g(\gamma)\) is fixed only up to a constant difference between the two half-planes, which by reality adds a real constant to \(\mu\) that is not fixed by the minitwistor space.

\paragraph{Penrose transform.}
\label{sec:micropenrose}
The minitwistor space \(\mathcal{PT}_2\) is determined by the transition functions \(g'_{ab} = \xi_a - \xi_b\) of its fibre coordinate over \(\mathcal{PT}_1\), and in \Cref{sec:warddict} the Ward potential \(V\) is the Penrose transform \eqref{eq:Vpenrose} of their antiderivatives \(g_{ab}\). We want to evaluate \(V(\rho,z)\) in terms of \(\mu(t)\). Fix \((\rho,z)\) and pull back the \(g_{ab}\) to a twistor line \(\zeta \mapsto \gamma(\zeta)\). Since \(H^1(\mathbb{CP}^1, \mathcal{O}) = 0\), the result is \v{C}ech exact,
\begin{equation}
g_{ab}(\gamma(\zeta)) = h_a(\zeta) - h_b(\zeta),
\end{equation}
with \(h_a\) holomorphic on the preimage of the \(a\)-th chart, unique up to a common constant. For two charts containing \(\zeta = \infty\) and \(\zeta = 0\), the contour integral \eqref{eq:Vpenrose} picks up the residues of \(d\zeta/\zeta\) at these points, giving
\begin{equation}
\label{eq:Vdef}
V = \tfrac12 \left[ h_\infty(\infty) - h_0(0) \right],
\end{equation}
where \(h_\infty\) and \(h_0\) are the splitting functions on the charts containing \(\zeta = \infty\) and \(\zeta = 0\).

Consider a point source \(\mu = \delta(t - c)\). On \(A_+ \cup A_-\) its class can be represented by $P(\gamma)=1/(c-\gamma)$  up to an entire function \(f(\gamma)\). Taking the representative that vanishes at \(\gamma = \infty\) imposes that data at the points over \(\gamma = \infty\) are zero. This fixes the freedom to add the axis-regular Whittaker integral \(\frac{1}{4\pi i} \oint f(\gamma(\zeta))\, d\zeta/\zeta\) to \(V\).

Restrict to a twistor line \eqref{eq:microtwistorcoord3}, then the splitting of \(P(\gamma)\) can be performed by partial fractions. Take \(w := \sqrt{(c - z)^2 + \rho^2}\) then
\begin{equation}
\label{eq:pointsource}
P(\gamma(\zeta))=-\frac{2\zeta}{\rho(\zeta-\zeta_+)(\zeta-\zeta_-)}=h_-(\zeta)-h_+(\zeta),\qquad h_\pm(\zeta)=-\frac1w\frac{\zeta_\mp}{\zeta-\zeta_\mp},
\end{equation}
where \(\zeta_{\pm}\) are the positive and negative roots of \(\gamma(\zeta) = c\) respectively. \(h_+\) is holomorphic off \(\zeta < 0\) and \(h_-\) off \(\zeta > 0\). Both are holomorphic at \(\zeta = 0, \infty\), vanish at \(\infty\) and equal $1/w$ at \(0\), so either can serve as \(h_0\) and \(h_\infty\), and \eqref{eq:Vdef} gives
\begin{equation}
V=-\frac1{2w}=-\frac1{2\sqrt{(c-z)^2+\rho^2}},
\end{equation}
the Ward potential of a unit axis datum at \(z = c\) on the axis. Superposing, with $P(\gamma)=\int\mu(t)\,dt/(t-\gamma)$, gives
\begin{equation}
\label{eq:weylpenrose}
V(\rho,z)=-\frac12\int_{-\infty}^{\infty}\frac{\mu(t)\,dt}{\sqrt{(t-z)^2+\rho^2}}.
\end{equation}

This is Weyl's formula \cite{Weyl:1917rtf}: $2V$ is the Newtonian potential of the line density $\mu$ on the axis. If \(\mu\) does not decay at infinity, the superposition diverges and must be regularised. Different regularisations change \(V\) by an axis-regular harmonic polynomial. As \(\rho \to 0\), at any \(z\) where \(\mu\) is differentiable,
\begin{equation}
\label{eq:muaxis}
V=\mu(z)\log\rho+O(1),\qquad Z=\rho V_\rho=\frac12\int_{-\infty}^{\infty}\frac{\mu(t)\rho^2\,dt}{((t-z)^2+\rho^2)^{3/2}}\longrightarrow\mu(z).
\end{equation}
The integral for \(Z\) converges absolutely when \(\mu\) grows at most linearly, and is unchanged by \(V \to V + az + b\). So \(\mu\) is the value of the Toda coordinate \(Z\) on the axis, and in particular its additive constant is the origin of \(Z\) (cf.\ the NUT parameter in \Cref{sec:kerrtoda}).

\subsection{Hermitian gravitational instantons}
\label{sec:instantons}

A gravitational instanton \cite{Dunajski:2024pkf} is a complete Ricci-flat Riemannian four-manifold \((M,g)\) with finite energy,
\begin{equation}
\int_M |\mathrm{Riem}|^2 \, d\mathrm{vol}_g < \infty.
\end{equation}
It is \textit{Hermitian} if it admits an integrable complex structure compatible with the metric and orientation. By Derdzi\'nski \cite{Derdzinski:1983Kahler}, a Hermitian Einstein four-metric has degenerate self-dual Weyl spinor, type-D or zero, and conversely a non-vanishing type-D self-dual Weyl spinor makes an Einstein metric conformally K\"ahler with conformal factor \(|W^+|^{2/3}\), the structure of \Cref{sec:ostd}. If the self-dual Weyl spinor vanishes, a Ricci-flat metric is locally hyperk\"ahler and in particular K\"ahler. Orienting so that the degenerate Weyl spinor is undotted,
\begin{equation}
\text{Hermitian, non-K\"ahler, Ricci-flat} \quad = \quad \text{OSTD},
\end{equation}
so every Hermitian, non-K\"ahler instanton has a Toda minitwistor space. For instantons with non-Euclidean volume growth, however, the one-symmetry class is no larger than the toric one: Li \cite{Li:2023jlq} has shown that a Hermitian non-K\"ahler instanton with non-Euclidean volume growth is one of the Biquard-Gauduchon examples, confirming a conjecture of Aksteiner and Andersson \cite{Aksteiner:2021fae}, so in particular it is toric. The ALE case is treated separately in \cite{Araneda:2025uqo}. In the non-Euclidean-volume-growth sector the minitwistor space therefore always reduces to the microtwistor space of \Cref{sec:microtwistorgeometry}, and the classification of toric Hermitian ALF instantons by Biquard and Gauduchon \cite{Biquard:2021gwj} is the classification of Hermitian instantons with these asymptotics. It was prompted by the observation \cite{Aksteiner:2021fae} that Chen-Teo \cite{Chen:2011tc} is Hermitian, so that every instanton then known was Hermitian. That is no longer true: Li and Sun \cite{LiSun:2025} have proved the existence of an infinite sequence of asymptotically flat toric instantons continuing Kerr and Chen-Teo, and Teo \cite{Teo:2026kej} has found the third member explicitly and shown it is not Hermitian, see also now \cite{Dunajski:2026tmc, Andersson:2026gid,Jones:2026gsk,Andersson:2026you,Andersson:2026yvs} for examples that lie outside the OSTD class. Here we set out the Biquard-Gauduchon classification and show that the microtwistor data \(\mu\) of \Cref{sec:microdata} is in fact the piecewise-linear data of their classification.

\paragraph{Classification.}
\label{sec:bgclassification}

Biquard and Gauduchon classify Ricci-flat metrics which are toric, Hermitian and ALF, allowing conical singularities along the two-spheres fixed by the torus. Here ALF means that the end is asymptotic to \(dr^2 + r^2 g_{S^2} + \eta^2\), with \(\eta\) dual to a Killing field whose orbits need not close (for Kerr they generally do not). Away from the K\"ahler case, which gives only multi-Taub-NUT, these are the toric OSTD metrics, and they are generated by Tod's axisymmetric harmonic function, the Weyl form \eqref{eq:toricweylform}. Their quantities $U$, $\xi$ and $x_2$ \cite{Biquard:2021gwj} are our $2V$, $Z$ and $-X$, with the same canonical $(\rho,z)$.

The classification is an analysis of \(V\) on the boundary of the moment polytope of the conformal K\"ahler structure. The finite edges map to segments of the axis \(\rho = 0\), and along them
\begin{equation}
\label{eq:bgaxis}
U(\rho,z)=2V(\rho,z)\sim f(z)\log\rho^2,\quad\text{equivalently }V\sim f(z)\log\rho,\quad\rho\to0,
\end{equation}
where \(f\) is positive, convex and piecewise linear, with a vertex at the image of each fixed point of the torus action. The ALF condition gives \(V\) the asymptotics of Taub-NUT at infinity, which fixes the slopes of \(f\) to be \(\mp 1\) as \(z \to \mp\infty\). Conversely \cite[Prop.~5.3]{Biquard:2021gwj}, for every such \(f\) with \(A > 0\) when it is written as \(f(z) = A + \sum_i c_i |z - z_i|\), there is a harmonic \(V\) with these asymptotics, unique up to \(V \to V + az + b\), and it generates a toric Hermitian Ricci-flat ALF metric on \(\{\rho > 0\}\). The shift \(az + b\) is pure gauge in the metric. Whether the metric compactifies with prescribed cone angles is a Delzant-type integrality condition on \(f\) \cite[Thm.~7.5]{Biquard:2021gwj}, and the smooth non-K\"ahler solutions are reversed Taub-NUT \cite{Hawking:1976jb}, Kerr \cite{Kerr:1963ud}, Taub-bolt \cite{Page:1978hdy} and Chen-Teo \cite{Chen:2011tc} \cite[Thm.~A]{Biquard:2021gwj}.

\paragraph{Microtwistor data.}
\label{sec:bgmicrodata}

Comparing \eqref{eq:bgaxis} with the axis behaviour \eqref{eq:muaxis} of the microtwistor Penrose transform, $V\sim\mu(z)\log\rho$, gives
\begin{equation}
\label{eq:mubg}
\mu = f.
\end{equation}
Biquard and Gauduchon note that \(f\) is, up to a constant, the density of $\Delta U$ along the axis, so that $U=2V$ is the Newtonian potential of a line source of density $f$ \cite{Biquard:2021gwj}. Since \(V\) is determined by \(f\) up to the gauge \(az + b\), which is exactly the ambiguity of \eqref{eq:weylpenrose} found in \Cref{sec:micropenrose}, the jump \(\mu\) determines the metric. So the piecewise-linear function by which Biquard and Gauduchon label their classification is also the microtwistor \v{C}ech data.

\section{Discussion}
\label{sec:discussion}

We have seen that  twistor theory can be extended beyond the self-dual sector to encompass the stationary geometry of Lorentzian black hole space-times and one-sided type D more generally.  The stationary, axisymmetric class has long been known to have a twistor description \cite{Ward:1982bf, WoodhouseMason:1988} but the OSTD class has an additional functional degree of freedom being differential equations in three rather than two variables. Furthermore, the minitwistor theory gives a Penrose transform with stationary massless fields including perturbations on the background.

We have seen that this integrability can be explained by exploiting an Ehlers transformation from the non-self-dual case to the self-dual case. Thus we have canonical identifications between the Kerr metric and the two centre Gibbons-Hawking space-time, and by changing the monopole rather than simply performing an Ehlers transformation we can identify canonically with a flat space-time.
Its integrability, going back to the work of \cite{PrzanowskiBaka:1984,Przanowski:1987ge, Tod:2020ual} is underpinned by a minitwistor space rather than a full twistor space, being necessarily reduced by the one symmetry provided by the type-D condition rather than the two of the stationary, axisymmetric class.

\paragraph{Extension to electro-vacuum solutions and monopoles.}  Our framework should have a straightforward generalization to the Kerr-Newman metric and its possibly charged stationary perturbations etc., as it too is in the orbit of the Harrison generalization of the Ehlers transformation of Kerr \cite{harrison1968new,Kinnersley:1977pg,Araneda:2026ErnstTalk}. In a somewhat different direction, the Ward transform on our minitwistor spaces will construct monopoles on these backgrounds. In particular hyperbolic monopoles give monopoles on Schwarzschild but the one monopole scalar field blows up on the horizon.

\paragraph{Gravitational instantons.} As a source of new solutions the wider class buys little. Li \cite{Li:2023jlq} has shown that a Hermitian, non-K\"ahler, Ricci-flat instanton with non-Euclidean volume growth is toric, so under these boundary conditions the one-symmetry class coincides with the two-symmetry class, the minitwistor space always reduces to the microtwistor space, and one is back in the territory of the Biquard-Gauduchon classification \cite{Biquard:2021gwj,Kunduri:2021xiv,Biquard:2023gyl,Andersson:2026npm,Araneda:2025uqo}. A minitwistor space is a more powerful object than a microtwistor space, but as a solution-generating device we would need to identify different boundary conditions than those discussed in these gravitational instanton papers to yield nontrivial new solutions. 

\paragraph{Black hole perturbation theory.} The utility of the minitwistor description is more likely to be found here. The microtwistor description of the stationary axisymmetric class linearises stationary axisymmetric perturbations: they are variations of the patching data, and the Geroch group acts on them \cite{Geroch:1972yt,Breitenlohner:1986um}. For the one-sided type-D class, perturbations within the class are likewise Hamiltonian deformations of the minitwistor space (see below) while stationary spin-$|s|$ fields are controlled by the minitwistor Penrose transform. For Kerr, this is the sector that governs the static tidal response of black holes. The vanishing of their conservative static Love numbers \cite{Hui:2020xxx,LeTiec:2020spy,Chia:2020yla,Charalambous:2021mea,Gounis:2024hcm,Rodriguez:2026iot,Binnington:2009bb,Damour:2009vw,Kol:2011vg} has been traced to hidden and ladder symmetries of the stationary perturbation equations \cite{Charalambous:2021kcz,Hui:2021vcv,Hui:2022vbh,Charalambous:2022rre,Combaluzier-Szteinsznaider:2024sgb,Berens:2025okm}. By \Cref{sec:symmetries} these act on the minitwistor data of Kerr as simple twistor operators. In a companion letter \cite{Goodenbour:2026} we use this construction to give a mechanism for the vanishing of the conservative static Love numbers of Kerr.

It would also be interesting to make contact with other twistor approaches to the Teukolsky equations such as \cite{Araneda:2019uwy,Araneda:2024cqu,Araneda:2018ezs,Andersson:2024wtn}. 

\paragraph{Twistor theory and black holes.} Several recent developments have addressed the twistor theory of black holes from different directions \cite{Tod:2026TwistorTalk,Mason:2026TwistorTalk}. The conformally K\"ahler structure of black holes \cite{Flaherty:1974,Dunajski:2009dqa,Aksteiner:2022bwr} has been recast in terms of twistor quadrics \cite{Araneda:2022xii}; their self-dual counterparts \cite{Crawley:2023brz,Guevara:2023wlr,Bogna:2024gnt,Kim:2026ugw} have been given exact scattering amplitudes \cite{Adamo:2023fbj,Adamo:2025fqt}, split-signature realisations \cite{Crawley:2021auj} and a dual twistor construction \cite{Adamo:2026obu}; the Chen-Teo instanton has a twistor description \cite{Dunajski:2024myp}; and the Schwarzschild metric has been produced from holomorphic data in a twistor space \cite{Adamo:2026tnp}. It would be interesting to see what the relationship is between our construction and those of \cite{Araneda:2022xii,Adamo:2026tnp}.
The minitwistor theory developed here is a key step forward from  this growing body of work given that it leads to a Penrose transform incorporating
perturbations.  The next step would be  to incorporate the full non-stationary perturbation theory into such a Penrose transform. 

\paragraph{Hamiltonians and non-commutative deformations.}
\label{sec:hamiltonian}
The symplectic geometry of the minitwistor space leads to a more direct route to linearised gravitational perturbations than via the Teukolsky equations.  Those  that remain within the OSTD class necessarily arise from Hamiltonian deformations of \(\mathcal{PT}_2\), i.e.,  which preserve the symplectic form \eqref{eq:kerrsymp} for Kerr, or in general \eqref{eq:todasympl2}. Therefore, these are generated by Hamiltonian deformations \(\mathcal{H}\), a cohomology class represented by holomorphic functions on overlaps away from the Toda divisor \cite{Takasaki:1991zs},
\begin{equation}\label{eq:hamiltoniandeltau}
\delta u = -\partial_Z I_{\mathcal{H}}, \qquad I_{\mathcal{H}}(x) = \frac{1}{2\pi i}\oint \mathcal{H}\big|_x\, \frac{d\zeta}{\zeta},
\end{equation}
in the coordinates \((X,Y,Z,\zeta)\) of \Cref{sec:todasymplectic}, where the cycle is held fixed as \(x\) varies and the normalisation of \(\mathcal{H}\) depends on that of \(\omega\). Since \(\mathcal{H}|_x\) is annihilated by the minitwistor Lax pair, \(\Delta_h I_{\mathcal{H}} = 0\). As \(\Box_g = -f\Delta_h\) on \(t\)-independent functions, the potential \(I_{\mathcal{H}}\) is a stationary massless scalar field on \(g\), and \(v = \delta u\) solves the linearised Toda equation \(v_{XX} + v_{YY} + (e^u v)_{ZZ} = 0\). The metric perturbation follows by linearising \eqref{eq:Wtoda}--\eqref{eq:htdlineelement2}, with \(\delta W = -Z^2 \partial_Z \delta u / 2\cone \).

In \cite{Bittleston:2025gxr} noncommutative deformations of the twistor geometry of the dKP were shown to give rise to the full KP equations.  There will be an analogous story here and it would be interesting to see where that might lead. 

\acknowledgments
We thank Tim Adamo, Lars Andersson, Bernardo Araneda, Maciej Dunajski, Adam Kmec, Atul Sharma, Paul Tod and Bernard Whiting for many useful discussions on these topics over the years.

\section*{Declarations}

AG \& LM are supported by the Simons Foundation Collaboration on Celestial Holography. LM is supported by the Leverhulme Trust under the Fellowship 
 RF-2026-561-9.  AG \& LM acknowledge the support of the Simons Foundation grant SFI-MPS-T-Institutes-00010825, and of the State Treasury funds as part of a task commissioned by the Minister of Science and Higher Education under the project Organization of the Simons Semesters at the Banach Center - New Energies in 2026--2028 (MNiSW/2025/DAP/491). LM thanks OpenAI for a ChatGPT Pro license as part of the Simons Foundation Collaboration on Celestial Holography; both OpenAI and Anthropic LLMs were used at several stages of this project.
All results were author-verified.
\appendix
\crefalias{section}{appendix}
\crefalias{subsection}{subappendix}

\section{Twistor constructions and symmetry reductions}
\label{sec:twistors-symmetries}

This section provides general background on the definition of twistor spaces for four-dimensional hyperkähler (self-dual, Ricci-flat) metrics and their symmetry reductions to minitwistor spaces. 

\subsection{Twistor space}

The twistor space of  flat spacetime \cite{Huggett:1986fs,Ward:1990vs} is $\CP^3-\CP^1$ and can be expressed as the total space of the rank-two bundle
\begin{equation}
\mathbb{PT} =
\mathcal{O}(1) \oplus \mathcal{O}(1) \to \mathbb{CP}^1
,
\end{equation}
with  homogeneous coordinates  \((\mu^{\dot{\alpha}}, \lambda_{\alpha})\), defined up to the scaling \((\mu^{\dot{\alpha}}, \lambda_{\alpha}) \sim (t \mu^{\dot{\alpha}}, t \lambda_{\alpha})\).  Here \(\mu^{\dot{\alpha}}\) are 
fibre coordinates and
\(\lambda_{\alpha}\) homogeneous coordinates on the $\CP^1$  base.  A point \(x^{\alpha\dot{\alpha}}\) of spacetime determines an embedded \(\mathbb{CP}^1\) with parameter \(\lambda_{\alpha}\) through the incidence relation
\begin{equation}
\mu^{\dot{\alpha}} = x^{\alpha\dot{\alpha}} \lambda_{\alpha}.
\end{equation}

For a general  spacetime with self-dual Weyl curvature, the twistor space can be constructed as a quotient of the projective spin bundle \(\mathbb{PS} \to M\) \cite{Atiyah:1978wi,Penrose:1986ca}. On \(\mathbb{PS}\), with fibre coordinate \(\lambda_{\alpha}\), consider the distribution spanned by the pair of vector fields
\begin{equation}
L_{\dot{\alpha}} = \lambda^{\alpha} \tilde{\nabla}_{\alpha\dot{\alpha}},
\end{equation}
the \textit{Lax pair}.  Here \(\tilde{\nabla}_{\alpha\dot{\alpha}}\) is the lift of the spin connection \(\nabla_{\alpha\dot{\alpha}}\) to \(\mathbb{PS}\),
\begin{equation}
\label{eq:nablalift3}
\nabla_{\alpha\dot{\alpha}} \underset{\text{lifts}}{\longrightarrow} \tilde{\nabla}_{\alpha\dot{\alpha}} = \nabla_{\alpha\dot{\alpha}} - {\Gamma_{\alpha\dot{\alpha}\beta}}^{\gamma} \lambda_{\gamma} \frac{\partial }{\partial \lambda_{\beta}},
\end{equation}
so that \(\tilde{\nabla}_{\alpha\dot{\alpha}} \lambda_{\beta} = 0\).  The distribution they span is integrable precisely when the Weyl tensor is self-dual, and the integral 2-surfaces project to totally-null anti-self-dual surfaces in space-time.\footnote{In fact beta-surfaces or dual twistors in Penrose conventions but following more recent practice we reverse definitions here.} The twistor space is then the quotient of \(\mathbb{PS}\) by the resulting foliation,
\begin{equation}
\mathcal{PT} = \mathbb{PS} \,/\, \langle L_{\dot{\alpha}} \rangle,
\end{equation}
giving a complex three-fold.  The nonprojective curved twistor space $\mathcal{T}$ can be defined to be the quotient of the nonprojective spin bundle by the distribution, and this will be the total space of a tautological line bundle denoted also by $\mathcal{O}(-1)$ over the projective version with Euler vector field given by the projection of $\lambda_\alpha\partial/\partial \lambda_\alpha$.  

In the self-dual Ricci-flat case, the undotted spin bundle is flat and the coordinates $\lambda_\alpha$ are constant in a flat spin-frame so that $\mathcal{PT}$ is fibred over \(\mathbb{CP}^1\).  Each point of \(M\) is again an embedded \(\mathbb{CP}^1\), now with normal bundle \(\mathcal{O}(1) \oplus \mathcal{O}(1)\) and can be expressed as a section of the fibration over the $\lambda$-Riemann sphere.

In this self-dual Ricci-flat (and therefore locally hyperkähler) case, the fibres of \(\mathcal{PT} \to \mathbb{CP}^1\) carry an \(\mathcal{O}(2)\)-valued symplectic form,\footnote{On a curved twistor or minitwistor space, when we say \(\mathcal{O}(2)\) what we mean is the appropriate power of the canonical bundle \(K\). In this case: \(K^{-1/2}\), whose restriction to any twistor line is \(\mathcal{O}(2) \to \mathbb{CP}^1\).} which on the spin bundle is
\begin{equation}
\Sigma = \Sigma^{\alpha\beta} \lambda_{\alpha} \lambda_{\beta},\qquad \Sigma^{\alpha\beta}:=e^\alpha_{\dot\alpha}\wedge e^{\beta\dot\alpha}
\end{equation}
with $e^{\alpha\dot\alpha}$ an orthonormal coframe, and \(\Sigma^{\alpha\beta}\) the anti-self-dual two-forms of the hyperkähler structure. This can also be represented dually as a Poisson-bivector up the fibres valued in $\mathcal{O}(-2)$.

\subsection{Self-dual spacetimes with symmetries}
\label{sec:SD-sym-EW}
When the  self-dual spacetime carries a non-null conformal Killing vector \(K\) we  obtain a three-manifold $B$ as its quotient by \(K\).  The quotient retains a Weyl structure, i.e.,  a conformal structure $[h]$  together with a preferred torsion-free connection $D_i$, that 
preserves the conformal class,
\begin{equation}
D_i h_{jk} = 2 \nu_i h_{jk},
\end{equation}
for a one-form \(\nu\) determined by the choice of  \(h\in [h]\).\footnote{Conventions for the Weyl 1-form differ by a factor of 2: \cite{Jones:1985pla,PedersenTod:1993} use \(\omega = 2\nu\), in terms of which the monopole equation below reads \(*(dW + \tfrac12 W \omega) = d\alpha\). We use \(\nu\) throughout.} It is \textit{Einstein--Weyl} when the symmetric trace-free part of the Ricci tensor of \(D\) vanishes. Self-duality of the four-metric forces this condition on the quotient, which is the content of the following.

\begin{thm}
[Jones--Tod \cite{Jones:1985pla}]. Let \((M,[g])\) be a self-dual conformal four-manifold with a non-null Killing vector \(K\). Then the space of trajectories \(B = M/K\) carries an Einstein--Weyl structure \((h,\nu)\). Conversely, given an Einstein--Weyl three-space \((B,h,\nu)\) together with a solution \(W\) of the monopole equation
\begin{equation}
*\!\left(dW + W\nu\right) = d\alpha, \label{eq:monopole}
\end{equation}
the four-metric
\begin{equation}
g = W h + W^{-1}(dt + \alpha)^2
\end{equation}
is self-dual, with Killing vector \(\partial_t\).
\end{thm}

The same quotient can be taken on twistor space by taking the Lie lift of the Killing vector to the spin bundle,
\begin{equation}
\label{eq:KVlift}
\tilde{K} = K^{\alpha\dot{\alpha}} \tilde{\nabla}_{\alpha\dot{\alpha}} + \lambda^{\alpha} \chi_{\alpha\beta} \frac{\partial }{\partial \lambda_{\beta}},
\end{equation}
where \(\tilde{\nabla}\) is the lift of the connection introduced above and \(\chi_{\alpha\beta}\) is the undotted part of the derivative of the Killing vector,
\begin{equation}
\label{eq:KVsplit}
\nabla_a K_b = \chi_{\alpha\beta} \epsilon_{\dot{\alpha}\dot{\beta}} + {\tilde \chi}_{\dot{\alpha}\dot{\beta}} \epsilon_{\alpha\beta}.
\end{equation}
The quotient of \(\mathcal{PT}\) by \(\tilde{K}\) is a complex surface \(\mathcal{PT}_2\) --- the \textit{minitwistor space} --- in which the curves of \(\mathcal{PT}\), with normal bundle \(\mathcal{O}(1) \oplus \mathcal{O}(1) \to \mathbb{CP}^1\), descend to rational curves with normal bundle \(\mathcal{O}(2) \to \mathbb{CP}^1\). That this surface recovers the same Einstein--Weyl space, intrinsically and without reference to the four-manifold, is Hitchin's minitwistor correspondence.

\begin{mdframed}
\noindent \textbf{Theorem (Hitchin \cite{Hitchin:1982vry}).} Let \(Z\) be a complex surface containing a rational curve with normal bundle \(\mathcal{O}(2) \to \mathbb{CP}^1\). Then the moduli space of such curves is a three-parameter family carrying a natural Einstein--Weyl structure. Conversely, the minitwistor space of any Einstein--Weyl three-space is of this form.
\end{mdframed}

\paragraph{The hyperkähler case.}
In this case the structure of the minitwistor space depends on the undotted part \(\chi_{\alpha\beta}\) of the derivative of the Killing vector \eqref{eq:KVsplit}, and there are two cases
 \cite{Gibbons:1979xm}.

\textit{Triholomorphic (\(\chi_{\alpha\beta} = 0\)).} When \(\chi_{\alpha\beta} = 0\) the lift \eqref{eq:KVlift} has no component along the \(\mathbb{CP}^1\), so the projection \(\mathcal{PT} \to \mathbb{CP}^1\) descends to the minitwistor space. The \(\mathcal{O}(2)\)-valued symplectic form \(\Sigma = \Sigma^{\alpha\beta} \lambda_{\alpha} \lambda_{\beta}\) then descends to an \(\mathcal{O}(2)\)-valued one-form \(K \lrcorner \Sigma\) on the fibres of \(\mathcal{PT}_2 \to \mathbb{CP}^1\), which is closed,
\begin{equation}
0 = \mathcal{L}_K \Sigma = d(K \lrcorner \Sigma),
\end{equation}
so that locally \(K \lrcorner \Sigma = d\mu\) for an \(\mathcal{O}(2)\)-valued coordinate \(\mu\), the Hamiltonian that generates the action of $K$. The minitwistor space is thus the total space of \(\mathcal{O}(2) \to \mathbb{CP}^1\), the \textit{flat minitwistor space} \cite{Hitchin:1982gh}, corresponding to flat \(\mathbb{R}^3\).  This leads to the  Gibbons--Hawking four-metrics  \cite{Tod:1979tt},
\begin{equation}
ds^2 = W \left( dX_1^2 + dX_2^2 + dX_3^2 \right) + W^{-1} \left( dt + \alpha \right)^2, \qquad *dW = d\alpha.
\end{equation}
The full twistor space is the total space of a line bundle over the minitwistor space determined by a cohomology class $[g]\in H^1(\mathcal{O}(2), \mathcal{O})$.  This can be inserted into the  Penrose transform as an explicit contour integral,
\begin{equation}
W(\vec{x}) = \oint D\lambda\, \frac{\partial }{\partial \mu} g \Big|_{\mu = x^{\alpha\beta} \lambda_{\alpha} \lambda_{\beta}},
\end{equation}
where \(g \in H^1(\mathbb{PT}_2, \mathcal{O})\). This is the symmetry reduction of the four-dimensional flat-space Penrose transform, and Whittaker's 1902 formula for solutions of the flat Laplacian on \(\mathbb{R}^3\) \cite{WhittakerWatson:2021,Whittaker:1902}.

\textit{Non-triholomorphic (\(\chi_{\alpha\beta} \neq 0\)).} Here the projection to \(\mathbb{CP}^1\) is no longer preserved, but the hyperkähler condition supplies the missing structure another way. The Ricci identity for a Killing vector, \(\nabla_a \nabla_b K_c = R_{bcad} K^d\), has undotted part
\begin{equation}
\nabla_{\alpha\dot{\alpha}} \chi_{\beta\gamma} = -\Psi_{\alpha\beta\gamma\delta} {K^{\delta}}_{\dot{\alpha}} + \text{(Ricci terms)} = 0,
\end{equation}
so that \(\chi_{\alpha\beta}\) is covariantly constant. So, the object \(\chi_{\alpha\beta} \lambda^{\alpha} \lambda^{\beta}\) on the spin bundle is annihilated by the twistor Lax pair and \(\tilde{K}\) and so descends to a global section of \(\mathcal{O}(2)\) on the minitwistor space. We call such a section a \textit{Toda section} \cite{Pontecorvo:1992Twistor}: its existence characterises the minitwistor space as the \(SU(\infty)\)-Toda minitwistor space as shown in Appendix \ref{sec:suinftyminitwistor}. 
Since the canonical bundle is $\mathcal{O}(-4)$, it takes values in the square root of the anticanonical bundle.

\subsection{Hyperkähler with two commuting Killing vectors}
\label{sec:secondcommuting}

Suppose now that the hyperkähler spacetime, with its non-triholomorphic Killing vector \(K\), admits a second Killing vector \(L\) commuting with \(K\). Then some combination of the two is triholomorphic, and the spacetime is therefore Gibbons-Hawking.

To see this, write their derivatives as
\begin{equation}
\nabla_a K_b = \epsilon_{\alpha\beta} \tilde{\chi}_{\dot{\alpha}\dot{\beta}} + \epsilon_{\dot{\alpha}\dot{\beta}} \chi_{\alpha\beta}, \qquad \nabla_a L_b = \epsilon_{\alpha\beta} \tilde{G}_{\dot{\alpha}\dot{\beta}} + \epsilon_{\dot{\alpha}\dot{\beta}} G_{\alpha\beta}.
\end{equation}
The claim is that \(\chi_{\alpha\beta} \propto G_{\alpha\beta}\). Commutation,
\begin{equation}
[K,L] = K^a \nabla_a L_b - L^a \nabla_a K_b = 0,
\end{equation}
acted on with \(\nabla^{\gamma\dot{\beta}}\), gives
\begin{equation}
{\chi_{(\alpha}}^{\gamma} G_{\beta)\gamma} = 0,
\end{equation}
which makes \(\chi_{\alpha\beta}\) and \(G_{\alpha\beta}\) linearly dependent. If \(G\neq0\), write \(\chi=aG\); their covariant constancy (see below) makes \(a\) constant, so \(K-aL\) is triholomorphic. If \(G=0\), then \(L\) is already triholomorphic. Relabelling, we take \(L\) to be the triholomorphic Killing vector and \(K\) its non-triholomorphic, commuting partner.

\begin{figure}[h!]
  \centering
\begin{tikzpicture}[
  >=Stealth,
  every node/.style={align=center}
]

\coordinate (Top)    at (0,  3);
\coordinate (Left)   at (-6, 0);
\coordinate (Right)  at ( 6, 0);
\coordinate (Bottom) at (0, -3);

\node (PT)   at (Top)    {\(\mathcal{PT}_3\)};
\node (PT2L) at (Left)   {$\mathbb{PT}_2$\\[-2pt]\footnotesize Flat minitwistors};
\node (PT2R) at (Right)  {$\mathcal{PT}_2$\\[-2pt]\footnotesize Toda minitwistors};
\node (PT1)  at (Bottom){$\mathcal{PT}_1$\\[-2pt]\footnotesize ``Microtwistors''};

\draw[->, thick] (PT) -- (PT2L);
\draw[->, thick] (PT) -- (PT2R);

\draw[<->, thick] (PT2L) -- node[above]{Ward map} (PT2R);

\draw[->, thick] (PT2L) -- (PT1);
\draw[->, thick] (PT2R) -- (PT1);

  \end{tikzpicture}
  \caption{A second commuting Killing vector means one combination is triholomorphic so there is a reduction to flat minitwistor space and the full solution must be controlled by a symmetry reduction of the flat Laplacian. This implies a map between a symmetry reduction of \(SU(\infty)\)-Toda and the axially-symmetric flat Laplacian so that with an extra commuting symmetry, Toda linearises.}
  \label{fig:wardtransform}
\end{figure}
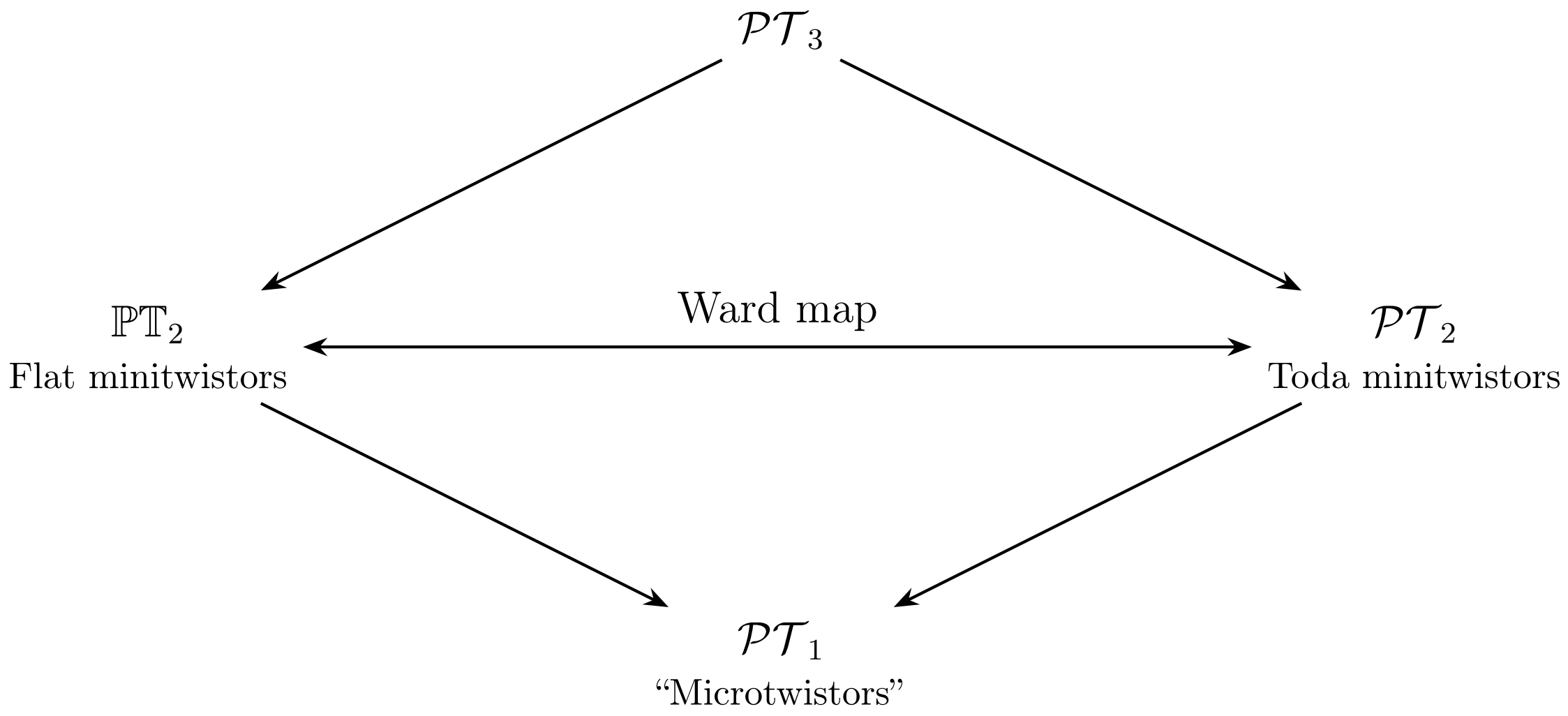

We may now reduce the spacetime, and its twistor space, by either Killing vector. Reducing on the triholomorphic \(L\) gives flat minitwistor space and conformally flat \(\mathbb{R}^3\); reducing on the non-triholomorphic \(K\) gives the \(SU(\infty)\)-Toda minitwistor space. In each case the remaining symmetry descends and can be quotiented out in turn, and both routes terminate at the same one-dimensional \textit{microtwistor} space, as in \Cref{fig:wardtransform}. We follow each route in turn before relating them by Ward's map.

\paragraph{The left route.}

Reduce first on the triholomorphic Killing vector \(L\). This gives the flat minitwistor space
\begin{equation}
\mathbb{PT}_2 = \text{Tot} \left( \mathcal{O}(2) \to \mathbb{CP}^1 \right),
\end{equation}
corresponding to conformally flat \(\mathbb{R}^3\). Because \([L,K]=0\), the remaining Killing vector \(K\) descends to an isometry of \(\mathbb{R}^3\). Since \(K\) generates a circle action, it descends to a rotation, and we may take \(K=\partial_\phi\). The monopole \(W\) is then axisymmetric and the spacetime is controlled by the axisymmetric Laplace equation on \(\mathbb{R}^3\). It will be convenient to trade \(W\) for a potential \(V(\rho,z)\) with \(W \propto V_{zz}\), which satisfies the same equation since \(\partial_z\) commutes with the axisymmetric Laplacian, and which is the function that enters the Ward transform below,
\begin{equation}
\label{eq:reducedlaplace}
V_{zz} + \rho^{-1} \left( \rho V_{\rho} \right)_{\rho} = 0.
\end{equation}
On the minitwistor side, the incidence relation in cylindrical coordinates for flat minitwistor space is
\begin{equation}
\mu = x^{\alpha\beta} \lambda_{\alpha} \lambda_{\beta}, \qquad x^{\alpha\beta} = \frac{i}{\sqrt{2}}
\begin{pmatrix}
  -\rho e^{-i\phi} & z \\ z & \rho e^{i\phi}
\end{pmatrix},
\end{equation}
or expanding,
\begin{equation}
\mu = \frac{i}{\sqrt{2}} \left( \rho e^{i\phi} \lambda_1^2 + 2z \lambda_0 \lambda_1 - \rho e^{-i\phi} \lambda_0^2 \right).
\end{equation}
The action of \(K\) sends \(\phi \to \phi + \phi_0\), which induces the transformation of twistor coordinates
\begin{equation}
\lambda_0 \to e^{i\phi_0/2} \lambda_0, \qquad \lambda_1 \to e^{-i\phi_0/2} \lambda_1, \qquad \mu \to \mu.
\end{equation}
The only weight-zero invariant is therefore
\begin{equation}
\label{eq:flatgamma7}
\gamma=\frac{\mu}{i\sqrt2\lambda_0\lambda_1}=z+\frac\rho2(\zeta-\zeta^{-1}), \qquad \zeta := \frac{\lambda_1}{\lambda_0} e^{i\phi},
\end{equation}
and the microtwistor space is the quotient by \(K\) and has coordinate \(\gamma\).
A class \(g(\gamma) \in H^1(\mathcal{PT}_1, \mathcal{O})\) thus corresponds to an axisymmetric solution of the Laplace equation, and the flat minitwistor Penrose transform of \(g\), which produces the monopole, reduces to a contour integral on the microtwistor space,
\begin{equation}
\label{eq:naivemicropenrose}
  \begin{split}
    W(\vec{x}) &= \frac{i\sqrt2}{2\pi i} \oint D\lambda \frac{\partial }{\partial \mu} g(\gamma)|_{\vec{x}} \\
&= \frac{1}{2\pi i} \oint D\lambda \frac{1}{\lambda_0\lambda_1} g'(\gamma)|_{\vec{x}} \\
&= \frac{1}{2\pi i} \oint \frac{d\zeta}{\zeta}\ g'(\gamma)|_{\vec{x}}.
  \end{split}
\end{equation}
which is a symmetry reduction  of Whittaker's general solution of the Laplacian \cite{Ward:1982bf,WoodhouseMason:1988} where in the axis regular case, it is shown that $g'$ is an analytic continuation of $W|_{\rho=0}$  with $z=\gamma$.
Since \(\partial_z\) acts on the integrand as \(d/d\gamma\), the potential \(V\) is given by the same integral with \(g'\) replaced by a second antiderivative, up to normalisation; it is in this form, as the transform of an antiderivative of the transition data, that the integral reappears in \Cref{sec:warddict}.

Conversely, an axisymmetric \(W(\rho,z)\) determines \(g'(\gamma)\) from its value on the axis,
\begin{equation}
\label{eq:axislimiting}
g'(\gamma = z) = W(\vec{x})|_{\rho = 0}.
\end{equation}

It is clear that these formulae assume regularity in the axis limit \(\rho \to 0\). We will see that the data which defines black hole solutions is not regular and so this machinery must be extended which we do in \Cref{sec:microtwistorgeometry}. The issue here is that the naive analysis of invariant coordinates misses the fact that the microtwistor space is non-Hausdorff.

\paragraph{The right route.}
\label{sec:the-right-route}
Reduce first on the non-triholomorphic Killing vector \(K\). The minitwistor space is then the \(SU(\infty)\)-Toda minitwistor space, and the remaining triholomorphic \(L\) acts on the Toda Einstein-Weyl space \(h = e^u(dX^2 + dY^2) + dZ^2\). Since \(L\) is triholomorphic it preserves every Kähler form of the hyperkähler structure, including the one \(\Omega\) preserved by \(K\) with \(K \lrcorner \Omega = dZ\) that fixes the preferred direction \(Z\); hence \(L\) preserves \(Z\) and
\begin{equation}
L = a \partial_X + b \partial_Y.
\end{equation}
A non-zero Killing vector of the simply-connected two-metric can be straightened out, so we take \(L = \partial_Y\) without loss of generality. The spacetime is then controlled by the symmetry-reduced Toda equation
\begin{equation}
\label{eq:reducedtoda7}
u_{XX} + \left( e^u \right)_{ZZ} = 0.
\end{equation}
The global section of \(\mathcal{O}(2)\) (Toda section) endows the complement of its zero divisor in the minitwistor space with a holomorphic symplectic form whose Hamiltonian with respect to the triholomorphic Killing vector is the microtwistor coordinate \(\gamma\), as shown in \Cref{sec:warddict}.

\paragraph{Ward transform.}

Since we are free to take either route to the same microtwistor space, there is an induced map between solutions of the axisymmetric Laplace equation and of the reduced Toda equation. Given a solution \(V\) of the Laplace equation, set
\begin{equation}
\label{eq:wardtransform7}
X=V_z,\qquad Z=\rho V_\rho,\qquad u=\log\rho^2;
\end{equation}
then \(u\) solves the reduced Toda equation. This is Ward's transform; the proof can be found in \cite{Ward:1990qt} or fully worked out in \cite{Tod:2020ual}. We construct a proof directly on twistor space in \Cref{sec:warddict}.

\section{Einstein-Weyl spaces in three dimensions}
\label{sec:einsteinweyl}
\paragraph{Cartan calculus for vectors.}
A Weyl space is a complex 3-fold with a torsion-free connection \(D\) such that
\begin{equation}
D_ih_{jk} = 2 \nu_i h_{jk}
\end{equation}
for some 1-form \(\nu = \nu_i e^i\), as in \Cref{sec:twistors-symmetries}. \(D\) is called a Weyl
connection. \(h_{ij}\) is a representative of a conformal class
\([h]\) and under a conformal rescaling,
\begin{align}
h &\to \Omega^2 h & \nu \to \nu + d \ln \Omega.
\end{align}

We can express the Einstein-Weyl condition with respect to the Weyl connection or with respect to the Levi-Civita connection \(\nabla\) of the representative metric \(h\). To relate the two connections consider that the difference of two connections is a tensor,
\begin{equation}
\left( D_i - \nabla_i \right) v^j  =(\nu^j h_{ki} - \delta^j_k \nu_i - \delta^j_i \nu_k )v^k
\label{D-nabla}
\end{equation}
which follows from   \(\left( D_i - \nabla_i \right) h_{jk}=2\nu_ih_{jk}\). 
Thus
\begin{equation}
{\gamma^k}_{ij} - {\Gamma^k}_{ij} = \nu^k h_{ij} - \delta^k_i \nu_j - \delta^k_j \nu_i .
\end{equation}
Here \({\Gamma^i}_j:=\Gamma^i_{kj}e^k\) and \({\gamma^i}_j:=\gamma^i_{kj}e^k\) define the connection 1-forms for the Levi-Civita and Weyl connections respectively.
Both connections are torsion-free and thus satisfy Cartan's first structural equation,
\begin{align}
de^i + {\Gamma^i}_j \wedge e^{j}&= 0  & de^i + {\gamma^i}_j \wedge e^{j} &= 0 \, .
\end{align}
The Levi-Civita connection has the usual metric-preserving condition
\begin{equation}
\Gamma_{(ij)} = 0
\end{equation}
while the Weyl connection is only conformal-metric-preserving and satisfies
\begin{equation}
\gamma_{(ij)} = - \nu h_{ij}
\end{equation}

We write \(R\) for the curvature of the Weyl connection \(D\) and \(\mathring{R}\) for that of the Levi-Civita connection \(\nabla\) of the representative metric \(h\). The Einstein-Weyl equation is
\begin{equation}
R_{(ij)} - \frac{1}{3}R h_{ij} = 0.
\end{equation}

Equivalently in terms of the Levi-Civita connection and the 1-form \(\nu\),\footnote{In terms of the 1-form \(\omega = 2\nu\) used in \cite{Jones:1985pla,PedersenTod:1993}, this reads \(\mathring{R}_{(ij)} + \frac12 \nabla_{(i}\omega_{j)} + \frac14 \omega_i \omega_j \propto h_{ij}\).}

\begin{equation}
\label{eq:ewnu}
\mathring{R}_{ij} + \nabla_{(i}\nu_{j)} + \nu_i\nu_j - \frac13 h_{ij} \left(\mathring{R} + \nabla_k \nu^k + \nu^2 \right) = 0.
\end{equation}

\paragraph{Cartan calculus for spinors.}

For a 3 dimensional manifold \(\mathcal{W}\) we have the relationship,
\begin{equation}
T\mathcal{W} \cong \mathbb{S}^{(\alpha} \otimes \mathbb{S}^{\beta)}
\end{equation}
between the tangent bundle of \(\mathcal{W}\) and the (unprimed) spin bundle. We will use the index clumping convention \(i \sim (\alpha\beta)\), \(j \sim (\gamma\delta)\), \(k \sim (\mu\nu)\), each vector index standing for a symmetric pair of spinor indices. For example we may write
\begin{equation}
h_{ij} = \epsilon_{\alpha\gamma} \epsilon_{\beta\delta},
\end{equation}
symmetrised over each pair.

Now we introduce a spinor dyad \({\varepsilon^{\alpha}}_{\underline{\alpha}}\). Let \(\lambda_{\alpha}\) be a coordinate on \(\mathbb{S}\) then using Leibniz we have,
\begin{equation}
D\lambda_{\underline{\alpha}} := {\varepsilon^{\alpha}}_{\underline{\alpha}} d\lambda_{\alpha} = d\lambda_{\underline{\alpha}} - {\gamma^{\underline{\beta}}}_{\underline{\alpha}} \lambda_{\underline{\beta}}
\end{equation}
where \({\gamma^{\underline{\beta}}}_{\underline{\alpha}}\) is a connection on the spin bundle. This is the lift of \(d\lambda_{\alpha}\) to the spin-bundle. Given a basis \(e^{\alpha\beta}\) of 1-forms on the base space \(\mathcal{W}\), we can define the lift,
\begin{equation}
e^{\underline{\alpha\beta}} := {\varepsilon_{\alpha}}^{\underline{\alpha}} {\varepsilon_{\beta}}^{\underline{\beta}} e^{\alpha\beta} 
\end{equation}
From now on let us drop the bars under indices. We have a basis of 1-forms
\begin{equation}
\left\{ D\lambda_{{\alpha}}, e^{{\beta\gamma}} \right\}
\end{equation}
which form an adapted coframe on \(\mathbb S\); the horizontal distribution is the common kernel of the \(D\lambda_\alpha\). There is a corresponding basis of vector fields 
\begin{equation}
\left\{ D_{{\alpha\beta}}, D^{{\alpha}} \right\}
\end{equation}
which must satisfy
\begin{align}
D_{{\alpha\beta}} \lrcorner e^{{\gamma\delta}} &= \delta_{\alpha}^{({\gamma}}\delta_{\beta}^{{\delta} )} & D_{{\alpha\beta}} \lrcorner D\lambda_{{\gamma}} &= 0 \nonumber \\
D^{{\alpha}} \lrcorner e^{{\beta\gamma}} &= 0 & D^{{\alpha}} \lrcorner D\lambda_{{\beta}} &= \delta_{{\beta}}^{{\alpha}}.
\end{align}

One can show that these constraints give,
\begin{align}
D_{\alpha\beta} &= e_{\alpha\beta} + {\gamma^{\gamma}}_{\delta\alpha\beta} \lambda_{\gamma} \frac{\partial }{\partial \lambda_{\delta}}, &  D^{\alpha} = \frac{\partial }{\partial \lambda_{\alpha}}
\end{align}
as the lift of a basis of vector fields.

The relationship between the connection on the spin bundle and the connection on the tangent bundle is
\begin{equation}
\label{eq:vectospinconn}
{\gamma^{\alpha\beta}}_{\gamma\delta} = 2 {\gamma^{(\alpha}}_{(\gamma} \delta^{\beta)}_{\delta)},
\end{equation}
which can be shown by considering the covariant derivative acting on a clumped index.

Using this relation, the torsion-free condition, Cartan's first structural equation, with respect to the spin connection is
\begin{equation}
De^{\alpha\beta} = de^{\alpha\beta} + 2 {\gamma^{(\alpha}}_{\gamma} \wedge e^{\beta) \gamma} = 0
\end{equation}
and the same holds for \({\Gamma^{\alpha}}_{\beta}\) the spin connection associated to the Levi-Civita connection. The metric-preserving and conformal-metric preserving conditions become
\begin{align}
\Gamma_{[\alpha\beta]} &= 0, & 2\gamma_{[\alpha\beta]} &= \epsilon_{\alpha\beta} \nu
\end{align}
The trace part of \(\gamma\) records the conformal weight carried by the spin bundle: since \(h_{ij} = \epsilon_{\alpha\gamma}\epsilon_{\beta\delta}\) has conformal weight \(2\), the symplectic form \(\epsilon_{\alpha\beta}\) has weight \(1\), so the spin bundle is a square root of a density line bundle and each spinor index carries conformal weight \(\frac12\).

\paragraph{Vector and spinor curvature.}
We can define curvature in two equivalent ways. Either by 
\begin{equation}
D^2 \lambda_{\alpha} = -\lambda_{\beta} \left( d{\gamma^{\beta}}_{\alpha} + {\gamma^{\beta}}_{\gamma} \wedge {\gamma^{\gamma}}_{\alpha} \right) =: -{R^{\beta}}_{\alpha} \lambda_{\beta}
\end{equation}
or from the vertical part of the commutator of horizontal lifts, with the free frame indices differentiated covariantly.

Using \eqref{eq:vectospinconn}, we can relate the vector and spinor curvatures. One finds,
\begin{equation}
{R^i}_j = d {\gamma^i}_j + {\gamma^i}_k \wedge {\gamma^k}_j = 2 {R^{(\alpha}}_{(\gamma} \delta^{\beta)}_{\delta)}
\end{equation}
with the clumping convention \(i \sim (\alpha\beta)\) and \(j \sim (\gamma\delta)\).

\paragraph{Lax pair.}

Curvature is given by
\begin{equation}
[D_{\alpha\beta}, D_{\gamma\delta}] = {R^{\rho}}_{\sigma\alpha\beta\gamma\delta} \lambda_{\rho} \frac{\partial }{\partial \lambda_{\sigma}}.
\end{equation}
It is a vector 2-form and so in 3 dimensions it is related to a 1-form
\begin{equation}
R_{\rho\sigma ij}  =: {\epsilon_{ij}}^k \tilde{R}_{\rho\sigma k} = {\epsilon_{ij}}^k \tilde{R}_{\rho\sigma \mu\nu} 
\end{equation}
where, with \(i \sim (\alpha\beta)\), \(j \sim (\gamma\delta)\), \(k \sim (\mu\nu)\),
\begin{equation}
{\epsilon_{ij}}^k = i{\delta_{\alpha}}^{\mu} {\delta_{\delta}}^{\nu}\epsilon_{\gamma\beta} - i{\delta_{\gamma}}^{\mu}{\delta_{\beta}}^{\nu}\epsilon_{\alpha\delta}.
\end{equation}

The conformal metric preserving condition on the connection gives 
\(2R_{[\rho\sigma]} = \epsilon_{\rho\sigma} d\nu\)
or
\begin{equation}
\label{eq:spinormetricpreserving}
2\tilde{R}_{[\rho\sigma]\mu\nu} = \epsilon_{\rho\sigma} (*d\nu)_{\mu\nu}.
\end{equation}

The torsion-free condition \(\epsilon^{jkl} {R^i}_{jkl} = 0\) gives
\begin{equation}
  \begin{split}
    2\epsilon^{jkl}{\epsilon_{kl}}^m \tensor{\tilde{R}}{^{\alpha}_{\gamma\mu\nu}} {\delta_{\delta}}^{\beta} &= 0 \\
    \implies \tensor{\tilde{R}}{_{(\alpha|\gamma}^{\gamma}_{|\beta)}} &= 0
                                                                        \label{eq:spinortorsionfree}
  \end{split}
\end{equation}

We can decompose \(\tilde{R}_{\alpha\beta\gamma\delta}\) into symmetric spinors. Without symmetries it has 12 independent components. The torsion-free condition \eqref{eq:spinortorsionfree} brings this down to 9 of which 3 will be related to \(d\nu\) by \eqref{eq:spinormetricpreserving}. One can show that the only possible decomposition satisfying the symmetries is
\begin{equation}
\label{eq:spinordecomposition}
\tilde{R}_{\alpha\beta\gamma\delta} = C_{\alpha\beta\gamma\delta} + C_{(\alpha|(\gamma}\epsilon_{\delta)|\beta)} - C_{\gamma\delta} \epsilon_{\alpha\beta} + C\epsilon_{\alpha(\gamma} \epsilon_{\delta)\beta}
\end{equation}
for symmetric spinors \(C_{\alpha\beta\gamma\delta}\), \(C_{\alpha\beta}\) and a scalar \(C\).

We would like to determine the integrability condition for the Lax pair
\begin{equation}
\label{eq:laxpair}
L_{\beta} = \lambda^{\alpha}D'_{\alpha\beta}
\end{equation}
where \(D_i'\) is a weighted covariant derivative
\begin{equation}
D_i' = D_i + w\nu_i \lambda \cdot \frac{\partial }{\partial \lambda}.
\end{equation}
The \(\nu\)-term compensates the conformal weight of the spin bundle: the \(U(1)\) part of the spin curvature is the Faraday form \(d\nu\) of the Weyl structure, which is not constrained by the Einstein--Weyl equation, and \(w\) is fixed by requiring that it cancel from the integrability condition.

The integrability condition is,
\begin{align}
\lambda^{\alpha}\lambda^{\gamma} [D'_{\alpha\beta}, D'_{\gamma\delta}] &= -\lambda^{\alpha} \lambda^{\gamma} \lambda^{\rho} \left[ R_{\rho\sigma\alpha\beta\gamma\delta} + w \left( d\nu \right)_{ij} \epsilon_{\sigma\rho} \right] \frac{\partial }{\partial \lambda_{\sigma}} \nonumber \\
&= -\lambda^{\alpha} \lambda^{\gamma} \lambda^{\rho} \left[ R_{\rho\sigma\alpha\beta\gamma\delta} - 2w R_{[\rho\sigma]\alpha\beta\gamma\delta} \right] \frac{\partial }{\partial \lambda_{\sigma}} \nonumber \\
&= i \lambda^{\alpha} \lambda^{\gamma} \lambda^{\rho} \left[ \tilde{R}_{\rho\sigma\alpha\gamma} - 2w \tilde{R}_{[\rho\sigma]\alpha\gamma} \right] \epsilon_{\beta\delta} \frac{\partial }{\partial \lambda_{\sigma}}
\end{align}
Let us examine the quantity in square brackets. Substitute in the decomposition \eqref{eq:spinordecomposition},
\begin{align}
\tilde{R}_{\alpha\beta\gamma\delta} - 2w \tilde{R}_{[\alpha\beta]\gamma\delta} &= C_{\alpha\beta\gamma\delta} + C_{\beta(\gamma}\epsilon_{\delta)\alpha} + \left( 2w - \frac{1}{2} \right) \epsilon_{\alpha\beta} C_{\gamma\delta} + C \epsilon_{\alpha(\gamma} \epsilon_{\delta)\beta}
\end{align}
The \(C_{\gamma\delta}\) term carries the Faraday curvature and survives the symmetrisation, so integrability fixes \(w = \frac14\), the \(\frac12\) in its coefficient being the weight of the two spinor indices. Then,
\begin{align}
\lambda^{\alpha}\lambda^{\gamma} [D'_{\alpha\beta}, D'_{\gamma\delta}] &= i \lambda^{\alpha} \lambda^{\gamma} \lambda^{\rho} \left[ C_{\rho\sigma\alpha\gamma} + C_{\sigma(\alpha}\epsilon_{\gamma)\rho} + C \epsilon_{\sigma(\alpha} \epsilon_{\gamma)\rho} \right] \epsilon_{\beta\delta} \frac{\partial }{\partial \lambda_{\sigma}}
\end{align}
and the second and third term in square brackets vanish due to the symmetrisation on \(\alpha\gamma\rho\) induced by \(\lambda^{\alpha} \lambda^{\gamma} \lambda^{\rho}\).
So the integrability condition is
\begin{equation}
C_{\alpha\beta\gamma\delta} = 0.
\end{equation}

It turns out that expressed in terms of tensorial curvature quantities, this is the Einstein-Weyl equation,
\begin{equation}
\label{eq:ew2}
R_{(ij)} - \frac{1}{3}R h_{ij} = 0.
\end{equation}
To show this, let us express \eqref{eq:ew2} in terms of spinor curvature quantities. Some algebra shows that the Ricci tensor is given by
\begin{equation}
\label{eq:ricciwrttilde}
R_{ij} = 2i \left[ {\tilde{R}^{\mu}}_{\alpha\mu\delta}\epsilon_{\gamma\beta} - \tilde{R}_{\delta\alpha\gamma\beta}\right], \qquad i \sim (\alpha\beta),\ j \sim (\gamma\delta).
\end{equation}

The Einstein-Weyl equation says that the symmetric traceless part of the Ricci tensor vanishes. In spinor notation this is given by symmetrising over \((\alpha\gamma)\) and \((\beta\delta)\). Since this expression is already symmetric within the pairs \((\alpha\beta)\) and \((\gamma\delta)\), we have a symmetrisation over all four indices. The first term of \eqref{eq:ricciwrttilde} vanishes and so
\begin{equation}
\label{eq:spinorEW}
\tilde{R}_{(\alpha\beta\gamma\delta)} = 0
\end{equation}
or in terms of the decomposition \eqref{eq:spinordecomposition},
\begin{equation}
C_{\alpha\beta\gamma\delta} = 0
\end{equation}
is the Einstein-Weyl equation. Therefore, we have a Lax pair representation \eqref{eq:laxpair} of the Einstein-Weyl equation \cite{Dunajski:2000rf}.

\section{Toda minitwistor spaces}
\label{sec:suinftyminitwistor}

In this appendix we prove that a minitwistor space with a non-degenerate\footnote{Carrying distinct zeros on each twistor line. A section with a double zero on each line is the square of a section of \(K^{-1/4}\), which instead gives the dKP equation \cite{Dunajski:2000rf}.} global section of \(K^{-1/2} \sim \mathcal{O}(2)\) corresponds to an Einstein-Weyl space which can be put in \textit{Toda} form. This result is due to LeBrun \cite[\S6]{LeBrun:1991} and the three-dimensional route below is outlined in \cite{Calderbank:2000Toda}.

We begin with an object on minitwistor space, a global section of \(\mathcal{O}(2)\), \(\phi \in \Gamma(\mathcal{O}(2))\) which we call a Toda section. Since it has a life in minitwistor space, it must be annihilated by the Lax pair \eqref{eq:laxpair}. On the spin bundle \(\phi = \phi_{\beta\gamma} \lambda^{\beta} \lambda^{\gamma}\), and each factor of \(\lambda\) carries conformal weight \(\frac12 + w = \frac34\), the spinor-index charge together with the twist of \(D'\), so \(\phi_{\beta\gamma}\) is an object of conformal weight \(\frac32\),
\begin{align}
L_{\delta} \phi &= \lambda^{\alpha} \lambda^{\beta} \lambda^{\gamma} \hat{D}_{\alpha\delta} \phi_{\beta\gamma} = 0, \qquad \hat{D}_i := D_i - \tfrac32 \nu_i, \nonumber \\
&\implies \tensor{\hat{D}}{_{\delta(\alpha}} \tensor{\phi}{_{\beta\gamma)}} = 0
\label{eq:killingspinor}
\end{align}
This gives us a preferred vector field in 3-space.

Consider the object \(\hat{D}_{\alpha\beta} \phi_{\gamma\delta}\) and its decomposition into symmetric spinors. The symmetry in \(\alpha\beta\) and \(\gamma\delta\) means we can write
\begin{equation}
\hat{D}_{\alpha\beta} \phi_{\gamma\delta} = \sigma_{\alpha\beta\gamma\delta} + \tensor{\xi}{_{(\alpha|(\gamma}} \tensor{\epsilon}{_{\delta)|\beta)}} + \vartheta \tensor{\epsilon}{_{\alpha(\gamma}} \tensor{\epsilon}{_{\delta)\beta}}
\end{equation}
for totally symmetric spinors \(\sigma_{\alpha\beta\gamma\delta}\) and \(\xi_{\alpha\beta}\) and a scalar \(\vartheta\). These correspond to shear, curl and divergence respectively.
 The relation to tensorial quantities is
\begin{align}
\hat{D}_{(\alpha\beta} \phi_{\gamma\delta)} &\sim \hat{D}_{(i}\phi_{j)} - \frac13 \hat{D}_k \phi^k h_{ij} \\
\tensor{\hat{D}}{^{\gamma}_{(\alpha}} \tensor{\phi}{_{\beta)\gamma}} &\sim \hat{D}_{[i}\phi_{j]} \\
\hat{D}_{\alpha\beta} \phi^{\alpha\beta} &\sim \hat{D}_i \phi^i.
\end{align}

The constraint \eqref{eq:killingspinor} translates to the vanishing of
the shear and of the curl, i.e.\ of the symmetric spinors
\(\sigma_{\alpha\beta\gamma\delta}\) and \(\xi_{\alpha\beta}\); only the
divergence \(\vartheta\) survives. Since the antisymmetrised derivative of a
1-form with respect to any torsion-free connection is the exterior
derivative, the curl part reads
\begin{equation}
2 \hat{D}_{[i} \phi_{j]} = \left( d\phi - \tfrac32\, \nu \wedge \phi \right)_{ij} = 0,
\end{equation}
so that \(\phi \wedge d\phi = 0\) and by Frobenius \(\phi_i = f (dZ)_i\) for functions \(f, Z\). Conformal rescalings act on \(f\) (as \(\phi_i\) has conformal weight \(\frac32\)), and we use this freedom to set
\begin{equation}
\phi_i = (dZ)_i,
\end{equation}
whereupon \(d\phi = 0\) and the curl part becomes
\begin{equation}
\label{eq:nualigned}
\nu \wedge dZ = 0 .
\end{equation}

Let us divide up the symmetric spinor \(\phi_{\alpha\beta}\) into principal spinors
\begin{equation}
\phi_{\alpha\beta} =:N\, o_{(\alpha} \iota_{\beta)}
\end{equation}
where \(o_{\alpha} \iota^{\alpha} = 1\). We have \(\phi_i \phi^i = -\frac12 N^2\).

Now consider,
\begin{align}
0 &= o^{\beta} o^{\gamma} o^{\delta} \hat{D}_{\alpha(\beta} \phi_{\gamma\delta)} = o^{\beta} o^{\gamma} o^{\delta} D_{\alpha(\beta} \phi_{\gamma\delta)} \nonumber \\
&= N o^{\beta} o^{\gamma} o^{\delta} \left( D_{\alpha(\beta} o_{\gamma} \right) \iota_{\delta)} \nonumber \\
&\implies o^{\beta} o^{\gamma} D_{\alpha\beta} o_{\gamma} = 0
\end{align}
where the weight term drops in the first equality since it contains \(\phi_{\gamma\delta} o^{\gamma} o^{\delta} \propto o_{\gamma} o^{\gamma} = 0\), and similarly for \(\iota_{\alpha}\) so that both \(o_{\alpha}\) and \(\iota_{\alpha}\) are geodesic shear-free.

Define a triad of 1-forms,
\begin{align}
\tilde{Z}_{\alpha\beta} &:=  \sqrt{2}i o_{(\alpha} \iota_{\beta)}= \frac{\sqrt{2}i}{N}\phi_{\alpha\beta} =\frac{\sqrt{2}i}{N} (dZ)_{\alpha\beta}, & \tilde{X}^+_{\alpha\beta} &:= o_{\alpha}o_{\beta}, & \tilde{X}^-_{\alpha\beta} &:= \iota_{\alpha} \iota_{\beta}.
\end{align}
 These satisfy
\begin{align}
\tilde{Z} \cdot \tilde{Z} &= 1 & \tilde{X}^+ \cdot \tilde{X}^+ = \tilde{X}^- \cdot \tilde{X}^- &= 0 & \tilde{Z} \cdot \tilde{X}^+ = \tilde{Z} \cdot \tilde{X}^- &= 0 &  \tilde{X}^+ \cdot \tilde{X}^- &= 1.
\end{align}

Let us show that both \(\tilde{X}^+_i\) and \(\tilde{X}^-_i\) are hypersurface orthogonal. We have,
\begin{align}
\epsilon^{ijk} \tilde{X}^+_i \nabla_j \tilde{X}^+_k & \nonumber \\
&= i \left( \epsilon^{\alpha\mu}\epsilon^{\delta\nu}\epsilon^{\gamma\beta} - \epsilon^{\gamma\mu} \epsilon^{\beta\nu}\epsilon^{\alpha\delta} \right) \tilde{X}^+_{\alpha\beta} D_{\gamma\delta} \tilde{X}^+_{\mu\nu} \nonumber \\
&= -2i \tensor{\tilde{X}}{^{+\mu}_{\beta}} D^{\beta\nu}\tilde{X}^+_{\mu\nu} \nonumber \\
&= -2i \left[ o^{\mu}o_{\beta}o_{\nu} D^{\beta\nu}o_{\mu} \right] = 0
\end{align}
by the GSF condition for \(o_{\alpha}\). The same holds for \(\tilde{X}^-_i\) so that \(\tilde{X}^+ \wedge d\tilde{X}^+ = 0\) and \(\tilde{X}^- \wedge d\tilde{X}^- = 0\). Then,
\begin{align}
\tilde{X}^+_i &\propto d(X+iY)_i &  \tilde{X}^-_i &\propto d(X-iY)_i
\end{align}
for some scalars \(X,Y\). Write,
\begin{align}
\tilde{X}^+_i &=  \frac{i\, e^{u/2}}{N}\,d(X+iY)_i &  \tilde{X}^-_i &= \frac{i\, e^{u/2}}{N}\, d(X-iY)_i
\end{align}
for a real scalar function \(u\). The specific arrangement of \(u\) and \(N\) is chosen for later convenience.

Let us rotate the 1-forms \(\tilde{X}^+_i\) and \(\tilde{X}^-_i\) into themselves by choosing new 1-forms
\begin{align}
\tilde{X} &:= \frac{1}{\sqrt{2}} (\tilde{X}^++\tilde{X}^-) & \tilde{Y} &:= -i \frac{1}{\sqrt{2}}(\tilde{X}^+-\tilde{X}^-)
\end{align}
which together with \(\tilde{Z}_i\) satisfy
\begin{align}
\tilde{Z} \cdot \tilde{Z} = \tilde{X} \cdot \tilde{X} = \tilde{Y} \cdot \tilde{Y} &= 1, & \tilde{Z} \cdot \tilde{X} = \tilde{Z} \cdot \tilde{Y} = \tilde{X} \cdot \tilde{Y} &= 0.
\end{align}
i.e. \(\left\{\tilde{X},\tilde{Y},\tilde{Z} \right\}\) is an orthonormal triad and we have
\begin{align}
\tilde{Z} &= \frac{\sqrt{2}i}{N} dZ, & \tilde{X} &= \frac{\sqrt{2}i\, e^{u/2}}{N} dX, & \tilde{Y} &= \frac{\sqrt{2}i\, e^{u/2}}{N} dY.
\end{align}
In terms of the orthonormal triad,
\begin{equation}
\label{eq:3dlineelementconf}
ds^2 = \tilde{X} \otimes \tilde{X} + \tilde{Y} \otimes \tilde{Y} + \tilde{Z} \otimes \tilde{Z} = -\frac{2}{N^2} \left[ e^u(dX^2 + dY^2) + dZ^2  \right].
\end{equation}

The residual conformal freedom preserving the gauge \(\phi_i = (dZ)_i\) consists of rescalings by \(\Omega(Z)\) accompanied by a relabelling of \(Z\), and the constraint \eqref{eq:killingspinor} forces \(N^2\) to be a function of \(Z\) alone. We can therefore use this freedom to set \(N^2 = -2\), leaving
\begin{equation}
\label{eq:3dlineelement}
ds^2 = e^u (dX^2 + dY^2) + dZ^2 .
\end{equation}
In this representative \(dZ\) is the residue \eqref{eq:todaresidue} of \(\omega\) along the Toda divisor.

\paragraph{The Weyl 1-form.}

It remains to determine \(\nu\). From \eqref{eq:nualigned} we have \(\nu = P\, dZ\) for some function \(P\). The remaining content of the constraint \eqref{eq:killingspinor} is the vanishing of the shear \(\sigma_{\alpha\beta\gamma\delta}\). Evaluating \(\hat{D}_i \phi_j\) on \(\phi_i = (dZ)_i\) in the metric \eqref{eq:3dlineelement} gives
\begin{equation}
\hat{D}_i \phi_j = \left( \tfrac12 u_Z - P \right) h_{ij} - \tfrac12 \left( u_Z - P \right) (dZ)_i (dZ)_j ,
\end{equation}
whose trace-free symmetric part vanishes if and only if \(P = u_Z\). Hence
\begin{equation}
\label{eq:nutoda}
\nu = u_Z\, dZ .
\end{equation}

With the metric \eqref{eq:3dlineelement} and \(\nu = u_Z dZ\), the Einstein-Weyl equation \eqref{eq:ewnu}, whose left-hand side we denote \(\mathcal{E}_{ij}\), reduces to a single component,
\begin{equation}
\mathcal{E}_{ZZ} = -2 e^{-u} \mathcal{E}_{XX} = -2 e^{-u} \mathcal{E}_{YY} = \frac13 e^{-u} \left( u_{XX} + u_{YY} + \left( e^u \right)_{ZZ} \right),
\end{equation}
so the Einstein-Weyl equation becomes
\begin{equation}
\label{eq:suinftytoda}
u_{XX} + u_{YY} + \left( e^u \right)_{ZZ} = 0,
\end{equation}
the \textit{\(SU(\infty)\)-Toda equation}.

\section{NUT parameter from a shift of origin}
\label{sec:ktn}

In this appendix we repeat the steps of Section \ref{sec:kerrtoda} for the Kerr-Taub-NUT metric. We put it in Kaluza-Klein form, write down its Toda coordinates, and compare its Weyl 1-form with \eqref{eq:nu0} and the monopole \eqref{eq:Wtoda} with \(g(K,K)^{-1}\). We find that Kerr-Taub-NUT has the same Einstein-Weyl space as Kerr for identical \(a\) and \(b = \sqrt{m^2 - a^2 + n^2}\). At fixed \(a\) and \(b\) the mass changes with \(n\), since \(m^2 + n^2 = a^2 + b^2\). In terms of \(x = r - m\), the coordinate on the Einstein-Weyl space, the Toda coordinate is \(Z = x - ia\cos\theta + \cone\) with \(\cone  = m - in\), so turning on the NUT parameter only changes the constant \(\cone\), which is both the scale constant and the origin of \(Z\).

The Kerr-Taub-NUT metric is
\begin{equation}
\label{eq:riemktn}
\begin{split}
g =& \frac{\Delta}{\Sigma} \left( dt + (2n\cos\theta - a\sin^2\theta)\, d\varphi \right)^2 - \frac{\Sigma}{\Delta}\, dr^2 - \Sigma\, d\theta^2 \\&- \frac{\sin^2\theta}{\Sigma} \left( a\, dt - (r^2 + a^2 + n^2)\, d\varphi \right)^2,\\
\Sigma& = r^2 + (n + a\cos\theta)^2, \quad \Delta = r^2 - 2mr + a^2 - n^2 = (r - m)^2 - b^2, 
\end{split}
\end{equation}
where now $b^2 := m^2 - a^2 + n^2$ and Kerr is \(n = 0\).

\paragraph{Metric on the orbit space.} We have \(g = f(dt + \alpha)^2 - f^{-1} h\) where 
\begin{equation}
f = g(\partial_t, \partial_t) = \frac{P}{\Sigma}, \quad \alpha = 2 P^{-1} \left[ n \Delta \cos\theta + a \sin^2\theta\, (mr + n^2) \right] d\varphi, \quad P := \Delta - a^2 \sin^2\theta,\nonumber
\end{equation}
and, 
\begin{equation}
h = P \left( \frac{dr^2}{\Delta} + d\theta^2 \right) + \Delta \sin^2\theta\, d\varphi^2 .
\end{equation}
This has the same form as \eqref{eq:kerrh}. In terms of \(r - m\) and \(\theta\), it depends only on \(a\) and \(b\).
The Weyl 1-form, determined by the monopole equation as in \eqref{eq:kerrh}, is
\begin{equation}
\nu_0 = \frac{2(m - in)(r + in + ia\cos\theta)}{(r - in - ia\cos\theta)\, P} \left( dr + ia\sin\theta\, d\theta \right).
\end{equation}

\paragraph{Toda form.} Take
\begin{equation}
\label{eq:nuttoda}
X = \log \tan\frac{\theta}{2} - \frac{ia}{2b} \log \frac{r - m - b}{r - m + b}, \qquad Y = \varphi, \qquad Z = r - i(n + a\cos\theta), \qquad e^u = \Delta \sin^2\theta .
\end{equation}
Since \((r - m)^2 - b^2 = \Delta\),
\begin{equation}
dX = -\frac{ia}{\Delta}\, dr + \frac{d\theta}{\sin\theta}, \qquad dZ = dr + ia\sin\theta\, d\theta .
\end{equation}
The cross terms in \(e^u dX^2 + dZ^2\) cancel, and \(e^u dX^2 + dZ^2 = P \left( \Delta^{-1} dr^2 + d\theta^2 \right)\), so \(h = e^u (dX^2 + dY^2) + dZ^2\). At fixed \(X\),
\begin{equation}
u_Z = \frac{2(r - m + ia\cos\theta)}{P}
\end{equation}
as before. As functions of \(r - m\) and \(\theta\), the data \(X\), \(e^u\) and \(dZ\) coincide with those of Kerr with the same \(a\) and \(b\), while \(Z\) differs from Kerr's by a constant. The Toda equation is invariant under constant shifts of \(Z\), so \(u\) solves \eqref{eq:reducedtoda7}. The Einstein-Weyl space \((h, u_Z\, dZ)\) is that of Kerr with the same \(a\) and \(b\), i.e.\ the flat quotient \eqref{eq:hell} with \(\ell = a/b\) under the map \eqref{eq:kerrflatmap}.

\paragraph{The Weyl 1-form and monopole.} We still need to check that \(\nu_0\) matches \eqref{eq:nu0} and that the monopole \eqref{eq:Wtoda} matches \(g(K,K)^{-1}\). We have,
\begin{equation}
P - Z (r - m + ia\cos\theta) = -(m - in)(r + in + ia\cos\theta),
\end{equation}
so that
\begin{equation}
u_Z\, dZ - 2\, d\log Z = \frac{2\left[ Z(r - m + ia\cos\theta) - P \right]}{Z P}\, dZ = \nu_0 ,
\end{equation}
and since \(\Sigma = (r - in - ia\cos\theta)(r + in + ia\cos\theta)\),
\begin{equation}
Z \left( 1 - \tfrac12 Z u_Z \right) = \frac{Z \left[ P - Z(r - m + ia\cos\theta) \right]}{P} = -(m - in) \frac{\Sigma}{P} .
\end{equation}
So with Toda coordinate \(Z = r - i(n + a\cos\theta)\), \(\nu_0\) is \eqref{eq:nu0} and \(g(K,K)^{-1}\) is the monopole \eqref{eq:Wtoda} with \(\cone  = m - in\). i.e. the shift of \(Z\) chosen in \eqref{eq:nuttoda} was forced upon us.
Thus,  at fixed \(a\) and \(b\), and hence fixed Einstein-Weyl space with coordinates \((x,\theta,\varphi)\), \(x = r - m\), the only effect of turning on the NUT parameter is to change the constant \(\cone = m - in\) in \(Z = x - ia\cos\theta + \cone\) and in the monopole.

\section{Constructing a microtwistor coordinate}
\label{app:microtwistorcoord}

On the Toda minitwistor space we have a natural symplectic form \eqref{eq:todasympl2}. If we have a second commuting symmetry \(\tilde{L}\), i.e. one which preserves this \(\omega\), then there exists a Hamiltonian,
\begin{equation}
\label{eq:innerproduct7}
\tilde{L} \lrcorner \omega = i\, d\gamma, \quad \exists \gamma.
\end{equation}
On the one-complex-dimensional \textit{microtwistor} space, the quotient of the Toda minitwistor space by this second commuting symmetry, \(\gamma\) is a natural coordinate.

In this appendix we evaluate the LHS of \eqref{eq:innerproduct7} to determine \(\gamma\) in terms of the Toda coordinates \(X,Z\) and solution \(u(X,Z)\) to the \(SU(\infty)\)-Toda equation. 

In the frame adapted to \(L\) the lift \eqref{eq:ewklift} is \(\tilde{L} = \partial_Y\), and using \eqref{eq:todasympl2} we have,
\begin{equation}
\label{eq:symplbreakdown}
\tilde{L} \lrcorner \omega = \frac{\sqrt{2}\, i}{\phi^2} \left[ (\lambda^{\alpha} \lambda^{\beta} \Phi_{\alpha\beta}) \left( \lambda_{\gamma} \lambda_{\delta} e^{\gamma\delta} \right) - \lambda^{\alpha} D\lambda_{\alpha} \left( \partial_Y \lrcorner e^{\gamma\delta} \right) \lambda_{\gamma} \lambda_{\delta}\right] = i\, d\gamma
\end{equation}
where the first term is the contraction of \(\partial_Y\) with the connection term of \(\lambda^{\alpha} D\lambda_{\alpha}\), \(\Phi_{\alpha\beta}\) being the \(\mathfrak{so}(3)\) part of the Weyl spin connection along \(\partial_Y\) as in \eqref{eq:ewklift}. We need to determine these two terms. 

First let us set out some conventions. We take,
\begin{equation}
\label{eq:3dspinorconv}
V^{\alpha\beta} = \frac{i}{\sqrt{2}}
\begin{pmatrix}
  -V^1+iV^2 & V^3 \\ V^3 & V^1+iV^2
\end{pmatrix}
, \quad V_{\alpha\beta} = \frac{-i}{\sqrt{2}}
\begin{pmatrix}
  -V_1-iV_2 & V_3 \\ V_3 & V_1-iV_2
\end{pmatrix}
\end{equation}
which ensures that \(\epsilon_{\alpha\beta} \epsilon_{\gamma\delta} = \delta_{ij} \sigma^i_{\alpha\gamma} \sigma^j_{\beta\delta}\).

We will use the orthonormal basis of 1-forms on the Toda Einstein-Weyl space \eqref{eq:todaew7},
\begin{equation}
e^1 = e^{u/2}dX, \quad e^2 = e^{u/2}dY, \quad e^3 = dZ
\end{equation}
where \(u = u(X,Z)\).
The 3 dimensional Levi-Civita symbol in these conventions is,
\begin{equation}
\epsilon_{ijk} = -\sqrt{2} \epsilon_{\alpha\gamma} \epsilon_{\delta\epsilon} \epsilon_{\rho\beta} \sigma_i^{\alpha\beta} \sigma_j^{\gamma\delta} \sigma_k^{\epsilon\rho}.
\end{equation}

The connection forms are computed below, \eqref{eq:todaspinconn}; contracting them with \(\partial_Y = e^{u/2} e_2\) gives
\begin{equation}
\Phi_{\alpha\beta} = e^{u/2}\, \Gamma_{\alpha\beta}(e_2), \qquad \Phi_{00} = \frac{i}{4} e^{u/2} u_Z = -\Phi_{11}, \quad \Phi_{01} = -\frac{i}{4} u_X.
\end{equation}
That determines everything in the first term of \eqref{eq:symplbreakdown}. In the second term, the quantity \(D\lambda_{\alpha} = d\lambda_{\alpha} - {\gamma^{\beta}}_{\alpha} \lambda_{\beta}\) appears where \({\gamma^{\beta}}_{\alpha}\) is the Weyl spin connection. It appears only as,
\begin{equation}
\lambda^{\alpha} D \lambda_{\alpha} = \lambda^{\alpha} d\lambda_{\alpha} + \gamma_{\alpha\beta} \lambda^{\alpha} \lambda^{\beta}
\end{equation}
so that the antisymmetric part of \(\gamma_{\alpha\beta}\) is projected out. The symmetric part, \(\Gamma_{\alpha\beta}\), is the \(\mathfrak{so}(3)\) part of the Weyl connection, which differs from the Levi-Civita connection of the representative metric by terms in \(\nu\). Solving the structure equation \(de^i + {\Gamma^i}_j \wedge e^j - \nu \wedge e^i = 0\) for antisymmetric \({\Gamma^i}_j\) gives, for the Toda metric,
\begin{equation}
{\Gamma^1}_3 = -\frac12 u_Z e^1, \quad {\Gamma^2}_3 = -\frac12 u_Z e^2, \quad {\Gamma^2}_1 = \frac12 e^{-u/2} u_X e^2
\end{equation}
and this is related to the spin connection by
\begin{equation}
\Gamma_k = - \frac{1}{2\sqrt{2}} {{\epsilon_i}^j}_k {\Gamma^i}_j
\end{equation}
so that,
\begin{equation}
\label{eq:todaspinconn}
\Gamma_1 = \frac{1}{2\sqrt{2}} u_Z e^2, \quad \Gamma_2 = -\frac{1}{2\sqrt{2}} u_Z e^1, \quad \Gamma_3 = \frac{1}{2\sqrt{2}} e^{-u/2} u_X e^2
\end{equation}
which gives \(\Gamma_{\alpha\beta} = \gamma_{(\alpha\beta)}\) by \eqref{eq:3dspinorconv}.

Fixing the projective freedom by,
$\lambda_{\alpha} =
\begin{pmatrix}
  1 \\ \zeta
\end{pmatrix}
 $ so $\lambda^{\alpha} =
 \begin{pmatrix}
   \zeta \\ -1
 \end{pmatrix}$
and we have
\begin{equation}
\lambda^{\alpha} D \lambda_{\alpha} = -d\zeta + \frac{i}{4} \left[ \zeta^2 u_Z \left( e^2 - ie^1 \right) + 2\zeta e^{-u/2} u_X e^2 - u_Z \left( e^2 + ie^1 \right)  \right].
\end{equation}
Applying these as well as \eqref{eq:phisqidentity} to \eqref{eq:symplbreakdown} we have,
\begin{align*}
    \tilde{L} \lrcorner \omega &= \frac{i}{2}\left[ e^{u/2} \left( 1 + \zeta^{-2} \right) d\zeta - (e^u)_Z dX + u_X dZ + \frac12 \left( \zeta - \zeta^{-1} \right)e^{u/2} \left( u_X dX + u_Z dZ \right)  \right] \\
    &=: i\, d\gamma
  \end{align*}
The bracket is a closed 1-form, defining \(\gamma\). In particular we have,
\begin{equation}
\gamma = z + \tfrac12 e^{u/2}\left(\zeta-\zeta^{-1}\right)
\end{equation}
where \(z\) is itself defined by,
\begin{equation}
dz=\tfrac12\left(-(e^u)_Z\,dX+u_X\,dZ\right)
\end{equation}
which is closed on account of the reduced \(SU(\infty)\)-Toda equation.

\bibliographystyle{JHEP}
\bibliography{main.bib}

\end{document}